\documentclass[preprint]{jfm}
\usepackage{dcolumn}

\usepackage[english]{babel}
\usepackage{graphicx}
\usepackage{adjustbox}
\usepackage{amsmath}
\usepackage{amssymb}
\usepackage{changes}
\usepackage{newtxtext}
\usepackage{newtxmath}
\usepackage{natbib}
\usepackage{comment}
\usepackage{hyperref}
\usepackage{multirow}
\usepackage{xcolor}

\newcommand{\ik}{\it{k}}

\newcommand{\epsilonref}{\epsilon^{\mathrm{ref}}}

\newcommand{\uu}{\underline{u}}
\newcommand{\aaa}{\underline{a}}
\newcommand{\LL}{\mathcal{L}}
\newcommand{\cU}{\mathcal{U}}
\newcommand{\cV}{\mathcal{V}}
\newcommand{\UU}{\underline{U}}

\newcommand{\pphi}{\underline{\Phi}}

\begin{document}

\title{Reduced-order models for laminar and turbulent dynamics over a forward facing step}

\author{B. Podvin\aff{1}
  \corresp{\email{berengere.podvin@centralesupelec.fr} },
 \and Y. Fraigneau\aff{2} }

\affiliation{\aff{1}{EM2C, Centralesupélec, CNRS, Université Paris-Saclay }
\aff{2}{LISN, CNRS, Université Paris-Saclay }}

\maketitle

\begin{abstract}
We consider the direct numerical simulation of the flow over a forward-facing step with laminar inflow conditions.
The first part of the study provides a description of the flow dynamics and a comparison with the  previously studied turbulent case.
In both cases, the dynamics of the  downstream recirculation are found to be driven by an ejection mechanism  associated with the upstream recirculation.
In the absence of turbulent fluctuations at the inlet, the weak ejections strongly influence the development of the shear layer at the front of the recirculation, with a persistent impact on the dynamics of the reduced reattachment region.
In the turbulent case, the stronger ejections lead to a faster breakdown of the shear layer and a larger intermittent reattachment region.
The second part of the study investigates 
the ability of linear models to reconstruct the dynamics of the dominant POD modes. 
An alternative to standard POD-Gakerkin models, based on  a  new variant of Dynamic Mode Decomposition (DMD), mDMD, is proposed to identify non-autonomous models. 
The specificity of mDMD is that is that it is applied to  POD variables over rolling windows.
The mDMD operators are able to reconstruct the dynamics of the most energetic POD amplitudes if the window length is short enough, thus yielding efficient closed-form dynamical systems for limited truncations. 
Statistics of the mDMD operators are found to be 
robust and provide useful insight to improve reduced-order models of the dynamics.
\end{abstract}


\section{Introduction}
The flow over a forward-facing step is of interest for a number of industrial configurations, ranging from civil engineering
to aerodynamic applications.
Although many of these flows are turbulent, such as in
wind engineering where the physics of the flow over a topographic cliff can be modelled as a forward-facing step under different wind directions \citep{dar24},  the influence of a step on the laminar-turbulent transition has generated considerable interest
in aerodynamic applications \citep{kotsonis_2022}.
 The key issue is the physics of flow separation, which is still not fully understood.
 \citet{sigurdson95} showed the importance of vortical structures on the separation downstream of  the blunt face of a cylinder and   identified two different instabilities, the Kelvin-Helmholtz instability of the free shear layer and the ‘shedding’-type instability of the entire bubble.
\citet{kn:kiya85} proposed that
separated and reattaching flows are characterized by three types of frequencies: high frequencies, 
associated with the development of the shear layer following separation, intermediate frequencies, related to  
vortex shedding, and low frequencies, characterizing the recirculation zone.  
\citet{kn:simpson89} showed that turbulent separation and reattachment is a strongly intermittent process.
Despite its simple geometry, the forward-facing step represents an additional level of difficulty to understand separation
as it involves   two recirculation zones, located at the bottom and at the top of the step, which may interact in
a complex fashion \citep{kn:sherry10}.
Among the parameters influencing the dynamics are the relative height of the step $h$ with respect to the boundary layer height $\delta$ 
and the state of the incoming flow, which depends on the Reynolds number, but also on the flow regime (laminar or turbulent).
The influence of the boundary layer height on the characteristics of the downstream recirculation was evidenced by \cite{kn:largeau07}.
This can be related to the sensitivity of these characteristics 
to upstream dynamics.

Early experimental studies \citep{kn:martinuzzi93, kn:stuer99} showed that the recirculation at the bottom of the step
was not closed, which allowed low-speed fluid to leave the recirculation and be ejected above the step. 
These observations were confirmed by \citet{kn:pearson13}
who determined in the case of a step immersed in a thick turbulent boundary later $\delta/h>1$ that these ejections  over the step were associated with streaky structures  created by spanwise motions.
In a series of studies by Fang and Tachie \citep{kn:fang19, kn:fang20, kn:fangijhff21}, a characterization of the three-dimensional dynamics of the flow
over a step with $\delta/h>1$ was provided through various 
statistical indicators. In particular, they introduced the principal stretching line, which they defined as the location of the maximum eigenvalue of the mean velocity gradient, to characterize the shear layer at the edge of the recirculation.
For the case of an emerged step $\delta/h <1$, \citet{kn:graziani18}  found evidence of a weak connection  between the upstream and downstream recirculations.
\citet{larose25} also studied the case of a thin boundary layer. 
In contrast, they found that the downstream recirculation dynamics were strongly influenced by the characteristics of the upstream recirculation, for which they identified three different regimes which depend on inflow conditions.
These apparently contradictory results highlight 
the complexity of the flow physics, and specifically the exact influence of inflow conditions.
Flow sensitivity to upstream conditions has also been supported  by numerical evidence \citep{kn:wilhelm03, kn:marino09, kn:lanzerstorfer12}.
Linear stability analysis has shown that a global instability mode can be identified downstream of the step, with a spanwise wavelength of order three times the step height. 
This has been confirmed in numerical simulations at higher Reynolds numbers, such as \citet{kn:fang20, kn:podvinfraigneau24}.
The relevance of linear approaches was also demonstrated by
\citet{kn:podvinfraigneau24}, who applied POD in the spanwise Fourier space
to construct a model for the dynamics of the POD amplitudes.
It was found that a non-autonomous linear model provided a good approximation of the main frequencies and that allowing time dependence made it possible to give a closer representation of the spectral content.  

The present manuscript proposes to extend \citet{kn:podvinfraigneau24}'s study, in which the incoming flow was a turbulent boundary layer,  in two directions:
firstly, to disentangle the effect of the upstream conditions, the present manuscript investigates the case of a incoming laminar boundary layer
at the same Reynolds number  and provides a comparison between the two cases, using both global and local indicators, such as Proper Orthogonal Decomposition as well as the principal stretching value.
Secondly, a new approach based on Dynamic Mode Decomposition (DMD) is introduced to build and evaluate linear models for both types of conditions. 
The presence of persistent linear mechanisms, established in \citet{kn:podvinfraigneau24}, motivates the application of  
Dynamic Mode Decomposition \citep{kn:schmid10,  kutz2016}, one of the most powerful data-driven tools 
to have emerged in recent years for the analysis of complex flows.

Dynamic Mode Decomposition constitutes a dimensionality reduction technique for data sequence that aims 
to extract characteristic frequencies and associated structures from a set of high-dimensional snapshots. 
Several generalizations of DMD have been proposed, such as Extended DMD or EMD \citep{kn:williams15}, which is based on a set of scalar
observables   or  high-order DMD (HODMD,  \citet{kn:leclainche17}) which aims to track complex dynamics.
A review of different variants can be found in \citet{schmid22}.
DMD is also related to the theory of linear operators 
and  Koopman analysis \citep{kn:arbabi17, kn:korda18}.
It can  be seen as a linear mapping that provides an approximation  of non-linear dynamics \citep{kn:schmid10}.

An interesting variant of the DMD formalism is the  Hankel alternative view of Koopman  (HAVOK) model  \citep{kn:brunton16}, in which time-delay embedding is combined with Koopman analysis. As a result, the closed linear system provided by DMD is replaced with a system with a single forcing term to capture the nonlinear dynamics of the system.
Recently, Koopman theory has motivated ambitious approaches for the prediction of turbulent flows, which is a challenging problem owing to its sensitivity to initial conditions.
\citet{kn:chuschmidt25} developed an approach
blending Koopman theory and spectral model order reduction to provide a model that is  able forecast short-time transient dynamics while preserving long-term statistical properties. 
\citet{kn:lupapadakis26} have proposed an algorithm combines time-delayed embedding together with Koopman theory and linear optimal estimation theory, which allows efficient prediction based on sparse sensing measurements.

In the present paper, we apply the original DMD procedure with 
two twists:
the first twist is to apply DMD directly in the POD latent space instead of the full high-dimensional space.  
The second twist is to consider a rolling window configuration.
The motivation for this can be traced to Schmid's remark
 in his seminal paper: {\it "If the flow fields stem from a nonlinear process, this assumption
amounts to a linear tangent approximation. For slowly varying systems, a multiple-scale argument can provide a foundation for the above 
assumption."}
The manuscript is therefore divided into two parts: in the first part, 
a description of the flow dynamics with laminar in-flow conditions is carried out and compared  with 
results for turbulent inflow conditions from \citet{kn:podvinfraigneau24}.
In the second part, linear models for the dominant POD amplitudes
are examined. The standard POD-Galerkin approach is confronted with a new  DMD-based procedure, mDMD. 
The paper is therefore organized as follows:
section 2 introduces the numerical set-up, while section 3 describes the  Proper Orthogonal Decomposition.
Section 4 presents the analysis of the laminar case and comparison with the turbulent configuration in the physical space.
Section 5 discusses the POD-based and mDMD-based models for the POD amplitudes.
A conclusion is given in Section 6. 


\section{The numerical set-up}

\subsection{The configuration}

\begin{figure}
\begin{tabular}{c}
\includegraphics[trim=0cm 8cm 0cm 0cm, clip,height=5cm]{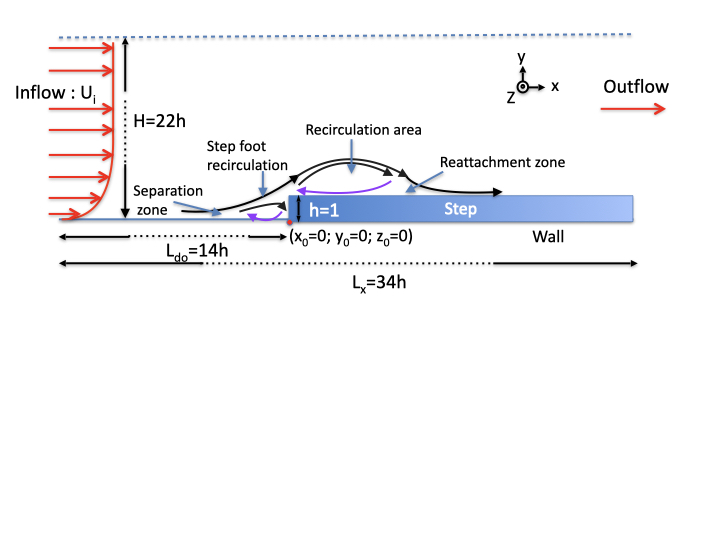}  \\
\end{tabular}
\caption{ 2-D Sketch of the 3-D numerical configuration illustrating the different flow regions. } 
\label{config}
\end{figure}

The configuration, shown in figure \ref{config}, consists of a two-dimensional (2-D) forward-facing
step of height $h$, which will be the reference length throughout the paper. 
Simulations were carried out using the code SUNFLUIDH 
 developed at LISN. Details about the code can be found in \cite{kn:sunfluidh}.
The numerical domain is  similar to that described in \citet{kn:podvinfraigneau24}, except that the inlet turbulent boundary layer is replaced here with   Blasius profile.
The Reynolds number Re based on the incoming velocity $U_i$ and step height $h$ is 8000. 
The streamwise, vertical and spanwise directions will be respectively referred to as x, y, z and the velocity components as $u, v, w$ or, equivalently, $u_1, u_2, u_3$. 
In all that follows, spanwise averages of the streamwise and wall-normal velocity will be respectively  denoted as $U$ and $V$. 
Time averages will be denoted as $< . >$.
All quantities are normalized with the free-stream velocity $U_{i}$ and the step height $h$.

The bottom end of the domain consists of an impermeable wall. 
A symmetry condition is imposed at the top end. 
No corrections for blockage effects are applied. 
The dimensions of the domain are $(L_x, L_y, L_z)= [34, 22, \pi]H$. 
Domain decomposition is used to solve the incompressible Navier-Stokes equations.
The numerical domain is divided into 200 subdomains, each of which consists of
$(N_x \times N_y \times N_z)=$$(192 \times  128 \times 96)$ grid cells.
Periodic boundary conditions are used in the spanwise direction.
The step is located at the origin of the domain at a distance of 14 $h$ from the upstream end. 
A convective boundary condition is used at the outlet of the domain with a correction procedure to ensure the mass flow rate conservation. 
The domain length is long enough to prevent small perturbations generated by the outlet conditions from spreading into the region 
of interest for the study.
The initial boundary layer height is $h/3$, so that the expected boundary thickness at the location in the absence of the step would be $0.39 h$.
The step therefore emerges from the boundary layer.

\subsection{Statistics}

\begin{figure}
\begin{tabular}{c}
\includegraphics[trim=8cm 6cm 8cm 20cm, clip,height=5cm]{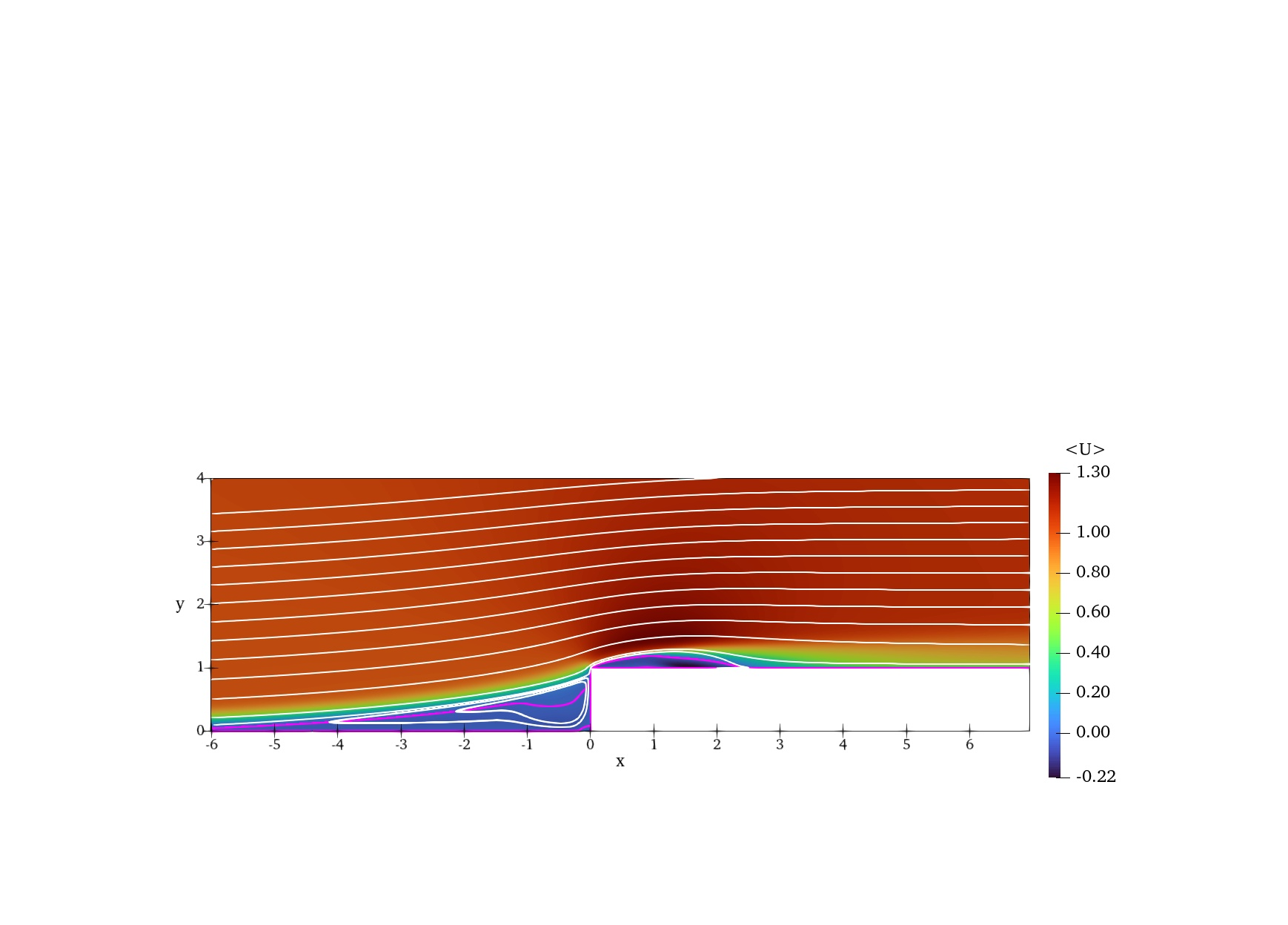}  \\ 
\includegraphics[trim=8cm 6cm 8cm 20cm, clip,height=5cm]{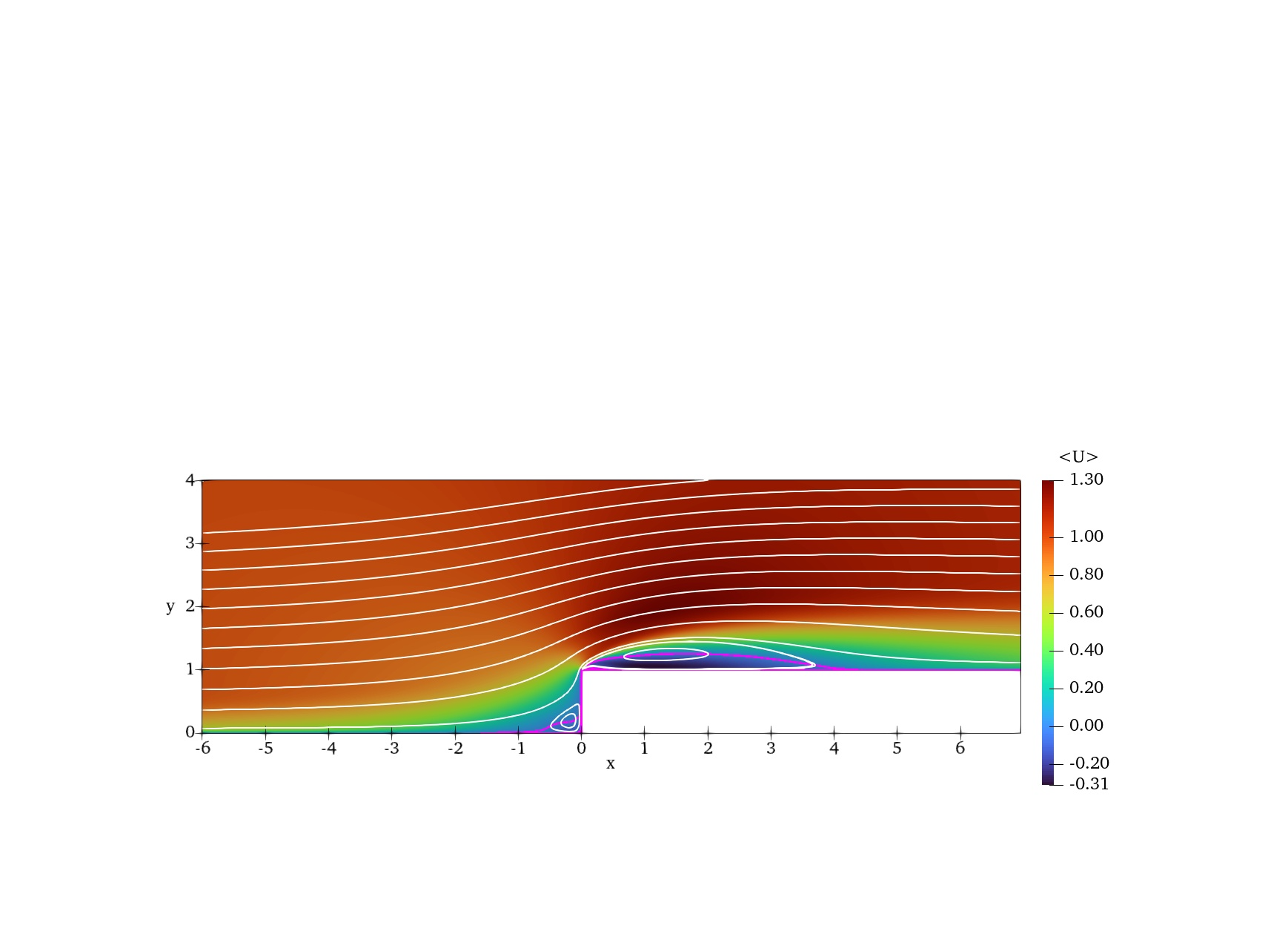}  \\ 
\end{tabular}
\caption{ Time- and spanwise-averaged streamwise velocity contours $<U>$. The white lines are mean  velocity streamlines.
The purple line corresponds to the mean $<U>=0$ line delimiting the backflow  volume (see text for definition).   
 }
\label{Umean}
\end{figure}

Statistics  (including time spectra) were computed  for a duration of about 300 units after an initial lag of 200 time units.
When results were compared with those obtained for only half of the acquisition time, only small differences were observed, which establishes statistical convergence.
Figure \ref{Umean} shows the mean (time- and spanwise-averaged) velocity $<U>$ in the laminar (top) and in the turbulent case (bottom) for reference.
The  white lines corresponds to the streamlines which can be used to characterize the  recirculation zone. 

The two striking features of the flow are the two recirculation zones, located upstream and downstream of the step.
The laminar case is characterized by a very long upstream recirculation bubble extending up to the step, followed
by a short recirculation bubble (about 2 step heights). In contrast the turbulent case is characterized by a short upstream bubble that extends only
to about half the step height, while the downstream recirculation bubble is much longer (about 4 step heights).
The height of the recirculation zone is slightly lower in the laminar case (about 0.23 against 0.25). 

\begin{figure}
\begin{tabular}{c}
\includegraphics[trim=8cm 6cm 7cm 20cm, clip,height=5cm]{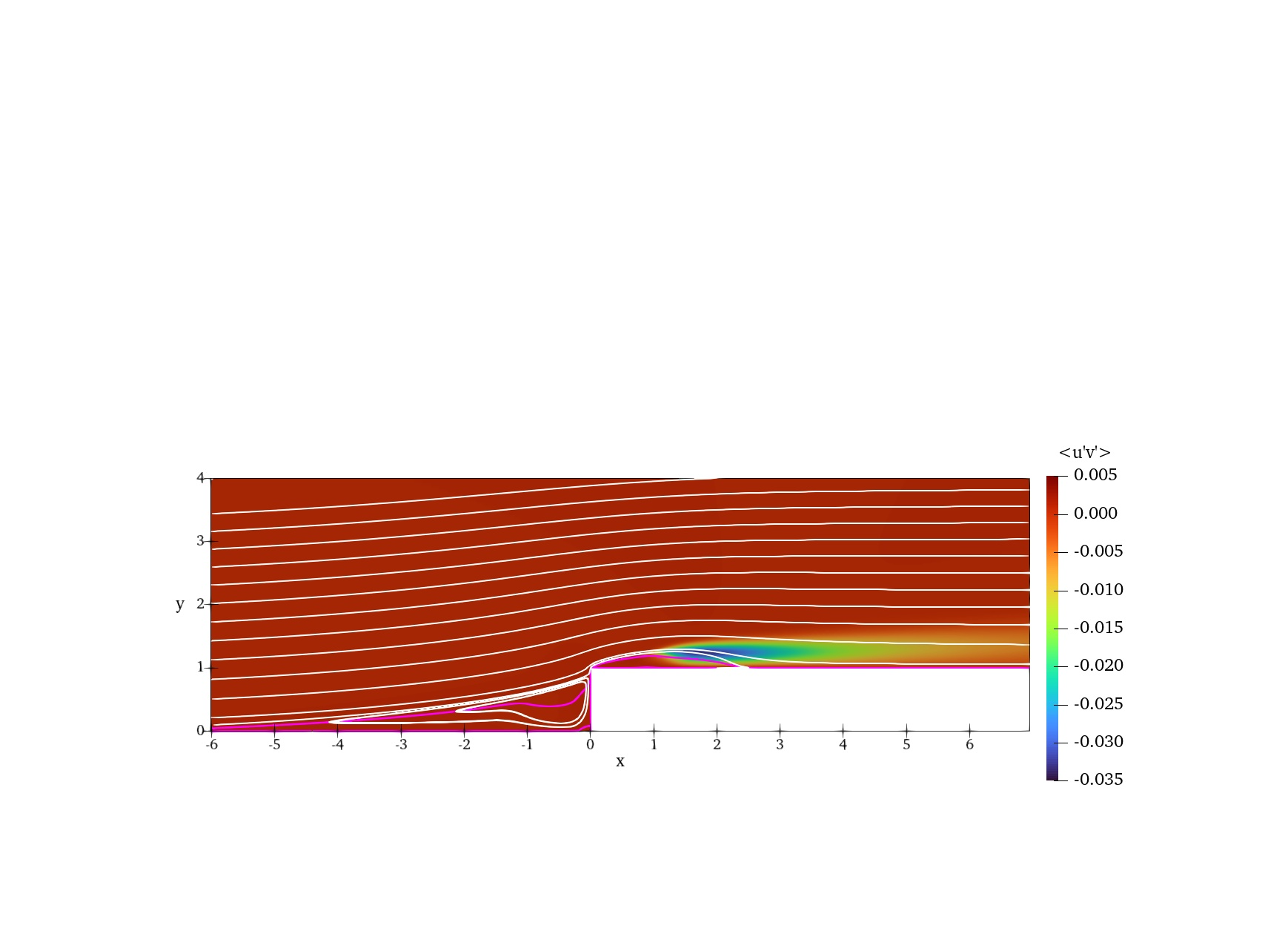}  \\ 
\includegraphics[trim=8cm 6cm 7cm 20cm, clip,height=5cm]{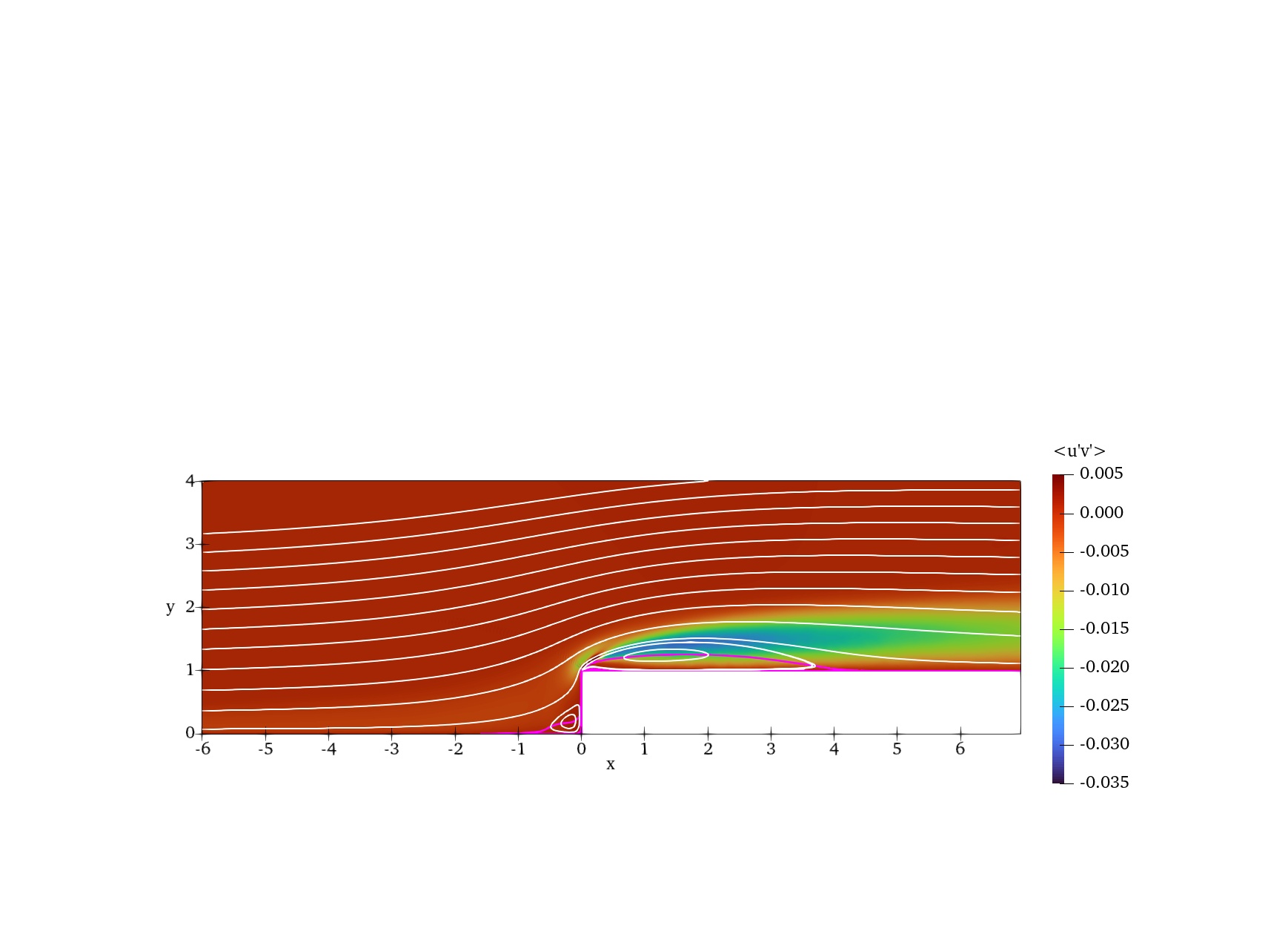}  \\ 
\end{tabular}
\caption{ Reynolds stress $<u'v'>$. The white lines are mean velocity streamlines.
The purple line corresponds to the mean $<U>=0$ line delimiting the backflow volume.   
 }
\label{uvmean}
\end{figure}

Both configurations are characterized by turbulent fluctuations, as illustrated in 
Figure \ref{uvmean} which shows the $<u'v'>$ component of Reynolds stresses where
$u'=u-<U>$ and $u'=v-<V>$.
For laminar inflow conditions, the Reynolds stress is concentrated in a limited region in
the rear half of the downstream recirculation $x>1$, extending past the  mean reattachment point over a distance that seems to scale
with the recirculation size, while two regions are present in the turbulent case: a small one at the leading edge, and one originating at $x>0.5$, and extending
past beyond reattachment over a distance that also is of the order of the recirculation length.

To characterize the recirculation zones, following \citet{kn:pearson13} we define the backflow area
$A^{\alpha}$ at each spanwise position $z$ and $t$ as
\begin{equation}
A^{\alpha}(z,t)= \iint_{\Omega_\alpha} H(x,y,z,t) dx dy
\end{equation}
where $\alpha \in \{\mathrm{up},\mathrm{do}\}$ refers to the upstream or downstream 
part of the domain ($x<0$ and $x>0$), and $H$ is the indicator 
function for negative streamwise velocity, i.e.
$H(x,y,z,t)=1$ if $u(x,y,z,t) \le 0$ and 0 otherwise.
The quantity $A^\alpha(z,t)$ can be integrated over the spanwise direction to provide an instantaneous measure of the backflow volume $V^\alpha(t)$, which
gives an indication of the size of the recirculation zone.
The time-averaged backflow area is delimited by the  line  $<U>=0$, represented as a purple line on figure \ref{Umean} and \ref{uvmean}.

\section{Proper Orthogonal Decomposition}

Additional insight into the flow statistics is obtained by application of Proper Orthogonal Decomposition (POD) \citep{kn:HLBR}.
Since spanwise boundary conditions  are periodic, POD modes in that direction 
coincide with Fourier modes and 
 the full 3-D velocity field $\uu(x,y,z,t)$  can be directly decomposed in spanwise Fourier space.
Given a basis of $N_T$ snapshots, the p-th velocity snapshot over a domain $\Omega$ can then be represented as
\begin{equation}
\uu(x,y,z,t_p) = \sum_{k=-N_z/2+1}^{N_z/2} \sum_{n=1}^{N_T} \sqrt{\lambda_k^n} a_k^n(t_p) \pphi_k^n(x,y) e^{2 i \pi k z /L_z}
\label{pod}
\end{equation}
where  for each spanwise wavenumber $k$,  $\lambda_k^n$ represents the contribution to the variance of the $n-$th mode,  the coefficients or amplitudes $a_k^n(t_p)$ are uncorrelated in time with unit variance, and the complex eigenfunctions $\pphi_k^n(x,y)$ are orthonormal
\begin{equation}
\iint_{\Omega} \pphi_k^n(x,y) . \pphi_k^{*n}(x,y) dx dy = \delta_{nm},
\end{equation}
where * represents the complex conjugate.
The eigenfunctions are solved for each wavenumber $k$ with the method of snapshots
\citep{kn:siro87} using the sampled autocorrelation
$C_k$ in Fourier space, where the general term $C_k(t_m,t_p)=C_k[n,m]$ is  defined as
\begin{equation}
C_k(t_m,t_p) = \frac{1}{N_T} \iint_{\Omega} \hat{\uu}_k(x,y,t_m). \hat{\uu}_k^*(x,y,t_p) dx dy, 
\end{equation}
where $\hat{\uu}_k(x,y,t_m)$  represents the Fourier transform of the velocity in the spanwise direction.
The amplitudes $a_k^n(t_p)$ can then be obtained by solving the eigenproblem
\begin{equation}
C_k A_k = \lambda_k A_k.
\end{equation}
The problem has $N_T$ eigenvalues $\lambda_k^n \ge 0$ and eigenvectors $A_k^n$, the i-th component of which   
verifies $A_k^n[i]= a_k^n(t_i)/\sqrt{N_T} $.
The eigenmodes $\pphi_k^n(x,y)$  can then be reconstructed from
\begin{equation}
\pphi_k^n(x,y) = \sum_{i=1}^{N_T} \frac{a_k^n(t_i)}{\sqrt{N_T \lambda_k^{n}} } \hat{\uu}_k(x,y,t_i). 
\end{equation} 

In order to better understand the flow dynamics and
their dependence on the type of inflow conditions, 
two domains of application were considered: one was the domain upstream of the step
$-6 < x < 0$, referred to with an $up$ superscript, and the other was the domain $-6 < x <7$, which encompasses the two recirculations, as well as the zone past reattachment.


\section{Dynamics of the different regions}

This section provides a separate description of the upstream region, the connection between the two recirculations, the downstream recirculation and the downstream fluctuations. 
\subsection{Upstream region }

\begin{figure}
\centering
\begin{tabular}{c}
\includegraphics[height=6cm]{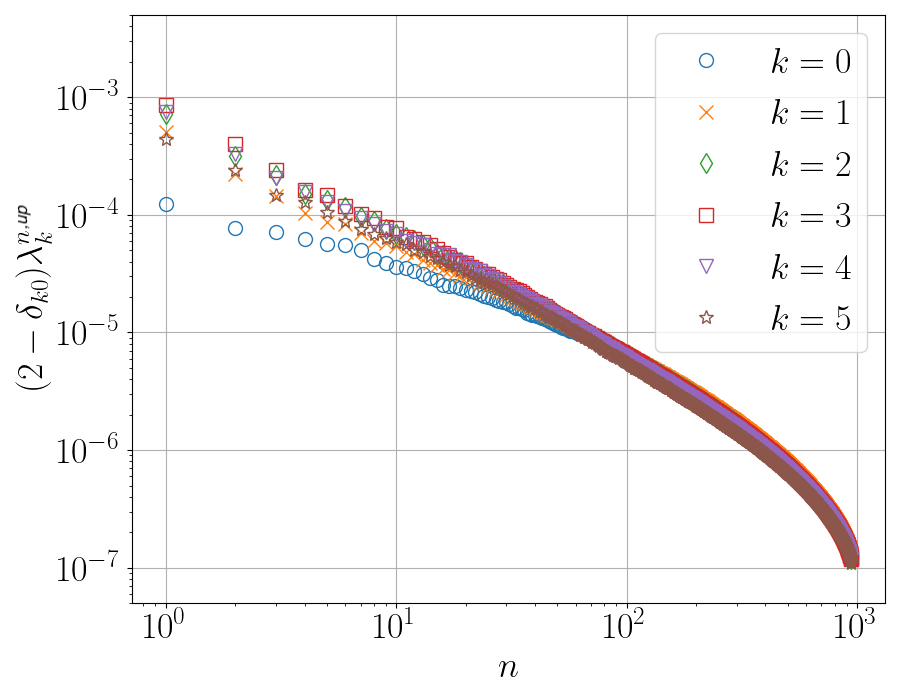}   \\ 
\end{tabular}
\caption{  POD spectrum $\lambda_k^{n,up}$ in the upstream domain 
for the most energetic spanwise wavenumbers $k \in \{0, \ldots 5\}$.
The eigenvalues are rescaled by the factor $2-\delta_{k0}$ to account for the
contribution of positive and negative wavenumbers. }
\label{lambdaup}
\end{figure}

Figure \ref{lambdaup} shows the POD spectrum for the region upstream  of the step $-6 < x < 0$ for the laminar inflow condition. 
 Due to the absence of upstream fluctuations, the energy is significantly  lower
than in the turbulent case  \citep{kn:podvinfraigneau24}, but nevertheless 
displays a similar organization, with the dominance of mode $k=3$, then modes 
$k=4$ and $k=5$, which correspond to  wavelengths of order the step height $H$.
This supports the idea that this scale is not related to the state of the boundary layer, but is created by the 
geometry of the step. 

\begin{figure}
\begin{tabular}{ccc}
\includegraphics[trim=0.2cm 0 4cm 1.5cm, clip,height=3cm]{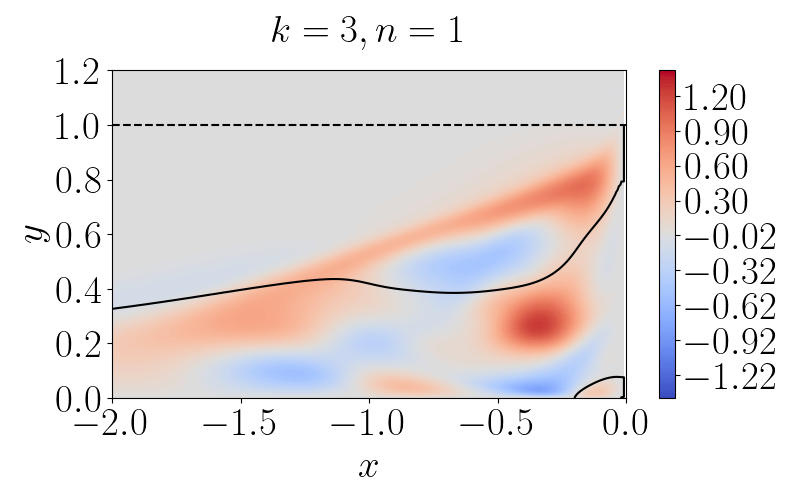}  
& \includegraphics[trim=1.4cm 0 4cm 1.5cm, clip,height=3cm]{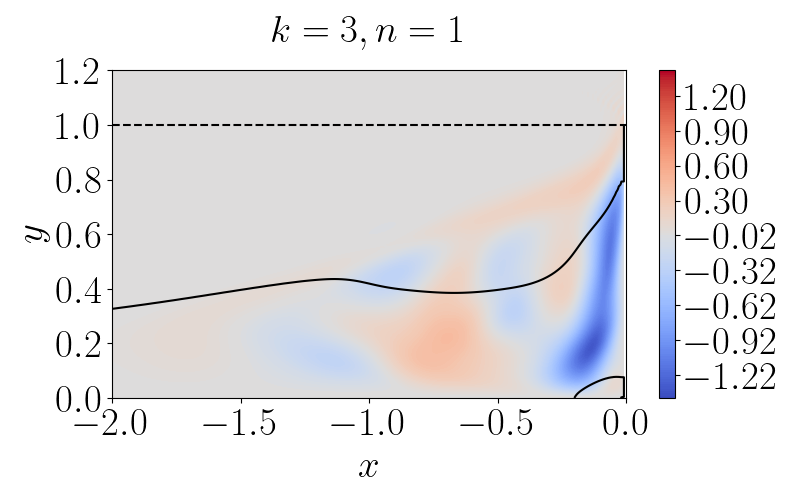}   &
 \includegraphics[trim=1.4cm 0 0cm 1.5cm, clip,height=3cm]{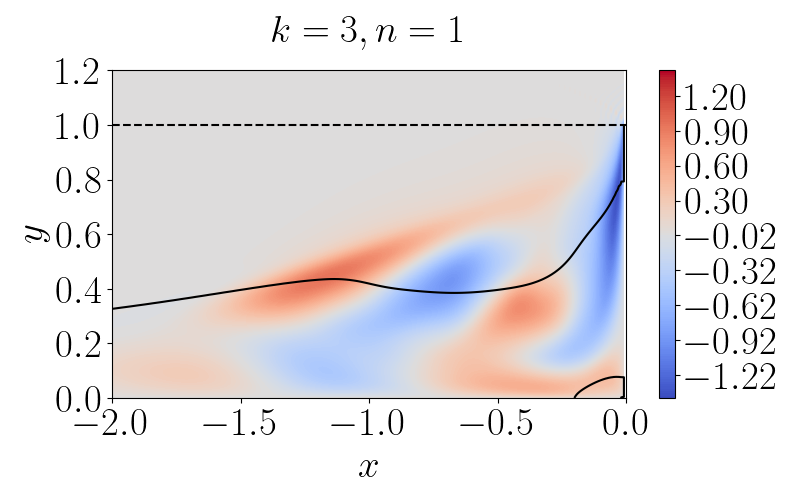}    \\
\end{tabular}
\caption{ Real part of the POD velocity eigenmode in the upstream region
     $Re[\pphi_{3}^{1,up}]$. 
     From left to right: streamwise, vertical and spanwise component.
The black line represents the $<U>=0$ contour.
The dashed line represents the step height.}
\label{modek3n1up}
\end{figure}

Figure \ref{modek3n1up} shows the most energetic eigenfunction  in the upstream domain $\pphi_3^{1,up} $.
The  fluctuations are largest in the region $ -0.1 < x < 0$, and are characterized by strong 
vertical motions next to the wall. The relative sign of the eigenfunction components indicates 
that streamwise fluctuations are associated with vertical motions of the opposite sign, and strong
spanwise motions. 
This description is consistent with low-speed fluid gathered and ejected as filaments 
over the step. 

To evidence this, as in \citet{kn:podvinfraigneau24},  
a characteristic physical structure 
can be educed from POD modes with a suitable  combination of
eigenfunctions in Fourier space, which are each defined within an arbitrary phase.  
Minimizing the phase between the eigenfunctions provides a compact representation of the structure.
The field associated with the structure has the the form
\begin{equation}
\pphi_c(x,y,z)= \sum_{k=1}^K \sqrt{\lambda_k^{1,up}} \pphi_k^{1,up}(x,y) e^{2 i \pi z/L_z} e^{i \phi_k} + c.c,
\end{equation}
where $c.c$ stands for the complex conjugate.
Here we use $K=5$. 
The phases $\phi_k$ are determined (within a constant factor, which corresponds to the position of the structure)
by minimizing the phase between the eigenfunctions $\pphi_k^{n,up}$ (hence the  name zero-phase eddy used in \cite{kn:bakelum67, kn:moin89}). 

\begin{figure}
\centering
\begin{tabular}{c}
\includegraphics[trim=0cm 0 0cm 0, clip, height=7cm]{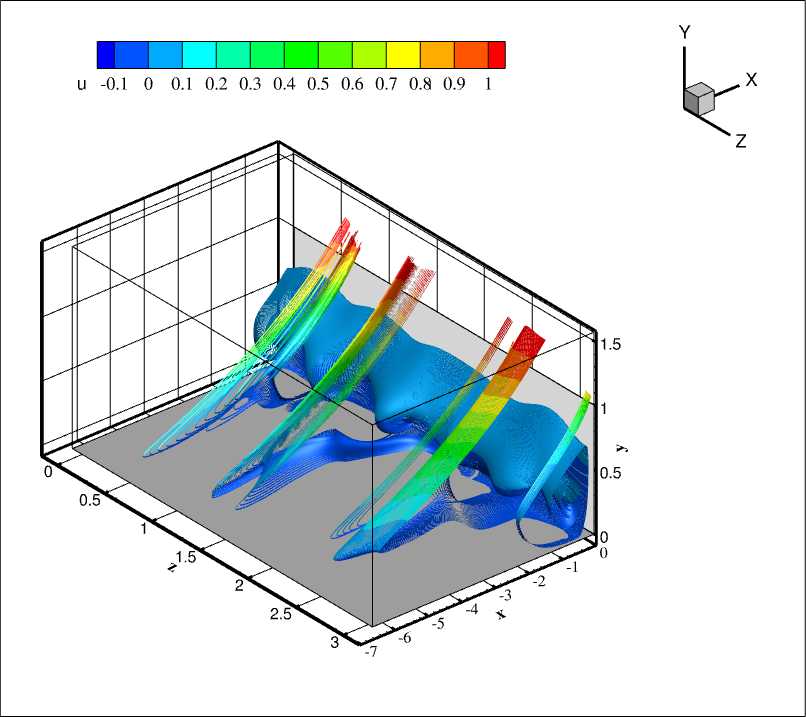} \\
\end{tabular}
\caption{ Streamlines corresponding to the superposition of the mean flow and the characteristic structure $\pphi_c(x,y,z)$ educed from the POD modes. The streamlines are colored by the streamwise velocity} 
\label{structurelam}
\end{figure}

The characteristic structure superimposed with the mean flow is represented in figure \ref{structurelam}.
We can see, that as observed by  \citet{kn:stuer99}, the upstream recirculation bubble is not closed and 
low-speed fluid trapped for a while in the recirculation zone eventually ends up ejected above the step in 
modulated streaks. We will examine this in more detail in the next section.

\subsection{Connection between the upstream and downstream recirculations}

The ejections over the step can be characterized by the local momentum deficit
just above the step corner  $ M(z,t)=u(x_0,y_0,z,t) v(x_0,y_0,z,t) $, which 
will  be taken at the location  $(x_0,y_0)=(0, 1.02)$.
It was found to be  a key quantity to measure the connection between the recirculations in the turbulent case \citep{kn:podvinfraigneau24}.

\begin{figure}
\centering
\begin{tabular}{cc}
 \includegraphics[trim=0cm 0 0cm 0, clip, height=5cm]{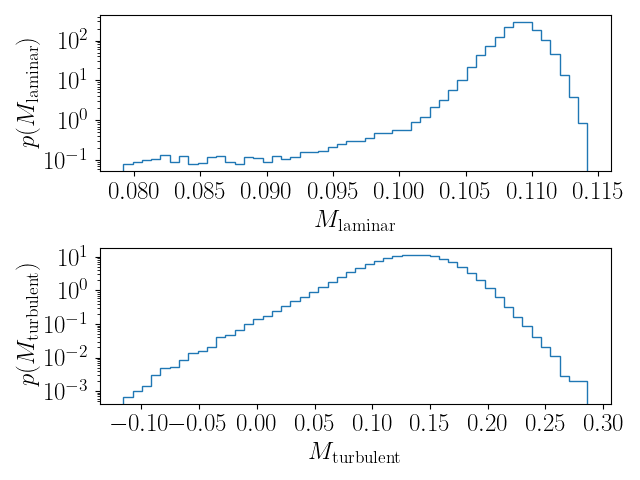}   & 
\includegraphics[trim=0cm 0 0cm 0, clip, height=5cm]{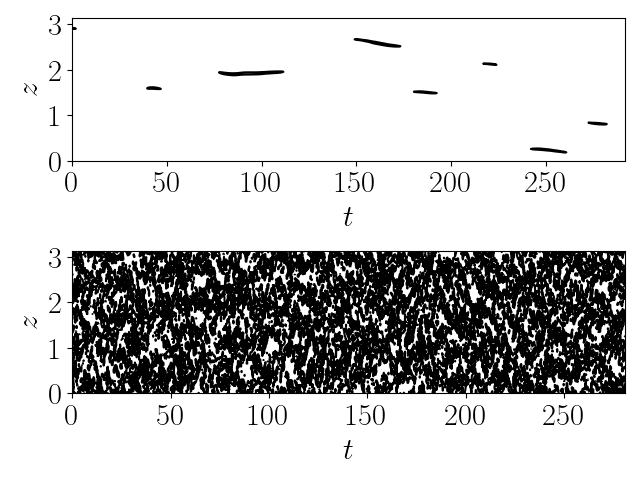}  \\ 
\end{tabular}
\caption{ Comparison of  the momentum $M=[uv](x_0,y_0,z,t)$  
measured at the step corner $x_0=0,y_0=1.02$ in the laminar case (top row) and turbulent 
case (bottom row). Left) histograms of $M$; 
right) Isocontours of 90\% of the mean value  of $M$.  }
\label{guv}
\end{figure}

Figure \ref{guv} left) shows the distribution of $M$ values for both turbulent and laminar cases.
Although the mean values are close (0.13 for the turbulent case against 0.11 for the laminar case), the distribution is markedly different
with a much wider,  distribution in the turbulent case with a negative skewness, and 
a much narrower distribution with negative skewness in the laminar case.
The fluctuations of $M$ are  lower than in the turbulent case, by a factor of 20.
Figure \ref{guv} right) 
 compares the spatio-temporal map of $M$ in both laminar and turbulent cases - for  contours corresponding to 90\% of the mean value.
It is clear that the distribution is widely different in the laminar and the turbulent case, with a larger spectrum of spatio-temporal scales in the latter case. 

\begin{figure}
\centering
\begin{tabular}{cc}
\includegraphics[trim=8cm 2cm 8cm 5cm, clip, height=4.5cm]{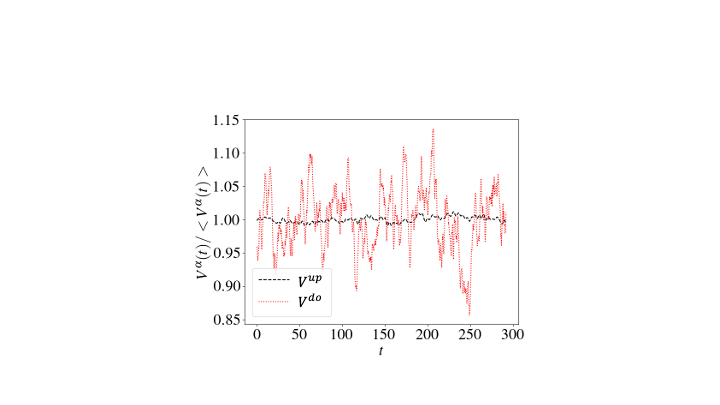} &
\includegraphics[trim=7cm 2cm 7cm 2cm, clip, height=4.5cm]{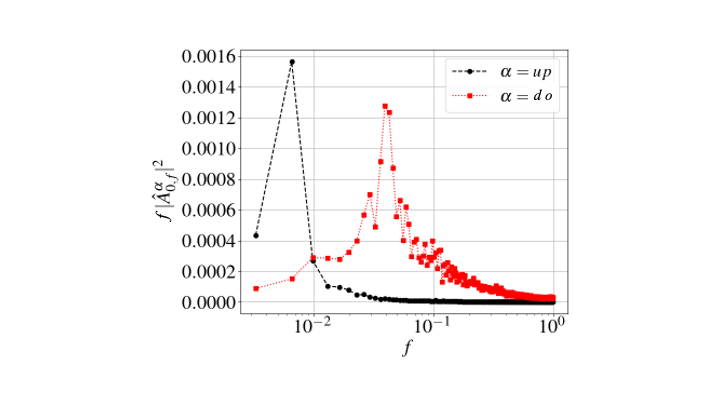} \\ 
\end{tabular}
\caption{ Left) Temporal evolution of the backflow volumes $V^{up}$ and $V^{do}$ (normalized by their mean value) upstream and downstream of the step in the laminar case.
Right) Pre-multiplied frequency spectra of the upstream and downstream back flow volumes 
$f |\hat{A}_{0}|^2$ in the laminar case ($V^\alpha$ is directly proportional to $\hat{A}_0^\alpha$). The spectra have been normalized by their variance.} 
\label{circulation}
\end{figure}

As in the turbulent case, the back flow area can be measured both upstream and downstream of the step. 
The evolution of the recirculation volumes is represented in figure \ref{circulation} left).
Figure \ref{circulation} right) represents the normalized spectra of the backflow areas.
The upstream spectrum is characterized by  a very long time scale, while that of the
downstream volume is characterized by a peak at about $f=4$ $10^{-2}$, which is similar to the turbulent case.

\begin{figure} \centering
\begin{tabular}{c}
\includegraphics[trim=0cm 0 0cm 0, clip, height=6cm]{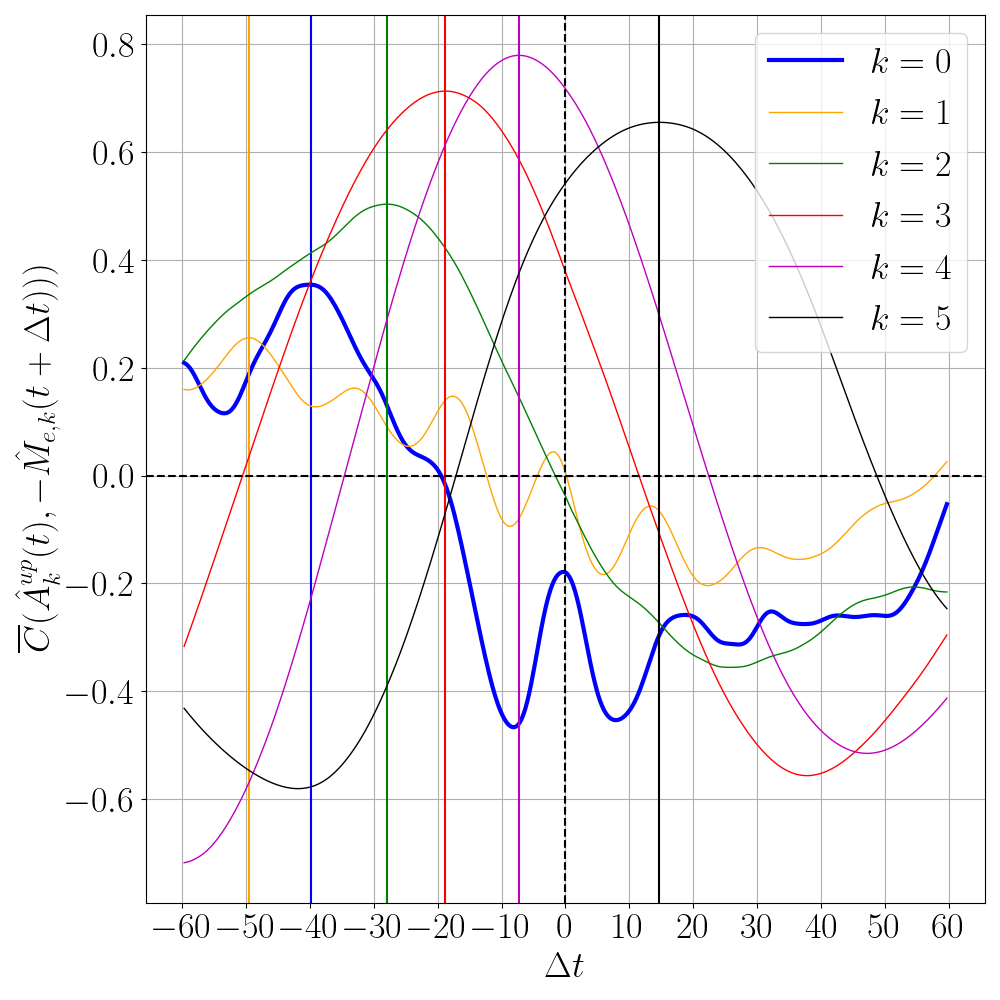}
\includegraphics[trim=0cm 0 0cm 0, clip, height=6cm]{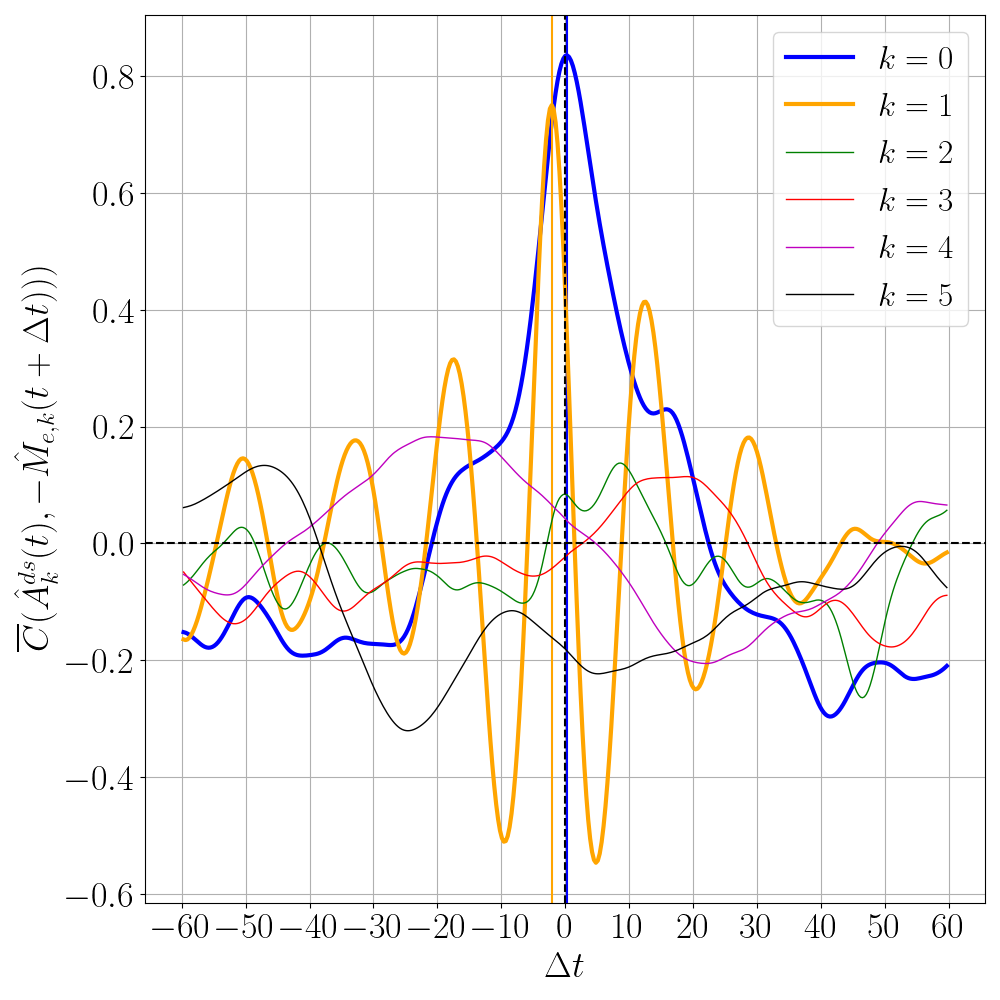}
\end{tabular}
\caption{ Cross-correlation coefficient between the spanwise Fourier modes of the backflow area $\hat{A}_k^\alpha$ and the 
spanwise Fourier modes of the corner momentum deficit $-\hat{M}_k$ for
the upstream recirculation (left $\alpha=up$) and the downstream recirculation (right, $\alpha=ds$).  } 
\label{spanwisecorrel}
\end{figure}

As suggested by the characteristic structure shown in figure \ref{structurelam}, there appears to be a direct connection between the upstream recirculation bubble and the modulation of the momentum deficit associated with the ejections.
For each wavenumber $k$,
figure \ref{spanwisecorrel} compares the cross-correlation coefficients between the spanwise Fourier components of the
momentum deficit $-\hat{M}_k$ with the Fourier component of the  upstream backflow area $\hat{A}_k^{up}$ (left) and the downstream backflow area
$\hat{A}_k^{do}$ (right) for different time delays.
The most energetic modes $k=3,4,5$ of the upstream backflow area are very well correlated
with the corresponding modes of the momentum deficit with negative (except for $k=5$), long time delays, which are consistent with the origin and 
the low intensity of the ejection mechanism.
Interestingly, the correlation between the modes and the downstream circulation is very high for both the average $k=0$ and first modulation 
$k=1$ with maximum coefficients of 0.8 and 0.7.  This suggests that, even if it is of very small magnitude, the ejected fluid at the step corner has a stronger influence on the dynamics of the downstream recirculation  than in the turbulent case, where the maximum correlation was found to be about 0.6  for $k=0$ and was not found to be significant for $k=1$. 
It appears that in the laminar case, the absence of external perturbations strengthens the connection  between the ejections from the upstream recirculation and the downstream recirculation.    The upstream zone acts as a supplier of low-speed momentum fluid that is ejected across the step and globally
influences the development of  the downstream shear layer originating at the step corner.


\subsection{Downstream region}

To characterize the development of the downstream recirculation and reattachment region, we followed the approach of \citet{kn:fang19}, which relied on
the principal stretching line and the principal stretching value, hereafter referred as PSV and denoted $\Psi$. 
At any time and any given streamwise location,  the principal stretching value is defined as  the largest eigenvalue of the instantaneous spanwise-averaged velocity gradient tensor.
We thus define
\begin{equation}
\Psi(x,t) = \mathrm{Max}_y \lambda_{\mathrm{max}} (\nabla \UU(t)) 
\end{equation}
where $ \UU$ represents the spanwise-averaged velocity field. 
The location of the maximum $y_m$ is defined as
\begin{equation}
y_m(x,t) = \mathrm{ArgMax}_y \lambda_{\mathrm{max}} (\nabla \UU(t)) 
\end{equation} 
Monitoring the evolution of the eigenvalue $\Psi(x,t)$ and its vertical location $y_m$  as a function of the downstream position provides a spatio-temporal characterization of the downstream recirculation bubble. 

\begin{figure}
\centering
\begin{tabular}{cc}
\includegraphics[trim=0cm 0 0cm 0, clip, height=5cm]{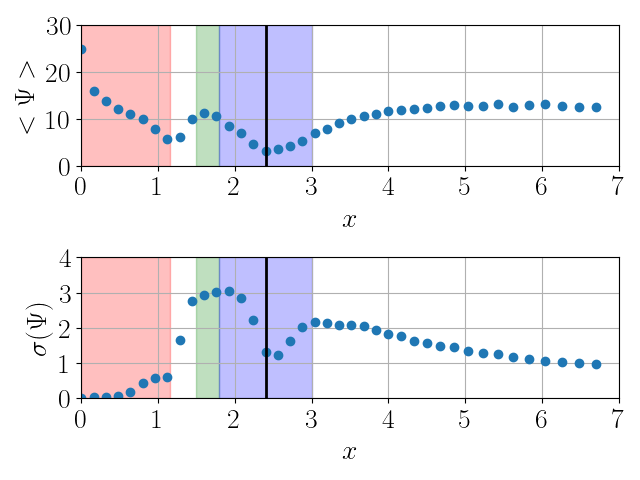} &
\includegraphics[trim=0cm 0 0cm 0, clip, height=5cm]{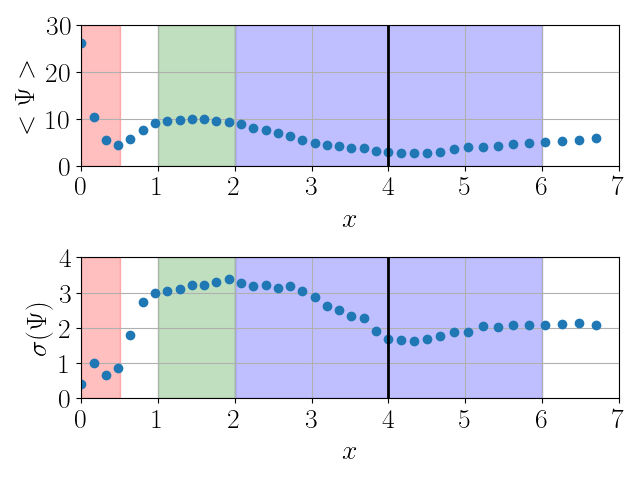} \\
\includegraphics[trim=0cm 0 0cm 0, clip, height=5cm]{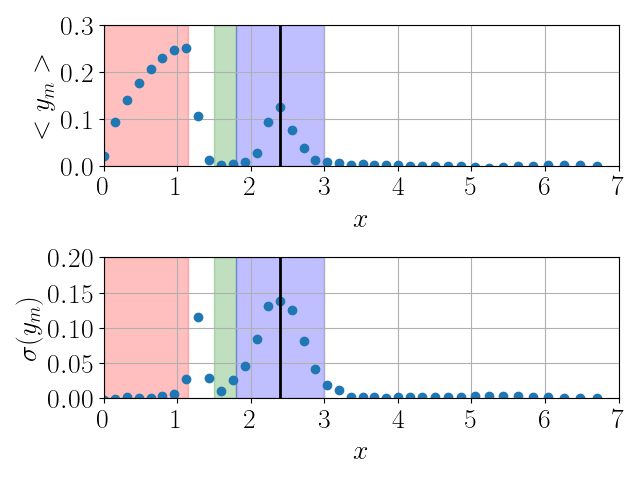} &
\includegraphics[trim=0cm 0 0cm 0, clip, height=5cm]{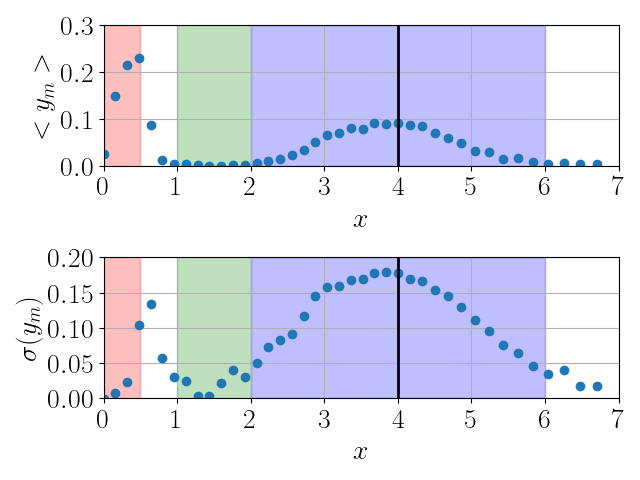} \\
\end{tabular}
\caption{ Statistics of the principal stretching value $\Psi$ and maximum location $y_m$ in the laminar (left) and turbulent (right) case. First row: time averaged value $<\Psi>$; second row: standard deviation $\sigma(\Psi)$; third row: mean value of the maximum location $<y_m>$; fourth row: standard deviation of the maximum location $\sigma(y_m)$. The different zones are described in the text.} 
\label{PSL}
\end{figure}

The first two rows of figure \ref{PSL} show the time average of $\Psi$ and its standard deviation 
$\sigma(\Psi)$ as a function of $x$ for laminar  and turbulent inflow conditions corresponding respectively to the left and the right columns of the figure. 
The next two rows of Figure \ref{PSL} represent the mean value of the location $<y_m>$ and its standard deviation $\sigma(y_m)$. 
For both types of conditions, the range of values spanned by $<\Psi>$ and $\sigma(\Psi)$ is essentially the same. 
Their  evolution reflects a similar organization of the
downstream recirculation for the laminar and turbulent cases. 
In both cases it can be divided into  4 stages, represented by color patches in figure \ref{PSL}, 
 however the spatial extent of each stage is different for the laminar and turbulent cases.
\begin{itemize}
\item The first stage (red patch) extends from the corner to $x=0.5$ and $x=1.2$ in respectively the laminar and turbulent case. It corresponds to the development of the shear layer as indicated by the location $y_m$, with a decrease of $<\Psi>$ and relatively low values of its standard deviation.
This stage is much shorter in the turbulent case as the strong ejections perturb the shear layer development.

\item The second stage (white patch) is an intermediate step, it is characterized by a moderate increase of $<\Psi>$ and a sharp increase of its fluctuations. 
The location of the principal stretching value drops towards the wall in a intermittent fashion, as shown by the peak in $\sigma(y_m)$. It is roughly the same for the laminar and turbulent case. 

\item The third stage (green patch) extends over 0.5 step heights in the laminar case and
one step height in the turbulent case. The mean and the standard deviations of the principal stretching value both reach a plateau, and the maximum location is located at the wall.

\item The last stage (blue patch) corresponds to the intermittent reattachment region, characterized by a slow decay of both the mean and standard deviation of the principal stretching value until the mean reattachment point, and a slow increase downstream. The location of the maximum moves away from the wall on average and reaches a maximum at the mean reattachment location. The extent of this region is about 1.6 units for the laminar case
and 4 time units for  the turbulent case. The location of the maximum  also takes higher values in the turbulent case.
\end{itemize}

To sum up, the laminar case is characterized by an extended region at the front of the recirculation where the shear layer develops with few perturbations, owing to the steady feature of the inflow, and a reattachment region of limited extent. The turbulent case displays a much larger intermittent reattachment region, along with a significantly reduced shear-layer region, which is likely to be a consequence of the more intense low-speed ejections.

\begin{figure}
\centering
\begin{tabular}{cc}
\includegraphics[trim=0cm 0 0cm 0, clip, height=5cm]{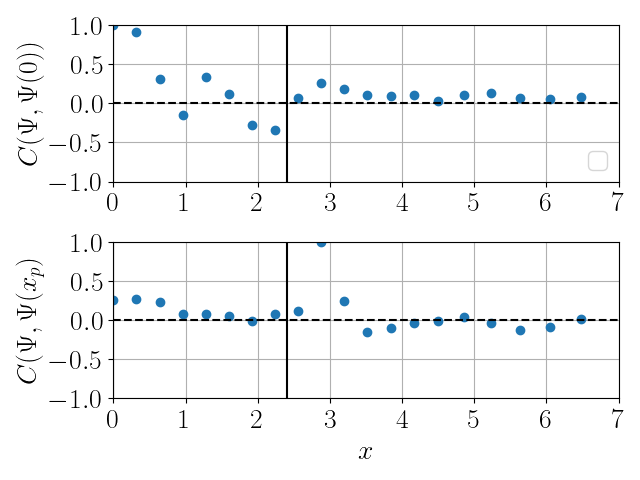} &
\includegraphics[trim=0cm 0 0cm 0, clip, height=5cm]{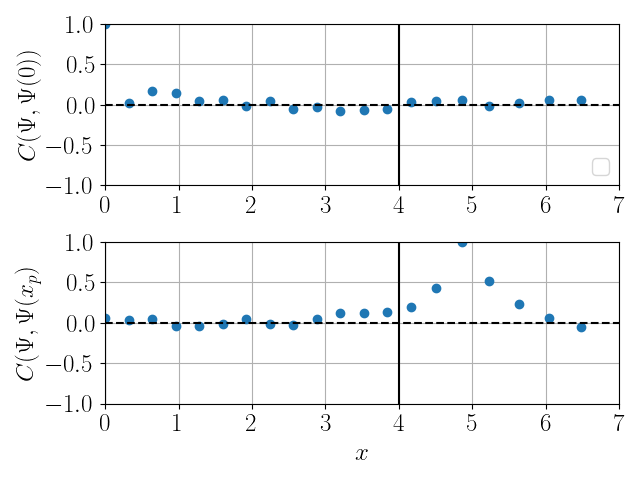} \\
\end{tabular}
\caption{ Spatial auto-correlation  $C(\psi(x_0),\psi(x))$ of the principal stretching value $\Psi$ in the laminar (left) and  turbulent (right) case ; top row:  $x_0=0$; bottom row: $x_0=3$ (left column, laminar case) and $x_0=4$ (right column, turbulent case). } 
\label{PSLcorrel}
\end{figure} 

Figure \ref{PSLcorrel} shows the spatial auto-correlation 
$C(\psi(x_0),\psi_x)$ of the PSV values at a streamwise location $x_0$ and at other streamwise locations $x$ for the laminar (left column) and the turbulent case (right column).  The top row corresponds to the step corner $x_0=0$ and the bottom row to a  location immediately downstream of the mean reattachment point.
As expected, in both cases at the step corner, the correlation is large in the shear layer developing at the corner.  However, evidence of substantial correlation with the PSV at the origin in the downstream recirculation only persists in the laminar case.
The botton row of figure \ref{PSLcorrel} shows the autocorrelation in the vicinity of the reattachment region. Both laminar and turbulent cases display limited correlation lengths, with larger ones in the turbulent case, which appears to scale with the increase in the size of the recirculation.

\subsection{Global POD modes in the laminar case}

To characterize the  organization of the most energetic fluctuations in the domain, POD was applied 
to the full domain $-6 < x < 7$.
Since the energy is very low in the upstream region, the restriction of the dominant 
POD modes to the downstream region is  found to be equivalent to the modes obtained by limited application of POD to the downstream region  $0 < x < 7$.

\begin{figure}
\begin{tabular}{c}
\includegraphics[height=6cm]{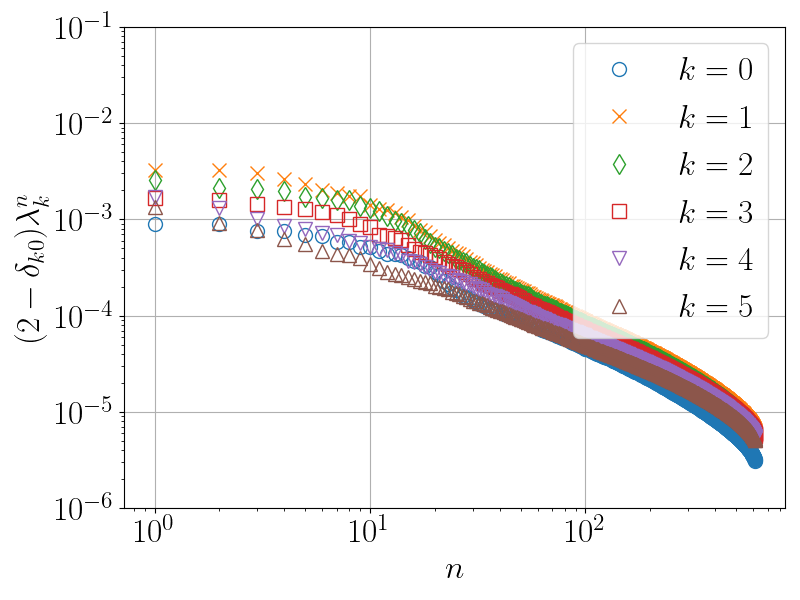}   \\ 
\end{tabular}
\caption{  POD spectrum $\lambda_k^n$ in the full domain 
for the largest spanwise wavenumbers $k \in \{0, \ldots 5\}$.
The eigenvalues are rescaled by the factor $2-\delta_{k0}$ to account for the
contribution of positive and negative wavenumbers. }
\label{lambda}
\end{figure}

\begin{figure}
\begin{tabular}{ccc}
 $Re[\Phi_1^{n,1}]$ & $Re[\Phi_1^{n,2}]$ & $Re[\Phi_1^{n,3}]$ \\
 \includegraphics[trim=0.4cm 0cm 5cm 1.3cm, clip, height=3.0cm]{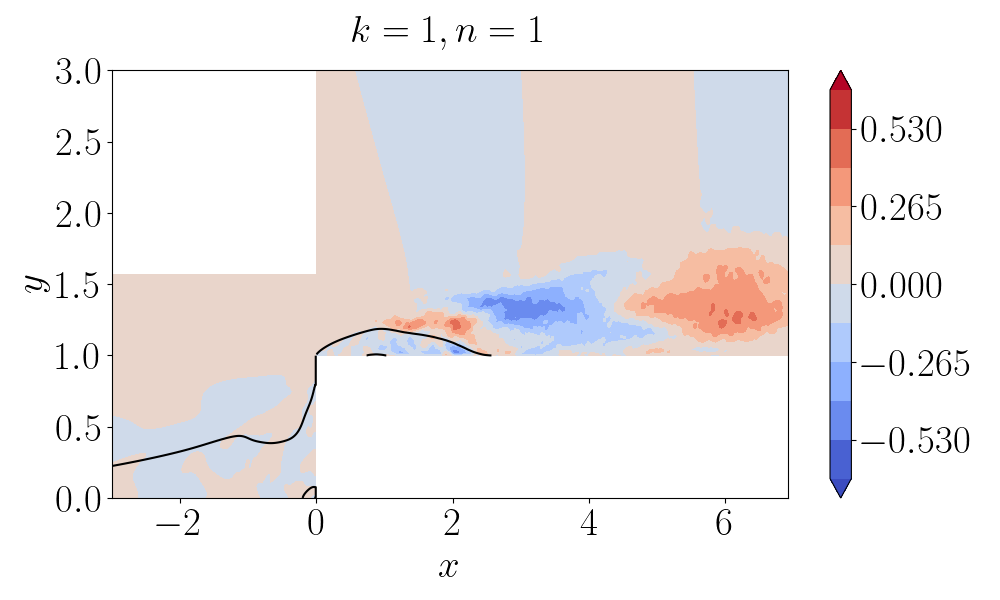}   &
\includegraphics[trim=0.cm 0cm 5cm 1.3cm, clip,height=3.0cm]{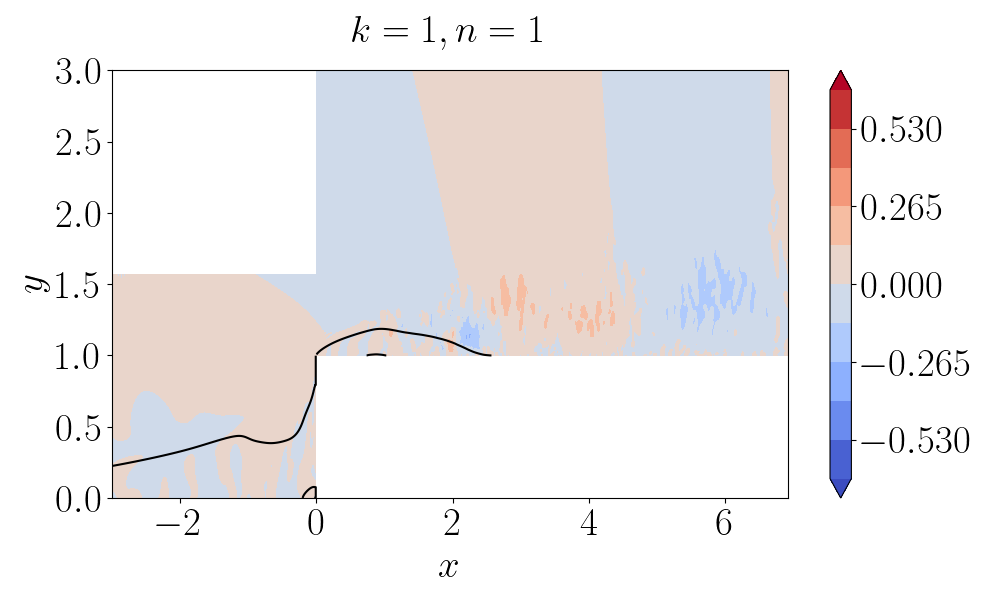}   &
\includegraphics[trim=0.cm 0cm 1cm 1.3cm, clip,height=3.0cm]{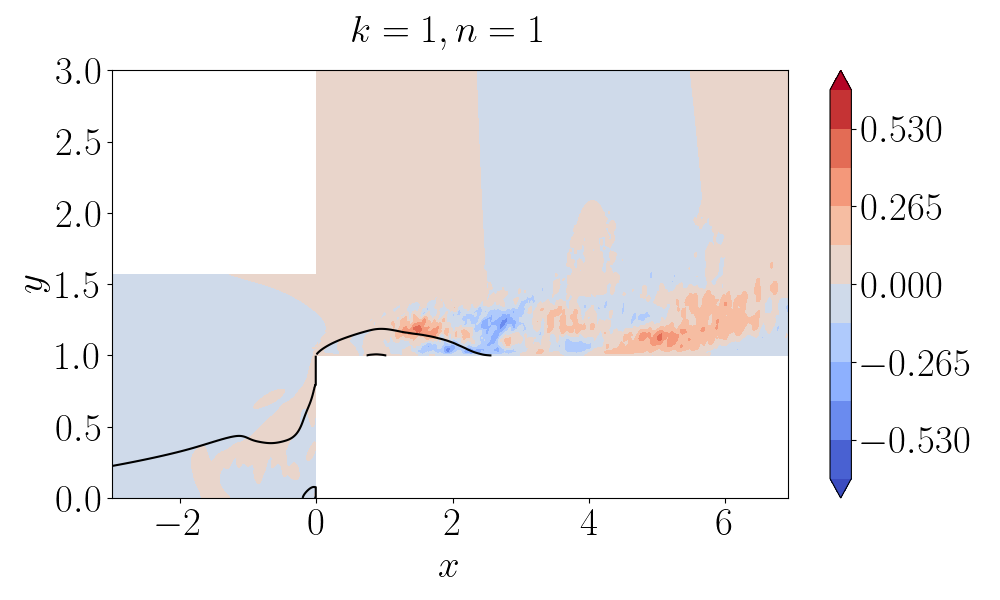}   \\
 \includegraphics[trim=0.4cm 0cm 5cm 1.3cm, clip,height=3.0cm]{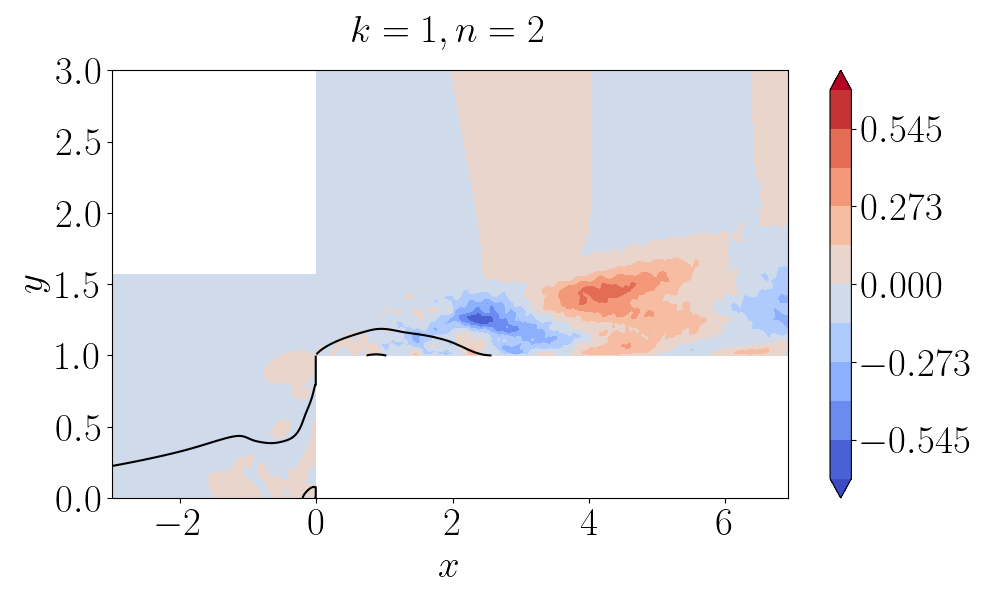}   &
\includegraphics[trim=0cm 0cm 5cm 1.3cm, clip,height=3.0cm]{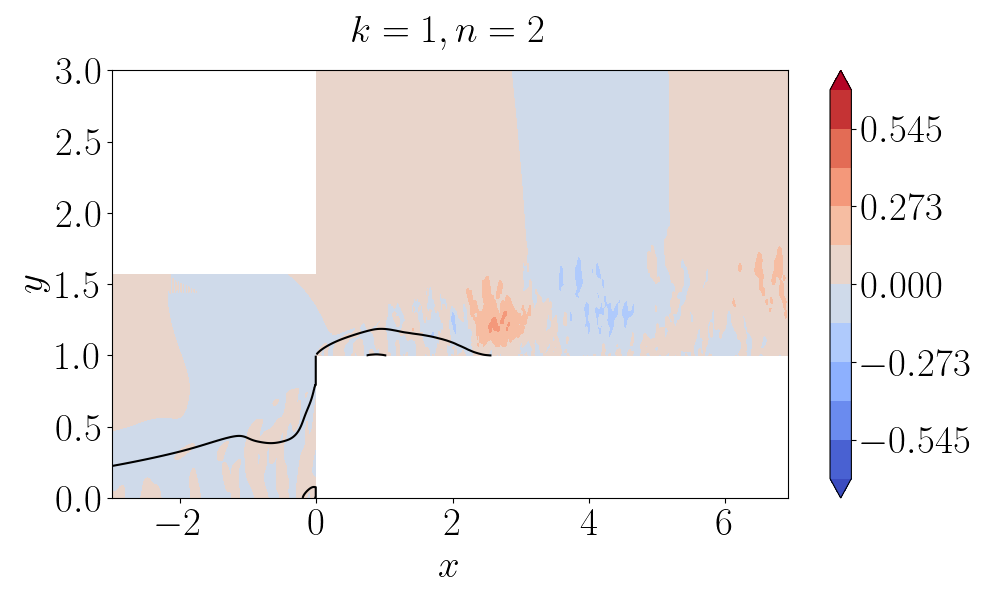}   & 
\includegraphics[trim=0cm 0cm 1cm 1.3cm, clip,height=3.0cm]{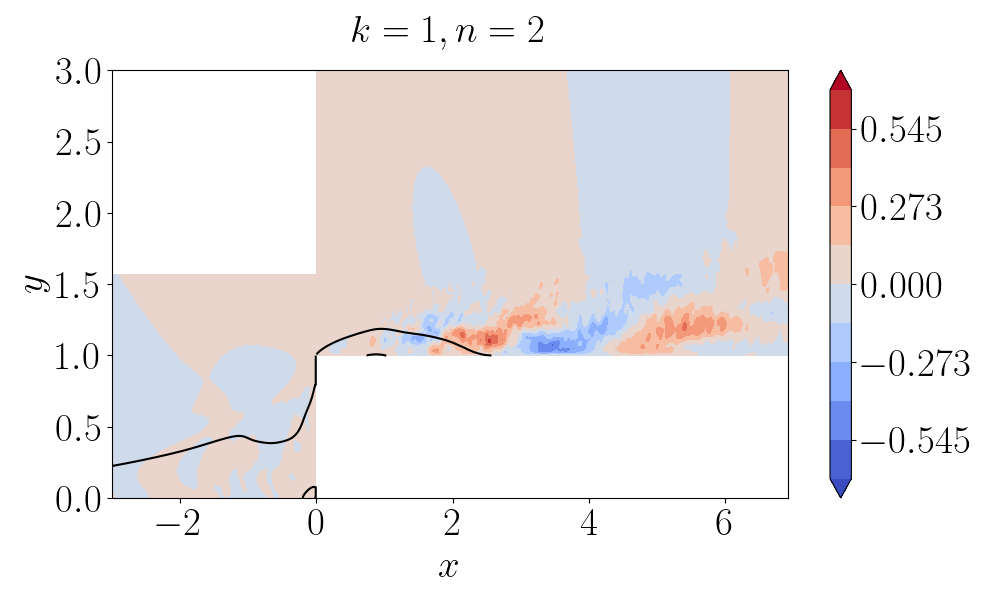}   \\
 \includegraphics[trim=0.4cm 0cm 5cm 1.3cm, clip,height=3.0cm]{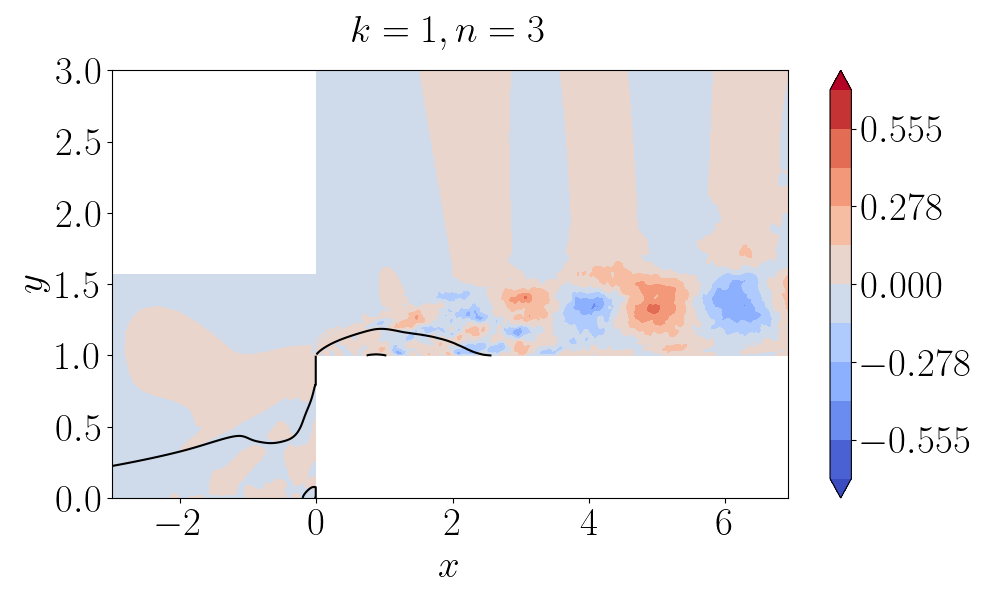}   &
\includegraphics[trim=0cm 0cm 5cm 1.3cm, clip,height=3.0cm]{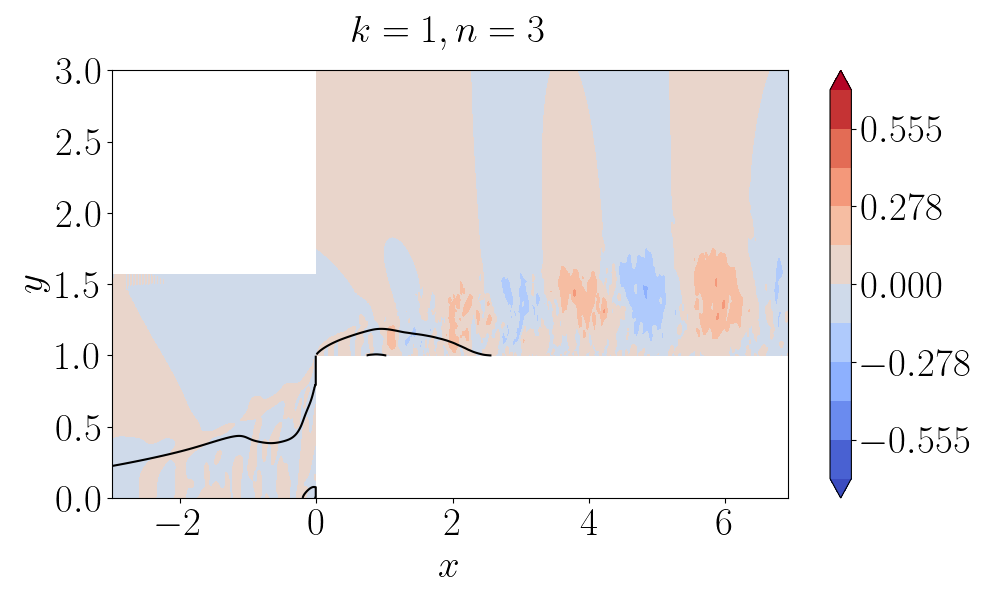}   &
\includegraphics[trim=0cm 0cm 0cm 1.3cm, clip,height=3.0cm]{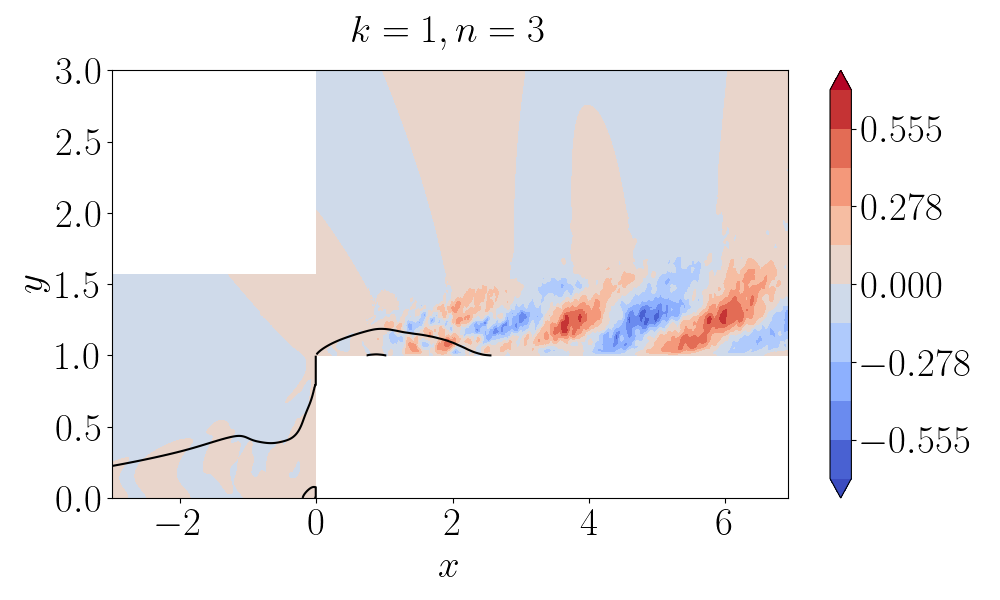}   \\
\includegraphics[trim=0.4cm 0cm 5cm 1.3cm, clip,height=3.0cm]{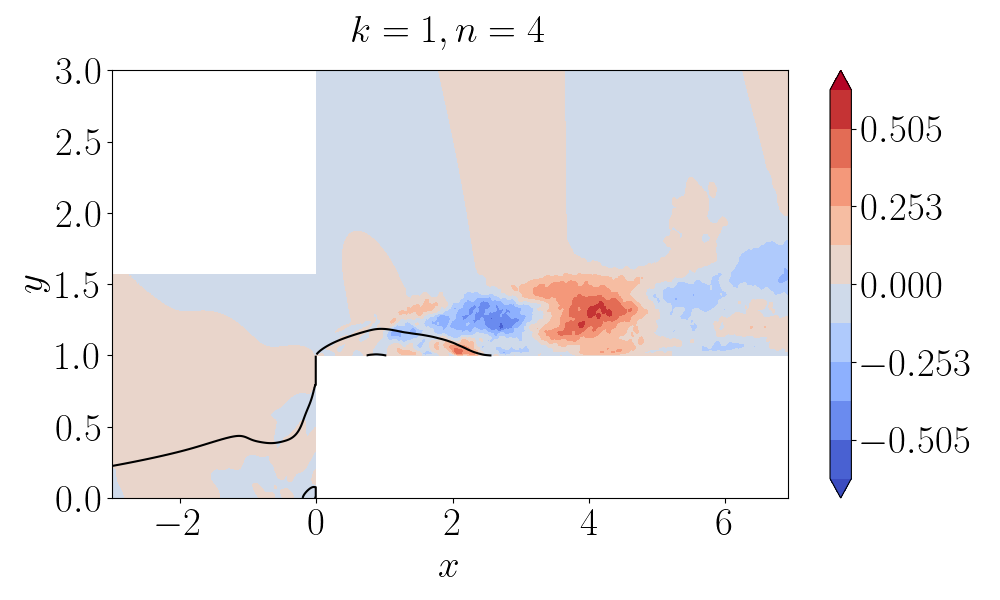}   &
\includegraphics[trim=0cm 0cm 5cm 1.3cm, clip,height=3.0cm]{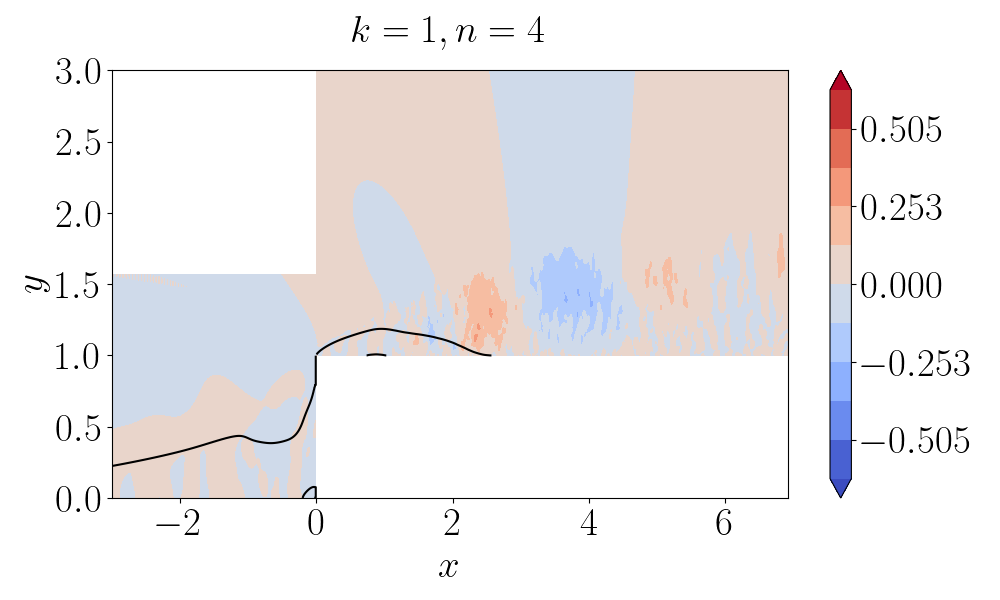}   &
\includegraphics[trim=0cm 0cm 0cm 1.3cm, clip,height=3.0cm]{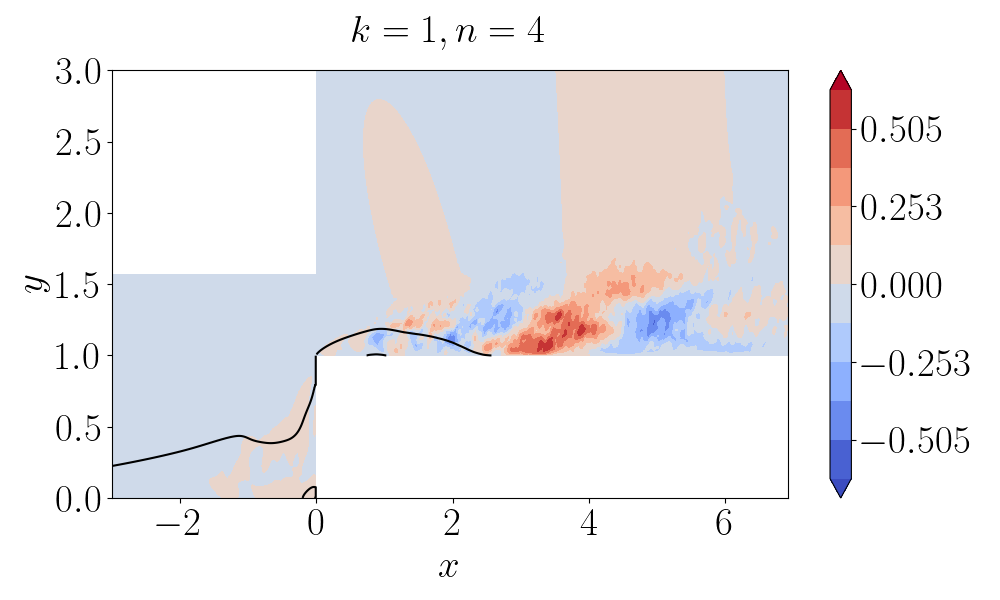}   \\
 \includegraphics[trim=0.4cm 0cm 5cm 1.3cm, clip,height=3.0cm]{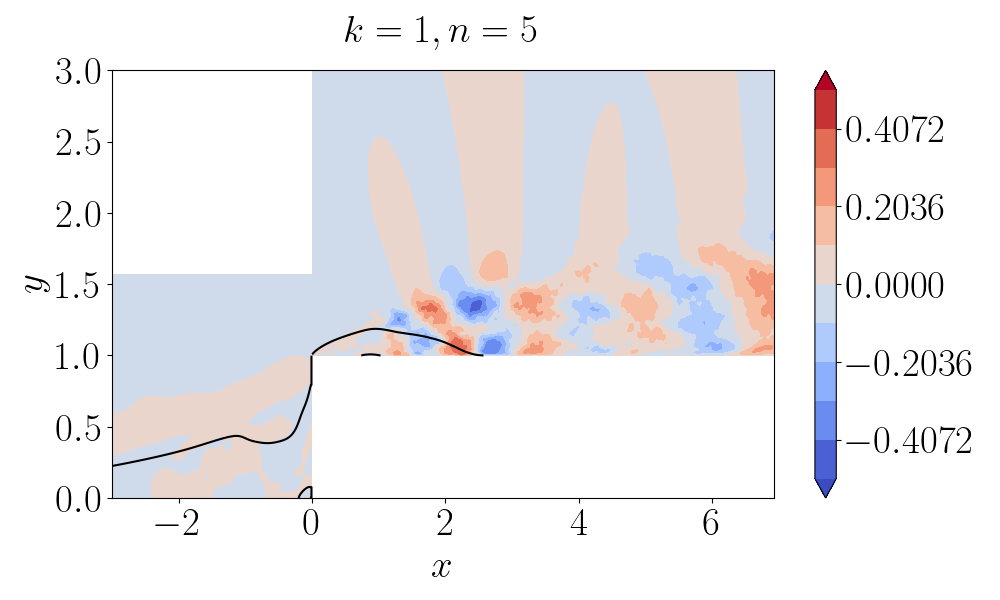}   &
\includegraphics[trim=0cm 0cm 5cm 1.3cm, clip,height=3.0cm]{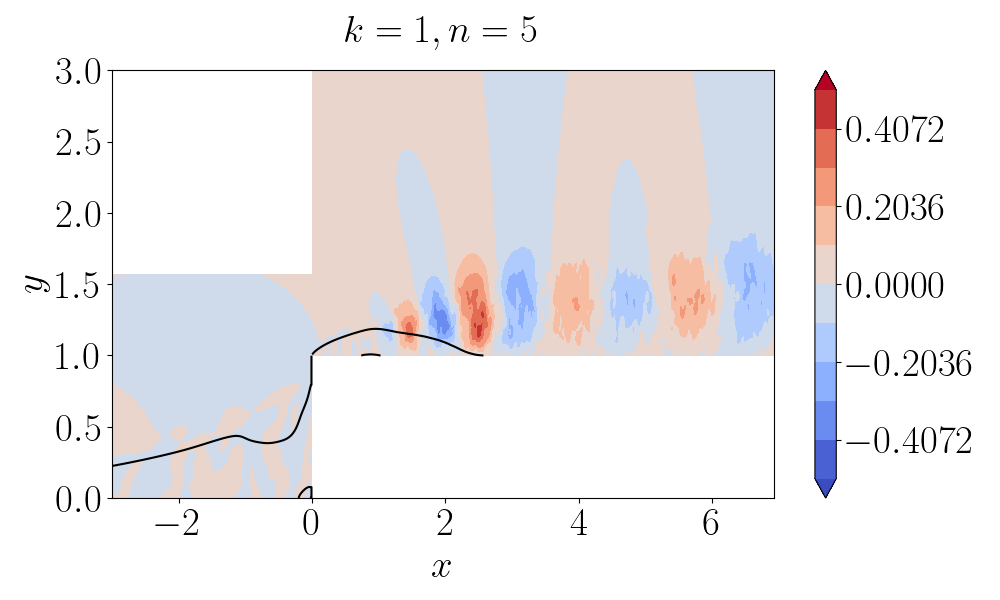}   &
\includegraphics[trim=0cm 0cm 0cm 1.3cm, clip,height=3.0cm]{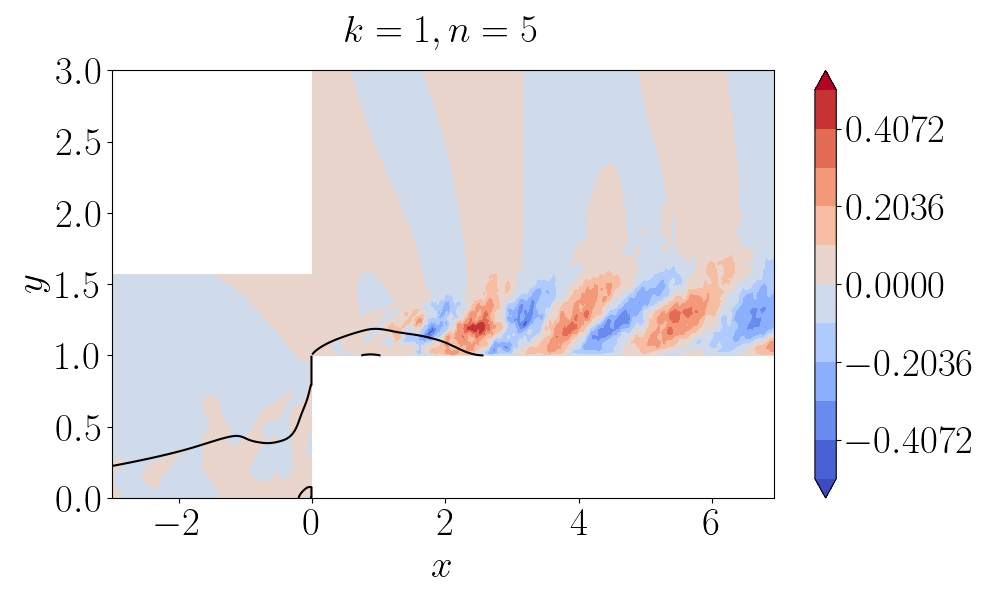}   \\
 \includegraphics[trim=0.4cm 0cm 5cm 1.3cm, clip,height=3.0cm]{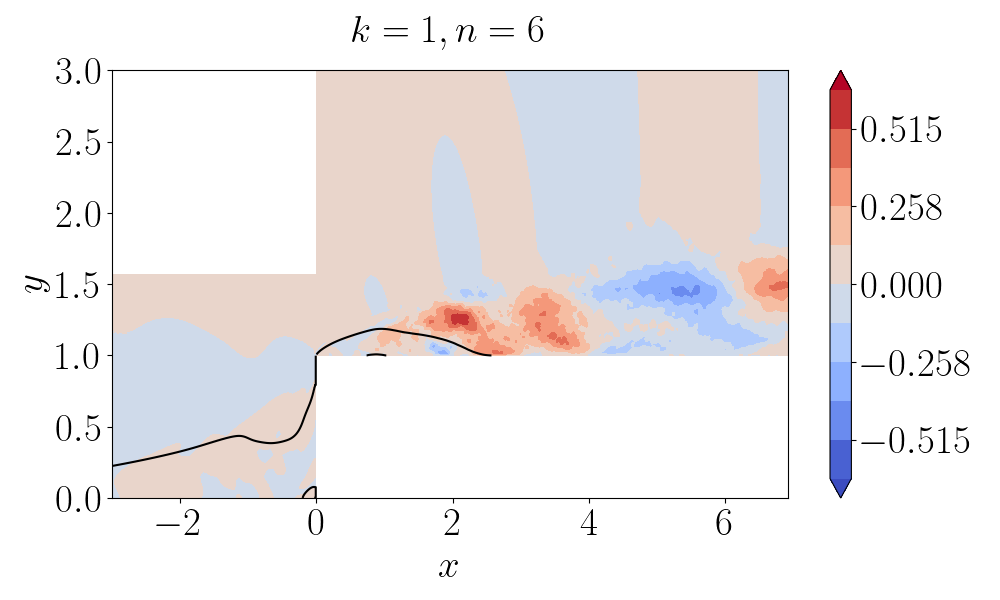}   &
 \includegraphics[trim=0.4cm 0cm 5cm 1.3cm, clip,height=3.0cm]{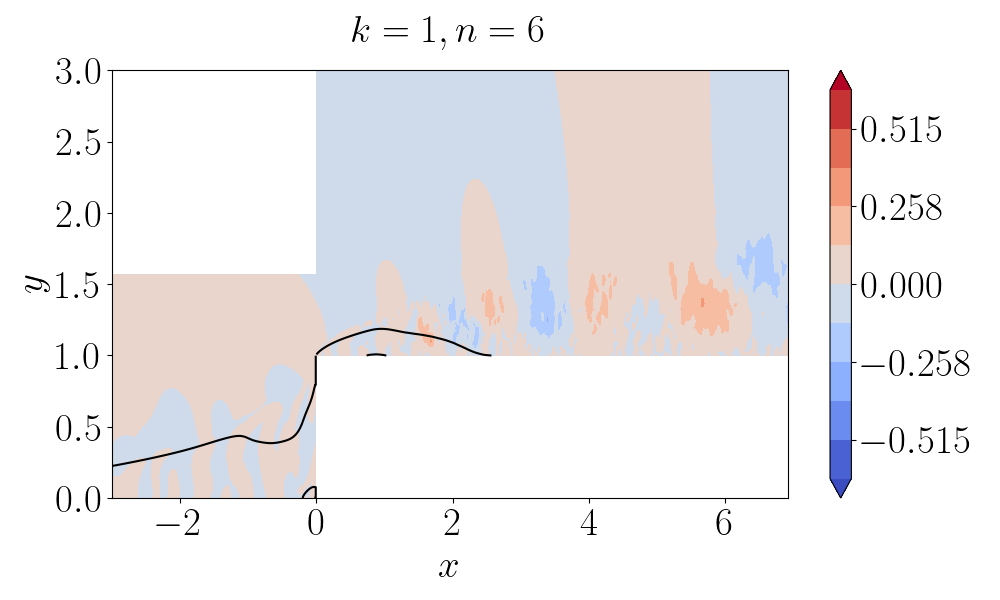}   &
 \includegraphics[trim=0.4cm 0cm 0cm 1.3cm, clip,height=3.0cm]{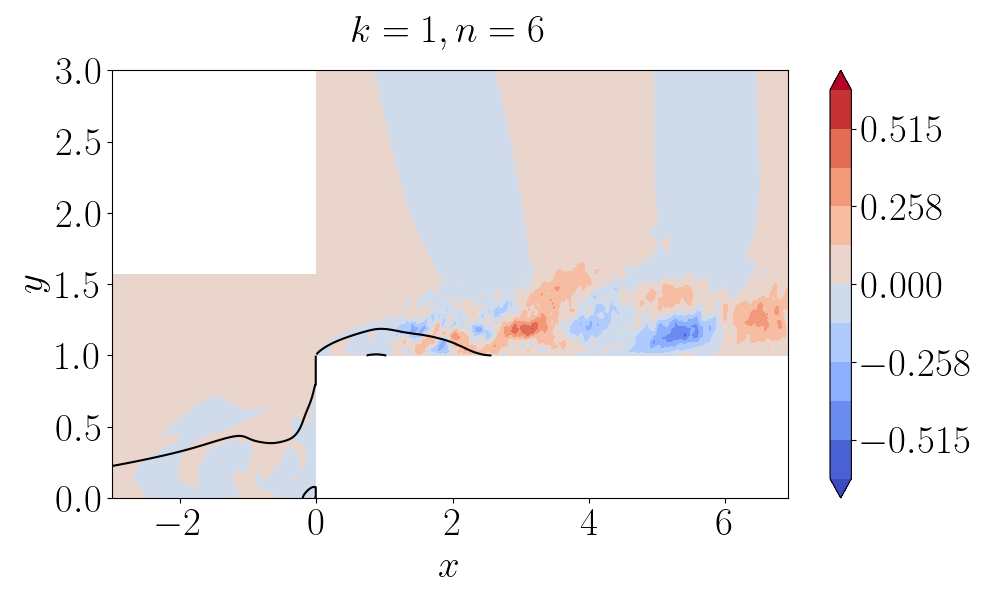}   \\ 
\end{tabular}
\caption{  POD eigenmodes $Re[\pphi_{1}^n]$, $n=1, \ldots, 6$. From left to right: streamwise, vertical and spanwise component of
the mode $n$ on the n-th row. The black line represents the contour $<U>=0$.  }
\label{modek1n1}
\end{figure}

The POD spectrum plotted in figure \ref{lambda}  shows that the most unstable wavenumber identified  by linear stability analysis $k=1$ is also the most energetic one, which was also observed in the turbulent case \citep{kn:podvinfraigneau24}. 
The hierarchy of the next most energetic wavenumbers is also
similar, except for the relative importance of mode $k=0$, which suggests a different organization of the energy transfer between the modes.
The modes  corresponding to the dominant wavelength $k=1$ are represented in figure \ref{modek1n1}
(only the real part of the modes is shown). 
They mainly  display the characteristic of convective structures
associated with three-dimensional vortices shed from the downstream recirculation. 

\section{Linear dynamics}

We now consider models for the dominant amplitudes of the POD modes. 
We first review the POD-Galerkin approach then present an alternative modelling approach based on DMD.

\subsection{POD-Galerkin models}
\label{sec:galerkin}

We briefly review the principles of derivation of the POD-Galerkin model that were applied in \cite{kn:podvinfraigneau24}.
By construction, the eigenfunctions  $\Phi_k^n$ naturally satisfy the incompressibility condition since they can be expressed as a linear combination of the snapshots, and constitute an orthogonal basis to represent the flow.
A dynamical system can thus be built from the momentum equation by projecting the momentum conservation  equation onto the basis of eigenfunctions $\Phi_k^n$.
For ease of notation we will note indifferently the general term of a matrix $L_{nm}$ or $L[n,m]$.

For a given spanwise wavenumber $k$,  the general form of a model for the evolution of the $N$ most energetic POD amplitudes $a_k^n$  is given by 
\begin{equation}
\dot{a}_k^n = L_k[n,m] a_k^m + L_k^D[n,m] a_k^m + Q_{kk'}^{nmp} a_k^m a_{k-k'}^p + T_k^n
\end{equation}
where  tensor notation is used, and
\begin{itemize}
\item  
 $L_k[n,m]$ represents the interaction with the mean flow,
that is the convection of the fluctuations by the mean flow, as well as the stretching and compression  of the fluctuations by action of the mean shear.
\begin{equation}
L_k[n,m]=  - \sqrt{\frac{\lambda_k^m}{\lambda_k^n}}\iint \left (<U_j> \nabla_{k,j} \phi_{k}^{m,i} + \phi_{k}^{m,j} \nabla_{k,j} <U_i> \right ) 
 \phi_k^{n,i*} dx dy.
\end{equation}
where we define the gradient in spanwise Fourier space as 
$\nabla_{k,i} = \frac{\partial}{\partial x_i}$ for $i=1,2$ and
$\nabla_{k,3}= ik $ for $i=3$.
We note that tensor notation is used for indices $i$ and $j$.

\item  $L_k^D[n,m]$ corresponds to the viscous diffusion term
\begin{equation}
L_k^D[n,m] =  \frac{1}{Re} \sqrt{\frac{\lambda_k^m}{\lambda_k^n}} \iint \nabla_{k,jj}^2 \phi_k^{m,i} \phi_k^{n,i*} dx dy
\end{equation}

\item $Q_{kk'}^{nmp}$ represents the quadratic terms 
\begin{equation}
Q_{kk'}^{nmp} =   - \sqrt{\frac{1}{\lambda_k^n}} \iint \left ( \sqrt{\lambda_{k'}^m\lambda_{k-k'}^p} \phi_{k'}^{m,j} \nabla_{k-k',j} \phi_{k-k'}^{p,i} + \sqrt{\lambda_{k'}^m\lambda_{k-k'}^p}
\phi_{k-k'}^{m,j} \nabla_{k',j} \phi_{k'}^{p,i} \right) \phi_k^{n,i*} dx dy,
\end{equation}

\item $T_k^n$ 
represents a closure term that accounts for the effect of the modes that are excluded from the truncation 
\begin{equation}
T_k^{n} =  \int \hat{\tau}_k^i \phi_k^{m,i*} dx dy  - Q_{kk'}^{nmp} a_k^m a_{k-k'}^p,
\end{equation}
where $ \hat{\tau}_k^i $ is the Fourier transform of the nonlinear term $ u_j \frac{\partial u_i}{\partial x_j}- <U_j> \frac{\partial <U_i>}{\partial x_j}$.
\end{itemize}

\subsection{The mean-flow-based model}

Due to the discrepancy between the energy of the mean flow and that of the individual Fourier modes, quadratic terms in the model were found to be small and were therefore neglected.
The closure term $T_k^n$ is generally modelled based 
on the Heisenberg hypothesis, according to which the effect of unresolved modes is to dissipate  the energy created
at large scales. It thus reads
\begin{equation}
T_k^{n} = \nu_T L_k^D[n,m] a_k^m 
\end{equation}
where $\nu_T$  represents an eddy viscosity, which can be modelled as a constant or a time-dependent function.

As in \citet{kn:podvinfraigneau24}, it  was found for the dominant spanwise wavenumber $k=1$ that the matrix $L_k^D $
is close to a purely real isotropic matrix $L_k^D \approx -d I  $ where $I$ stands for
the identity matrix, 
and $d=0.030$ (with fluctuations of 15\%).
If $\nu_T$ is constant, this means that the full model can be considered to be linear as a first approximation and that its eigenvalues should have the same imaginary parts
as those of the mean-flow-based operator $L_k$.
Moreover, if the energy of the POD amplitudes is assumed to be stationary, the real part of the spectrum is expected to be zero. 

A good approximation of the model can therefore be obtained by  building a modified version $L_1^0$ 
of the linear term $L_k$ 
based  from the spectral decomposition of $L_k$,
\[ L_k = \cV D \cV^{-1}\]
where $D$ is the diagonal matrix containing the eigenvalues $\mu_j, j=1, \ldots, N$  on its diagonal
and $cV$ is the eigenvector matrix.
The modified  operator $L_k^0$ is then defined as 
\[ L_k^0 = \cV D^0 \cV^{-1} \]
where $D^0$ is the diagonal matrix containing  the imaginary part of the eigenvalues $i Im[\mu_j], j=1, \ldots, N$.

This leads to the autonomous dynamical system  
\begin{equation}
\frac{d a_k^n}{d t}= L_k^0[n,m] a_k^m, 
\end{equation}
which should capture the main frequencies present in a set of the $N$ dominant POD amplitudes.

\begin{figure}
\centering
\begin{tabular}{c}
\includegraphics[trim=0cm 0 0cm 0, clip, height=10cm]{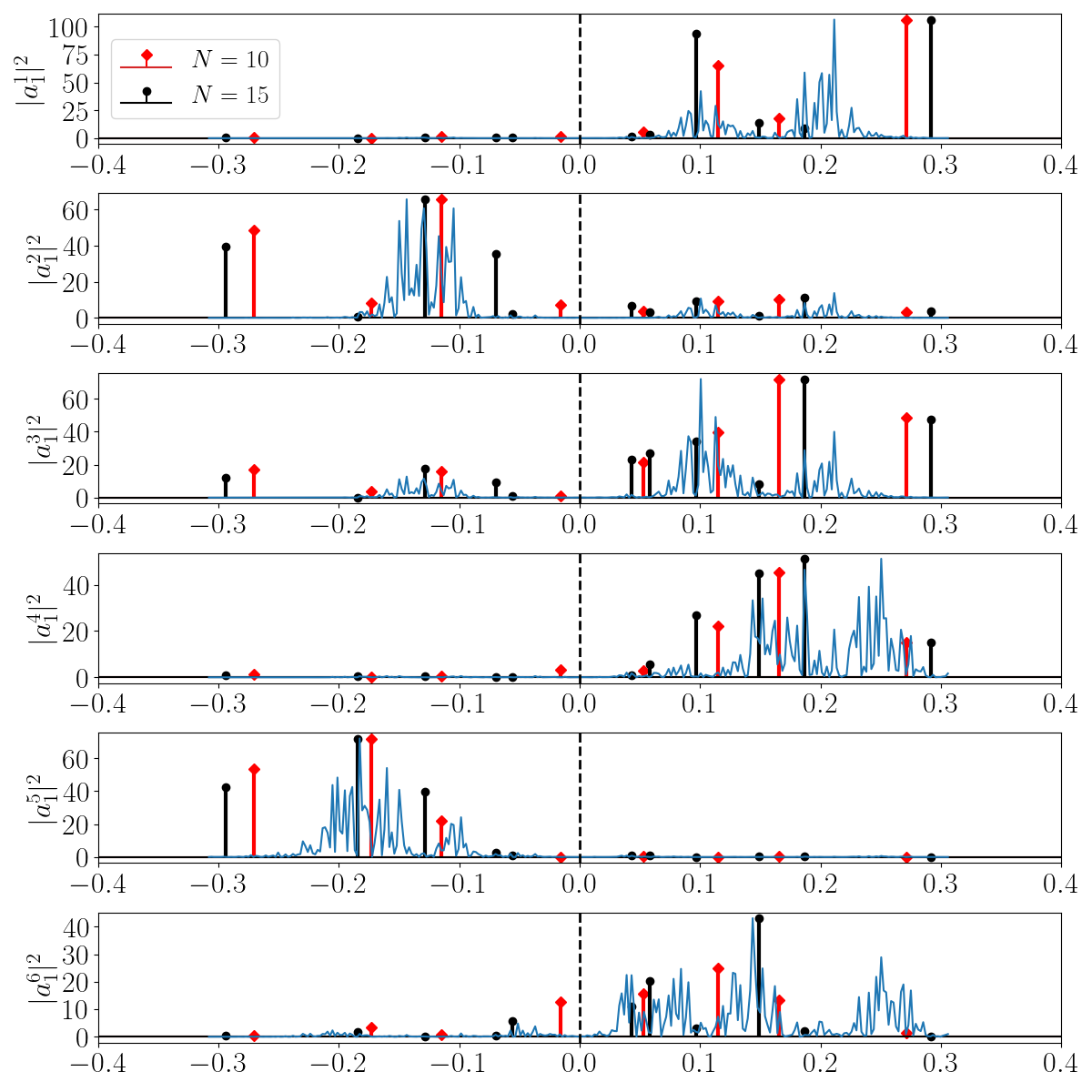}
\end{tabular}
\caption{ Temporal spectrum of the POD amplitudes $|\hat{a}_1^n|^2$ for the first six dominant amplitudes.
The black and red vertical bars correspond to the spectra of the modes predicted by the autonomous model based on 
$L_1^0$ for truncations of $N=10$ and $N=15$ modes respectively. }
\label{spectrumk1full}
\end{figure}

The spectrum of the first six dominant amplitudes $a_1^n, 1 \le n \le 6$ is represented in figure \ref{spectrumk1full}, along with the main frequencies predicted by the mean-flow-based operator $L_1^0$, which are also those of $L_1$, for two truncation sizes $N=10$ and $N=15$.
The modes are characterized by a mixture of frequencies in the range $[0, 0.4]$, which  are either predominantly 
negative or positive, depending on the phase of the modes. 
The main frequencies governing the evolution  
of the dominant POD amplitudes appear to be well predicted by those of the mean-flow-based operators $L_1^0$ and  $L_1$.

\begin{figure}
\centering
\begin{tabular}{c}
\includegraphics[height=6cm]{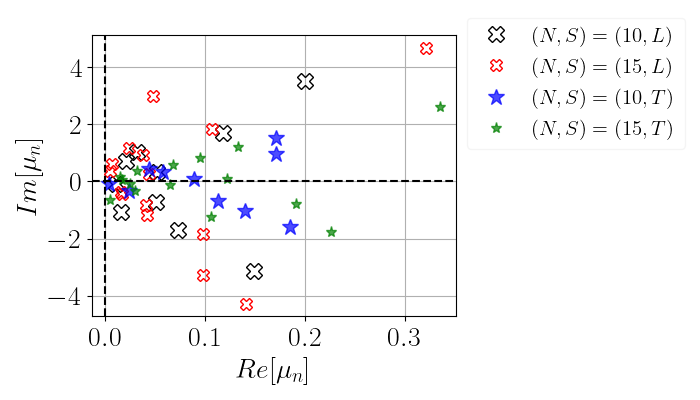}   \\ 
\end{tabular}
\caption{ Eigenvalues $\mu_n$, $n=1, ldots, N$  of the mean-flow based linear operator $L_1$ for the laminar case (crosses) and the turbulent case (stars) . }
\label{mueigenvalue}
\end{figure}

It therefore appears relevant to compare the respective mean-flow-based  operators $L_1$ for the laminar and the turbulent cases.
For both inflow conditions, Figure \ref{mueigenvalue} compares the real and imaginary parts of the eigenvalues of $L_1$  and the two truncation levels $N=10$ and $N=15$.
The type of inflow conditions is indicated by 
a state variable $S$, which respectively takes the value  'L' or 'T' for the laminar or turbulent case.
The real part of the eigenvalues is similar for both cases, while the imaginary part of the 
eigenvalues is larger by a factor of about 2 in the laminar case. This is consistent with the fact that in the laminar case the norm of the operator $L$  is larger by a factor of 2 to 3 compared with the turbulent case.
Examination of the dominant contributions to $L_1$ shows that a large contribution to $L_1$ is carried by 
convection of the fluctuations by the mean streamwise velocity. 
The reduced operator norm in the turbulent case correspond to more intense ejections in the turbulent case, resulting in a stronger momentum deficit.
In contrast, the real part of the eigenvalues remain of the same order for both laminar and turbulent cases, which could indicate that the turbulence generation mechanisms are relatively independent from the inflow conditions.

\subsection{DMD}

As an alternative to the POD-Galerkin approach, we now show how Dynamic Mode Decomposition (DMD) makes it possible 
to identify linear operators from the time series of the POD amplitudes.
We first give a brief review of the DMD method, then explain how it can be used to construct a time-dependent linear model (mDMD) which accounts for  nonlinearities.

\subsubsection{The DMD formalism}

Notations have only been slightly adapted from \citep{kn:schmid10}'s original paper, in order to
allow for definition of  DMD in the POD latent space instead of the usual physical space. 

Let us consider a  $N-$dimensional time sequence $\aaa(t)$ 
where $\aaa(t)=[a_k^1(t) a_k^2(t) \ldots a_k^N(t)]^T$, and assume
that this sequence can be obtained by integrating
an autonomous continuous linear system (indices will be dropped for the sake of simplicity)
\begin{equation}
\dot{\aaa}(t)= L \aaa.
\end{equation}
The formal solution of the system can then be expressed as
$\aaa(t)=\aaa(0)e^{L t}$.

If we consider the system is sampled at a rate $\Delta t$ and denote $\aaa_i=\aaa(i \Delta t)$,
an equivalent discrete formulation can be provided with a mapping operator $\LL= e^{L \Delta t}$
such that
\begin{equation}
\aaa_{i+1}= \LL \aaa_i.
\end{equation}

\begin{figure}
\begin{tabular}{c}
\includegraphics[height=8cm]{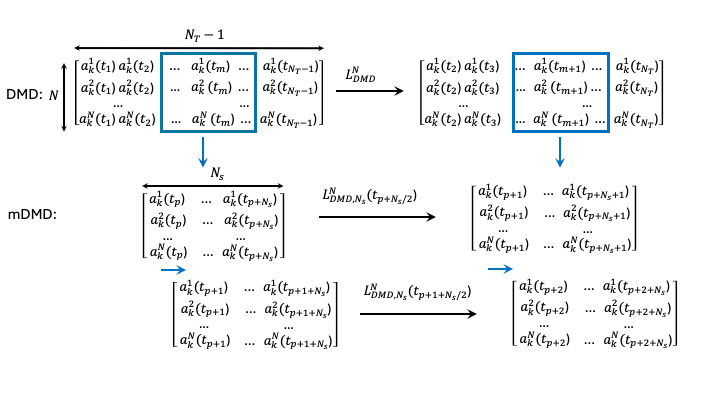}   \\ 
\end{tabular}
\caption{ Illustration of the DMD and mDMD procedure.}  
\label{mDMD}
\end{figure}

If we now consider a sequence of snapshots $[\aaa_0, \aaa_1, \ldots, \aaa_{N_s}]$,
the dynamic mode decomposition aims to identify the operator $\LL$ such  that
\begin{equation} A_2= \LL A_1      \end{equation}
where $A_2=[\aaa_{1},\ldots \aaa_{N_s}]$ and $A_1=[\aaa_{0}, \ldots \aaa_{N_s-1}]$.
The eigenvectors of the operator $\LL$ are called the dynamic modes.
\citet{kn:schmid10} showed that they can be extracted in a robust fashion by
carrying out a SVD decomposition of $A_1$
\begin{equation} A_1= \cU \Sigma W^H,   \end{equation}
where $\cU$ is a column-orthogonal matrix, $\Sigma$ is a diagonal matrix containing positive entries (the singular values), $W$ is an orthogonal matrix and $.^{H}$ stands for conjugate transpose (Hermitian transpose).
An operator of interest $\tilde{S}$ can thus be expressed as
\begin{equation} \tilde{S}= \cU^H L \cU = \cU^H A_2 W \Sigma^{-1}   \end{equation}
Let $\{\zeta_i\}$ and $\{b_i\}$ respectively be the  eigenvalues and eigenvectors of
$\tilde{S}$.
The eigenvalues $\mu_i$ and  eigenvectors   $\xi_i$ of $L$ 
are then given by
\begin{equation} \xi_i = \cU b_i \end{equation}
and
\begin{equation} \mu_i = \frac{\log \zeta_i}{\Delta t}. \end{equation}
Convergence of the procedure to the true values of the Koopman operator  $L$ was established by \cite{kn:arbabi17}.
If we compute the matrix $B$ of eigenvectors, and the diagonal matrix $\Lambda = diag([\mu_1, \ldots, \mu_{N_T}])$,
this means that a linear operator
$L_{DMD}$ to approximate the dynamics of $L$ can be reconstructed using
\begin{equation} L_{DMD}^N = B \Lambda B^{-1}. \label{LR} \end{equation}
This DMD-identified operator can then be used as a approximation of a continuous, non-autonomous model for the system, so that
\begin{equation} \frac{d \aaa}{dt} = L_{DMD}^N \aaa. \label{DMD} \end{equation}
The procedure is summarized in the top row of figure \ref{mDMD}.
It is important to note that the dimension of the operator is limited by the size of the truncation. 

\subsubsection{Moving DMD (mDMD) in POD space}

 In the general case, DMD is applied to a number of samples or snapshots  $N_s$ which is equal to $N_T-1$, where $N_T$ is the total number of snapshots in  the dataset, and a global operator $L_{DMD}^N$ is constructed.
The extension proposed here, which directly arises from Schmid's initial proposal, is to consider $N_s < N_T$ and  
to derive a time series of local DMD operators defined for rolling windows 
$\{A_{p}=[\aaa_{p}, \ldots \aaa_{N_s+p}]\}$, where $p \in \{0, \ldots, N_t-N_s\}$ .
As noted earlier, the length of the sequence $N_s$ should be strictly greater than the dimension of the truncation $N$.
The dynamics captured  represent averaged dynamics over the  time interval $T_s= N_s \Delta t$.

The procedure defines a non-autonomous operator 
$L_{DMD,N_s}^N$ which can be evaluated at the center of the interval $t_{p+N_s/2}$.
Three parameters therefore need to be considered: the dimension of the model $N$, the length over
which the snapshots are taken $N_s > N$, and the snapshot separation $\Delta t$.
This last parameter will be limited by the resolution of the databases and will be taken throughout the study as equal to  
$\Delta t=0.5$ in the turbulent case and $\Delta t =0.3$ in the larminar case. 
The window length $T_s$ over which the dynamics are averaged will therefore be unambiguously related to the number of snapshots $N_s$ as
$T_s=N_s \Delta t$. In the remainder of the paper, we will therefore use indifferently $T_s$ or $N_s$ to characterize the mDMD operators. 

The model dimension $N$ needs to be both large enough to capture correctly the interactions between modes 
and small enough to  reproduce the temporal dependence of the interactions over the window scale $T_s=N_s \Delta t$.
Since the focus of the study are the low-frequency motions $f \sim 10^{-2}$ associated with the recirculations, we expect to be able to capture 
the dynamics with time periods $T_s=\Delta t N_s$ of order $O(10)$ convective (reference) units. 
Additional criteria could be defined based on the spectral decay of the POD eigenvalues.
For both cases results will be shown for two values of $N$, $N=10$ and $N=15$, which represent a compromise between a 
truncation that is rich enough dynamically (high values of $N$) with a relatively short window (low values of $N_s$).
 
In the next sections we will attempt to address the following questions:
\begin{itemize}
\item How well is it possible to recover the main dynamics of the POD amplitudes with a mDMD operator?
\item How robust is the procedure?
\item Can the mDMD operator provide information about the effect of the unresolved modes on the truncation?
\end{itemize}

\subsection{Reconstruction of the POD amplitudes}

\begin{figure}
\begin{tabular}{cc}
\includegraphics[height=8cm]{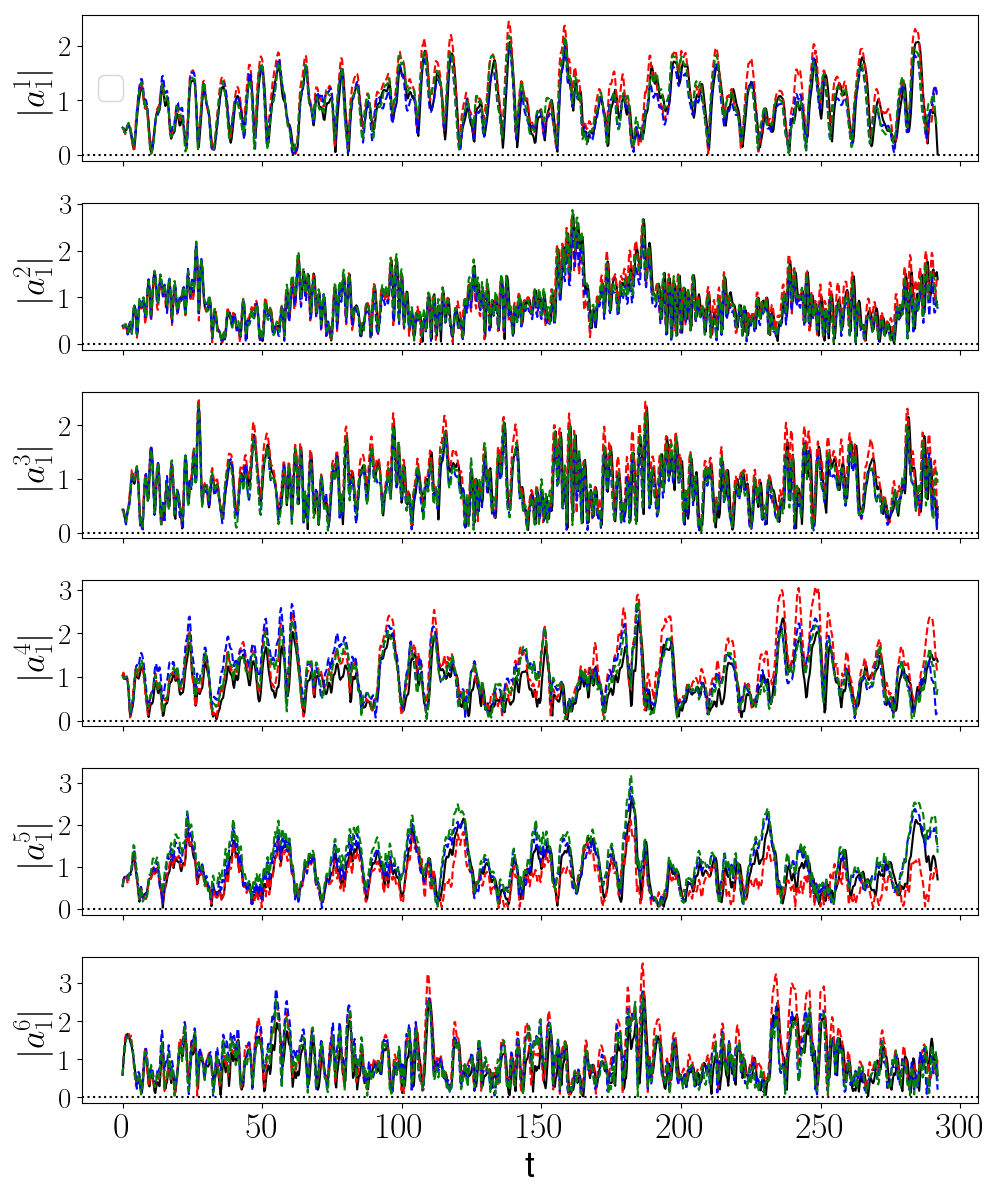}   & 
\includegraphics[height=8cm]{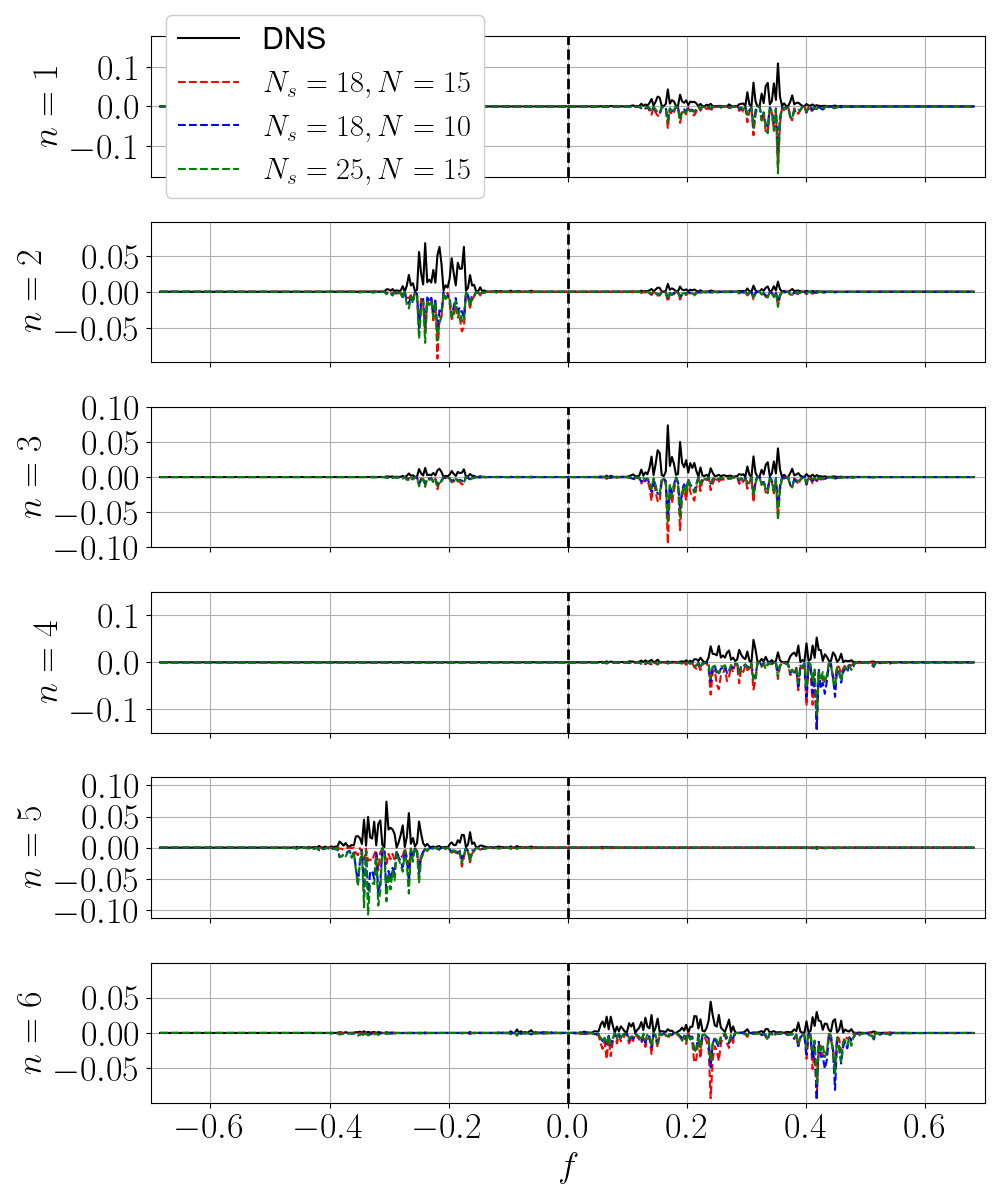}    \\ 
\end{tabular}
\caption{  Left) Comparison in the laminar case of the DNS
coefficients $|a_1^n|$ (solid black line) with those reconstructed
for three different linear models  $L_{DMD,N_s}^N$ (dashed red, green, and bluelines);
Right) Comparison of the temporal spectra of the POD amplitudes in the DNS   with those of the coefficients integrated 
with $L_{DMD,N_s}^N$ (represented with an opposite sign).} 
\label{comparisonlamk1}
\end{figure}

\begin{figure}
\begin{tabular}{cc}
\includegraphics[height=8cm]{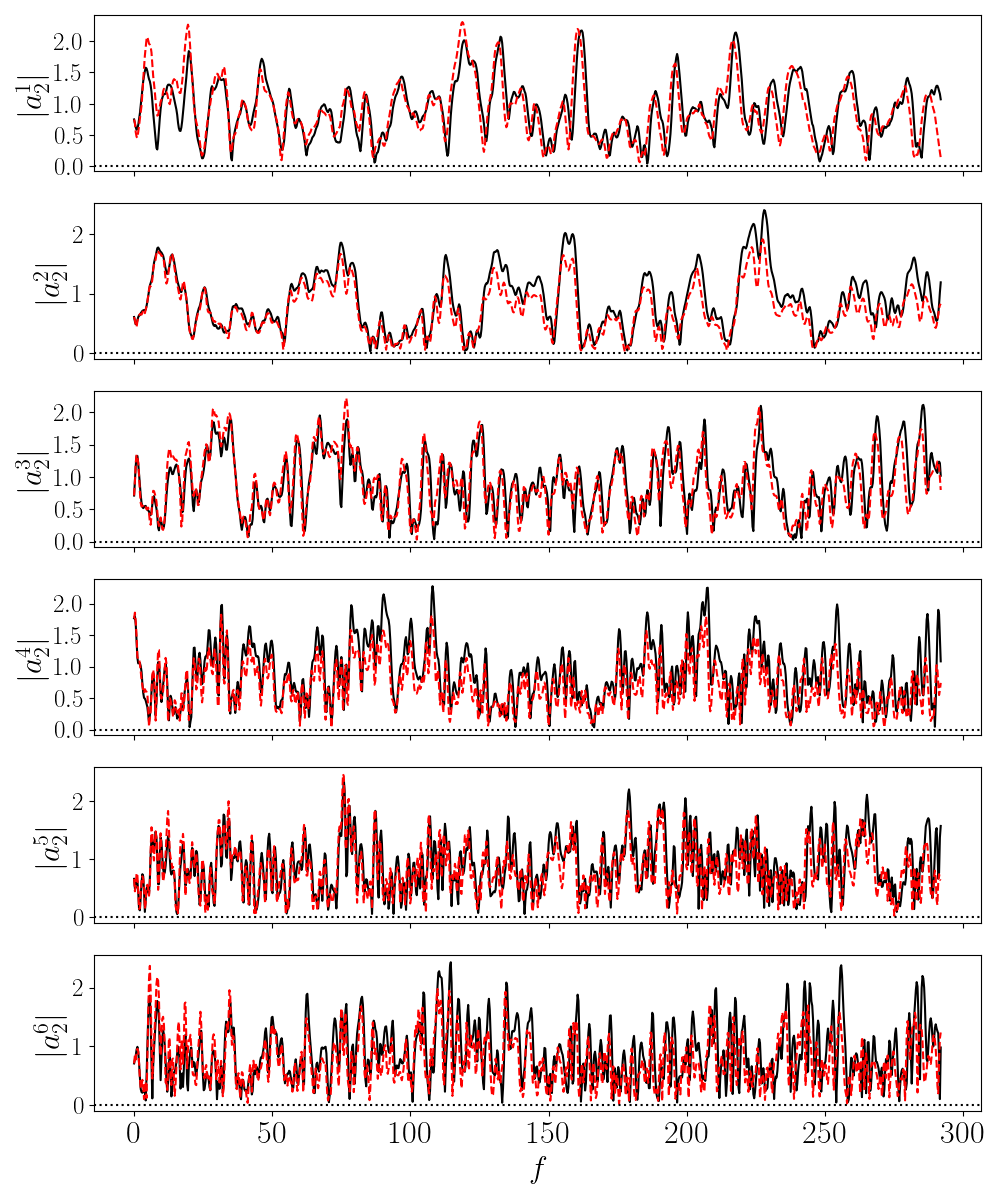}   & 
\includegraphics[height=8cm]{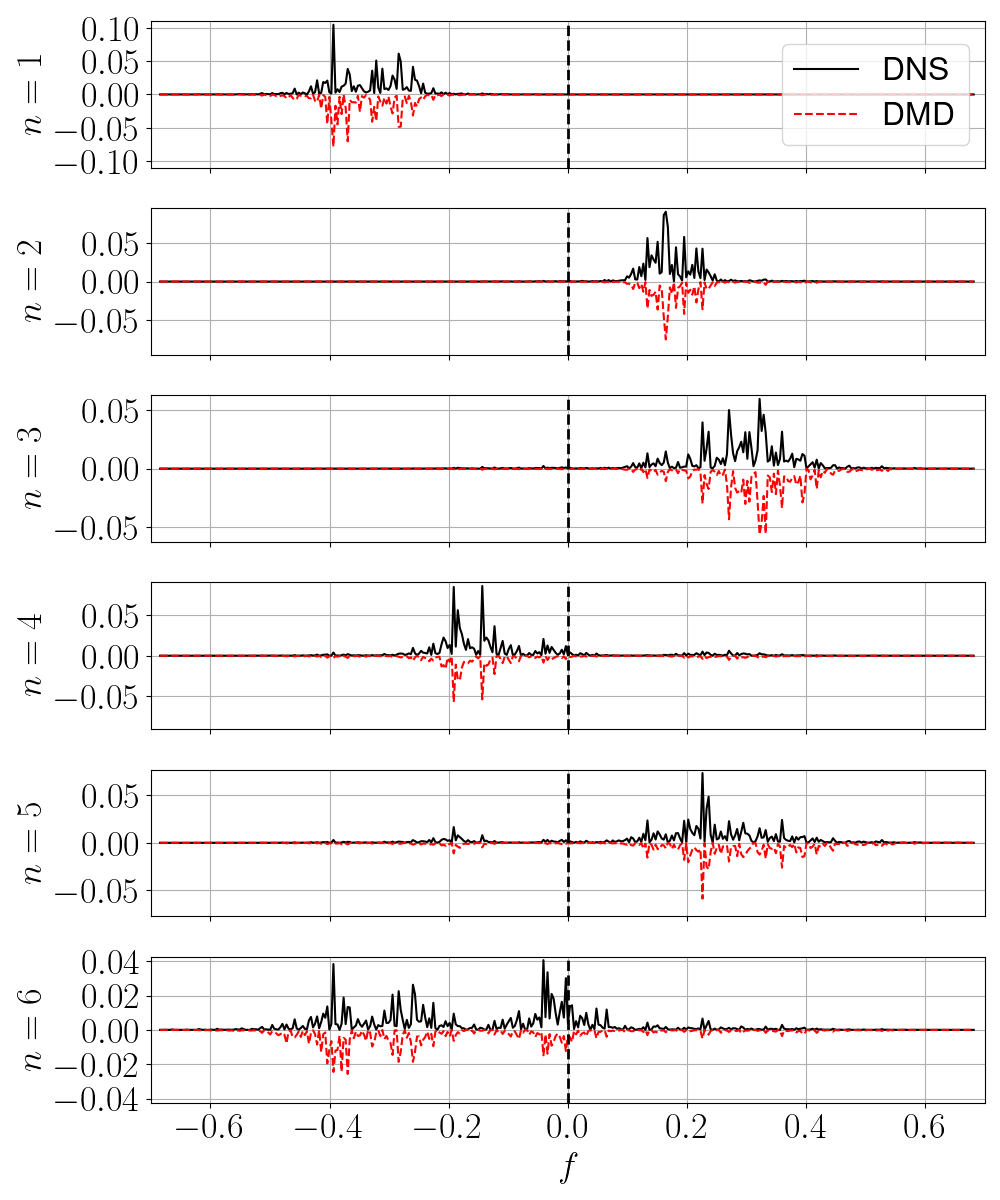}   \\ 
\end{tabular}
\caption{  Left) Comparison in the laminar case of the DNS
coefficients $|a_2^n|$ (solid black line) with those reconstructed
for the linear models  $L_{DMD,N}^N$  with $N_s=18$ ($T_s=5.4$) and $N=10$ (red dashed line); 
Right) Comparison of the temporal spectra of the DNS coefficients (black)  with those of the coefficients integrated 
with $L_{DMD,18}^{10}$ (red dashed line, represented with an opposite sign for easier visual comparison).} 
\label{comparisonlamk2}
\end{figure}

\begin{figure}
\begin{tabular}{cc}
\includegraphics[height=8cm]{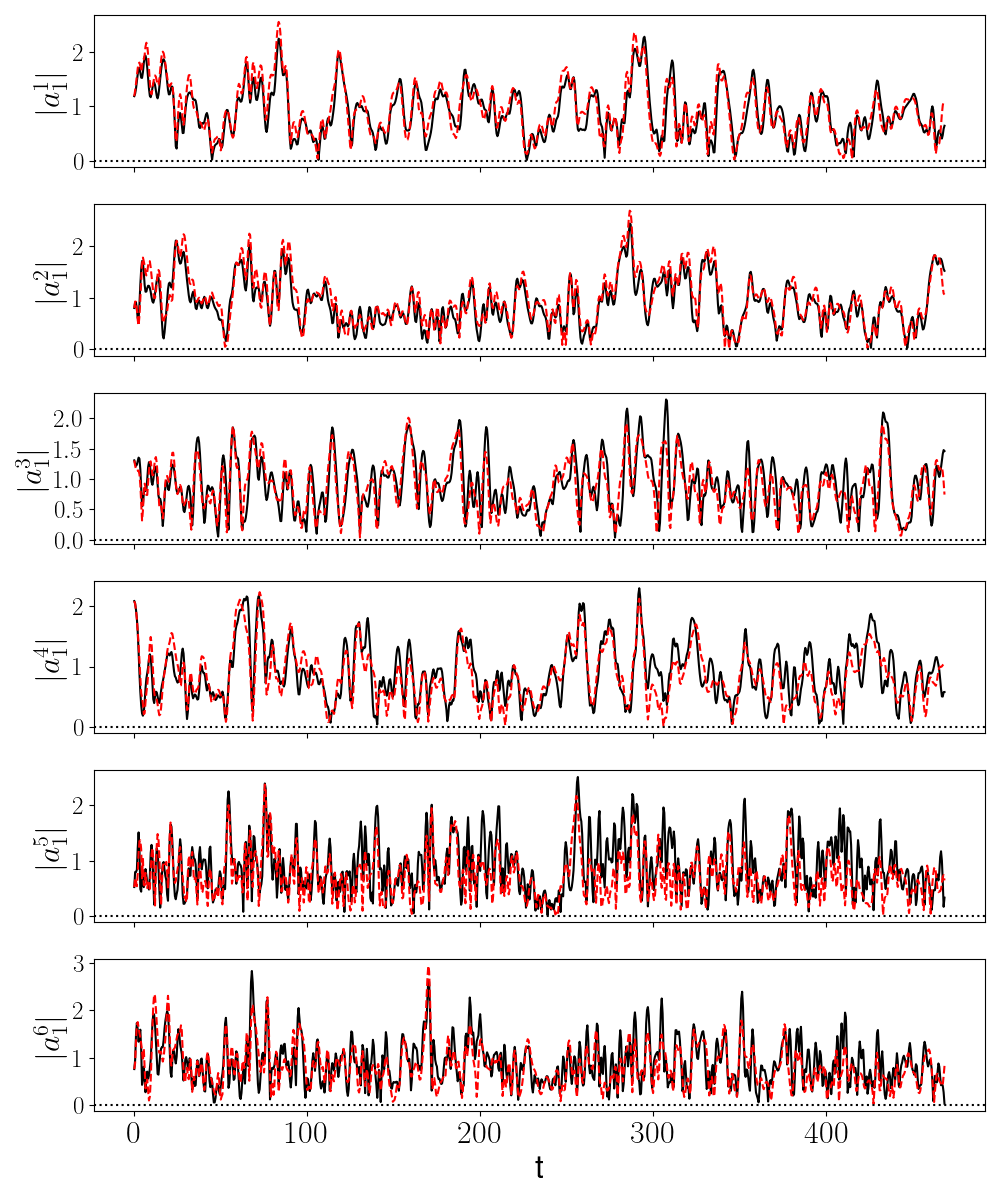} &    
\includegraphics[height=8cm]{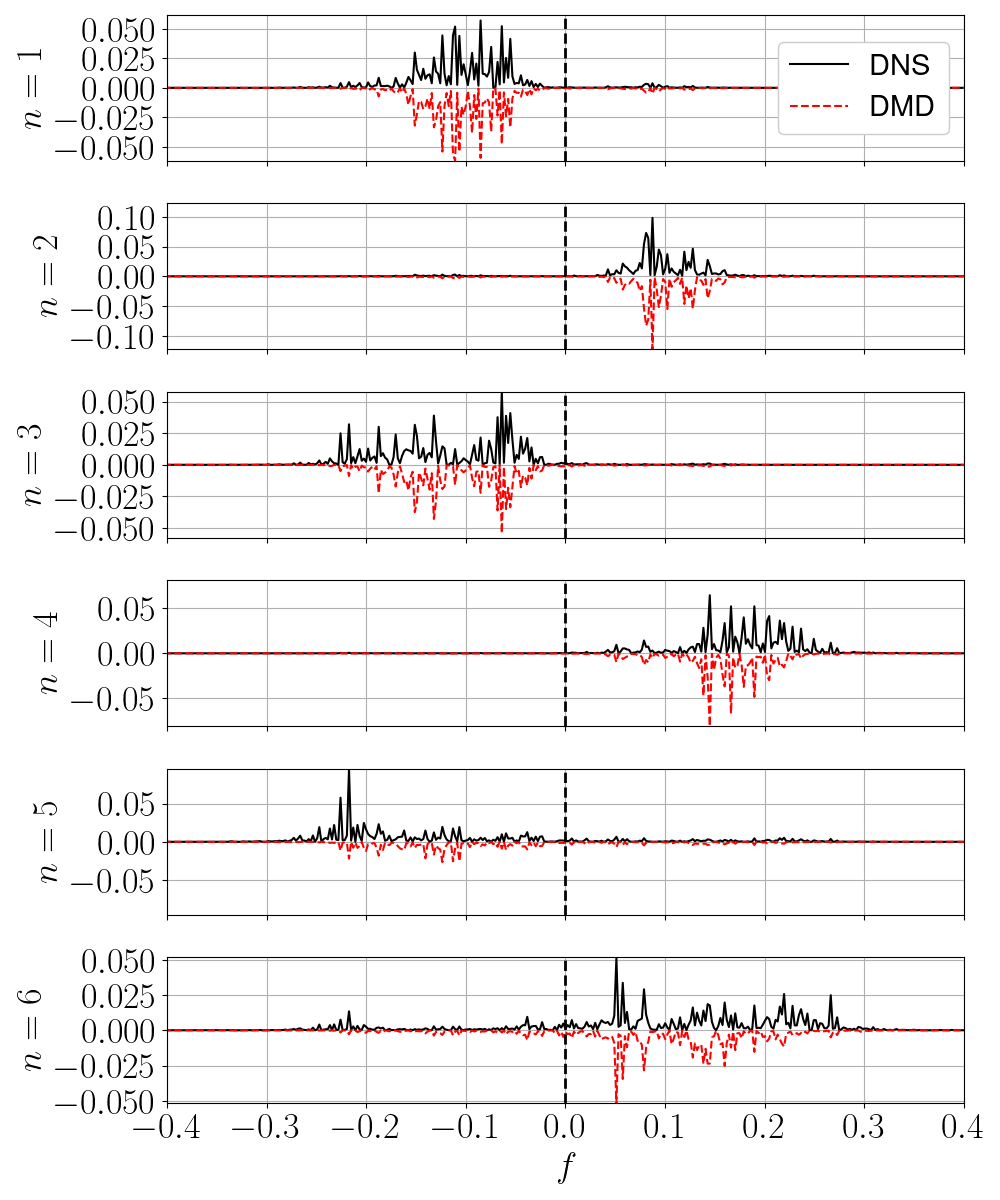} \\    
\end{tabular}
\caption{  Left) Comparison in the turbulent case of the DNS
coefficients $|a_1^n|$ (solid black line) with those reconstructed
for the linear models  $L_{DMD,N}^N$ with $N_s=18$ ($T_s=9$) and $N=10$; 
Right) Comparison of the temporal spectra of the DNS coefficients (black)  with those of the coefficients integrated 
with $L_{DMD,18}^{10}$ (represented with an opposite sign for easier visual comparison).} 
\label{comparisonturbk1}
\end{figure}

We first evaluate the ability of the mDMD models to reconstruct the dynamics of the POD amplitudes.
Figure \ref{comparisonlamk1}  shows the modulus (left) and the time spectra (right) 
of the six dominant POD coefficients $\{a_1^n\}, 1\le n \le N$ for the laminar case .
Three cases are considered: $(N_s,N)=(18,10)$, $(N_s,N)=(18,15)$ and $(N_s,N)=(25,15)$.
All models were integrated from the DNS initial condition.
The time spectra (Figure \ref{comparisonlamk1} right)) 
are represented with an opposite sign for the models for easier comparison.
A very good agreement is observed, for all three cases.
The reconstructed average energy of the modes was at most 10\% higher than that observed in the DNS and the  correlation coefficients of individual modes ranged from 0.7 to 0.9.
This shows that the procedure reproduces the dynamics of the coefficients
in a robust way. 
Figure \ref{comparisonlamk2} shows this was also found to be the case for the first six modes of the
next most energetic scale $k=2$ for the same time scale $N_s=18$ and $N=10$.
Figure \ref{comparisonturbk1} shows that this was also found to be true for the turbulent configuration
with $N=10$ and the value of $N_s$=18. We note that in this case $N_s=18$ corresponds here  to a longer filtering 
time $T_s=9$ compared to $T_s=5.4$ for laminar inflow conditions.

In both laminar and turbulent cases, the accuracy of the reconstruction persisted when 
the window length $T_s$ used to construct $L_{DMD,N_s}^N$ remained on the order of 5 to 10 convective time units or less.
 These results show that it is possible to reconstruct the evolution of the amplitudes using a 
time-varying mDMD operator, which provides an independent, closed-form dynamical system for 
the POD amplitudes at given spanwise wavenumbers.
This means that the mDMD operator is able to capture accurate nonlinear information about the effect of the unresolved modes 
on the truncation, thereby providing an efficient closure representation - that however needs to be learned.
An important question is to establish whether the procedure is robust. 
A detailed examination of  the characteristics of the mDMD operator $L_{DMD,N_s}^N$  is therefore carried out in the next section.

%
%


\subsection{Analysis of the mDMD operator}


In all that follows we will focus on the dominant wavenumber $k=1$ and omit the subscript $k$ to alleviate notations. 
The mDMD procedure was carried out for two values of $N$ and four values of $N_s$. The latter values were chosen to be respectively $(25,30, 40, 50)$ and $(15, 18, 24, 30)$ in the laminar and turbulent case, thus
resulting in the same window lengths $T_s$ of $(7.5, 9, 12, 15)$ for both cases (due to the different values of the sampling intervals).

\begin{figure}
\begin{tabular}{ccc}
\includegraphics[trim=0 0 3cm 0, clip, height=4cm]{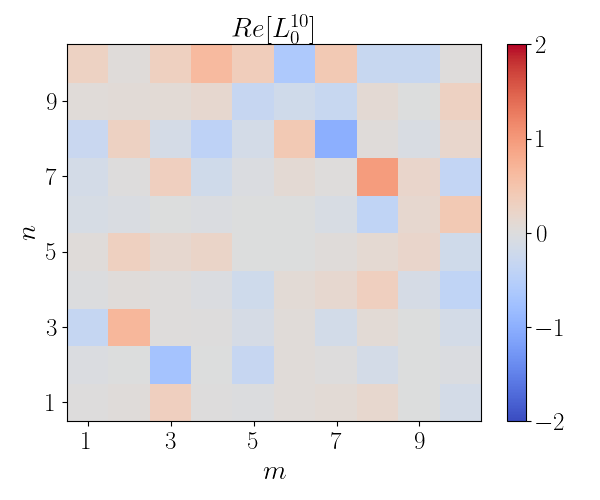}   & 
\includegraphics[trim=0 0 3cm 0, clip, height=4cm]{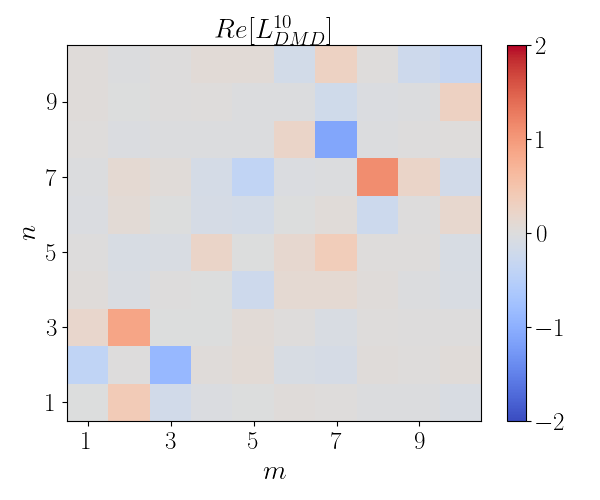}    & 
\includegraphics[height=4cm]{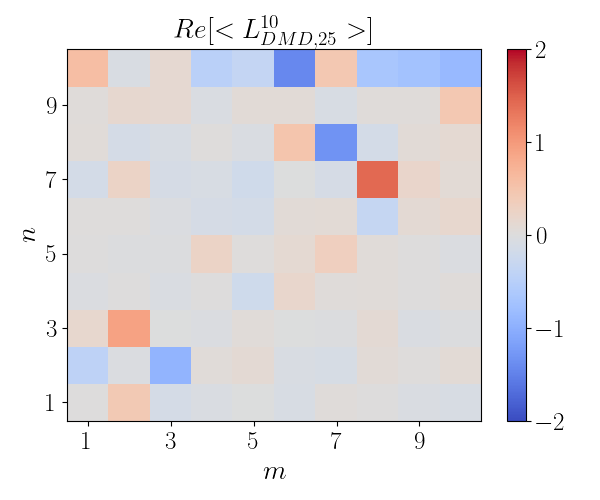}    \\ 
\includegraphics[trim=0 0 3cm 0, clip, height=4cm]{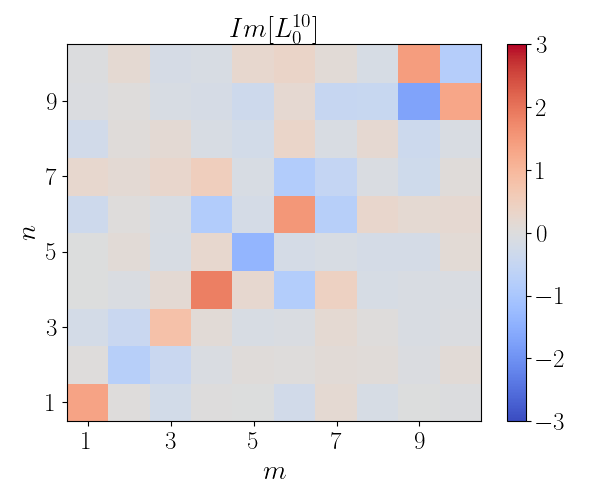}   & 
\includegraphics[trim=0 0 3cm 0, clip, height=4cm]{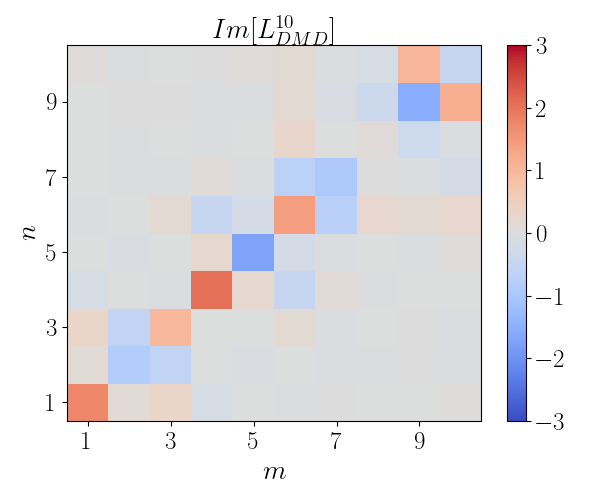}    & 
\includegraphics[height=4cm]{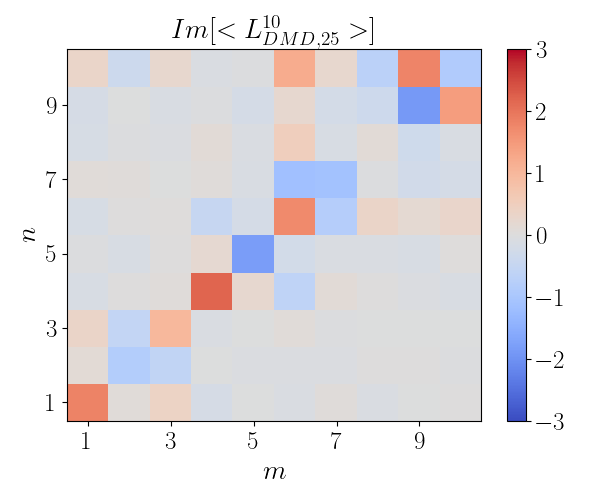}    \\ 
\end{tabular}
\caption{ From left to right: Global mean-flow-based modified operator
$L^0$ for $N=10$,
DMD operator $L_{DMD}^{10}$,  time-average of the mDMD operator $<L_{DMD,25}^{10}>$.
The top row corresponds to the real part  and the bottom row to the imaginary part of the matrices. }
\label{Ldmdlam}
\end{figure}

We first compare the modified linear mean flow-based operator  $L^0$ extracted from Galerkin projection with the global DMD operator $L_{DMD}$ and  the time average of the mDMD operators $<L_{DMD,N_s}>$. 
Results are shown for a truncation of size $N=10$ ( no significant differences were observed for $N=15$).
The top (resp. bottom) row of Figure \ref{Ldmdlam} compares the real (resp. imaginary) part of  $L$ (left), $L_{DMD}$ and
$<L_{DMD,N_s}>$ for $N_s=25$.
A strong similarity is observed between the matrices, with correlation coefficients of 0.7 and 0.9 respectively between the real and imaginary parts of the mean-flow-based operator $L^0$ and each of the DMD-based operators.
The agreement between  $L^0$ (left) and $L_{DMD}$ (right) confirms that interaction with the mean flow dominates the dynamics of the fluctuating modes.  
Nevertheless, differences are present for the highest mode $a_N$, which is the mode that is most likely to be affected by the truncation, as 
the energy transfer is expected to be largest between neighboring modes in the cascade hypothesis. 
It can also be noted that the global operator $L_{DMD}$ slightly differs  from the average of the local operators $L_{DMD, N_s}$. 
Similar results were found for the turbulent case, with discrepancies affecting also the next highest-order modes.  

\begin{figure}
\begin{tabular}{cc}
\includegraphics[height=5cm]{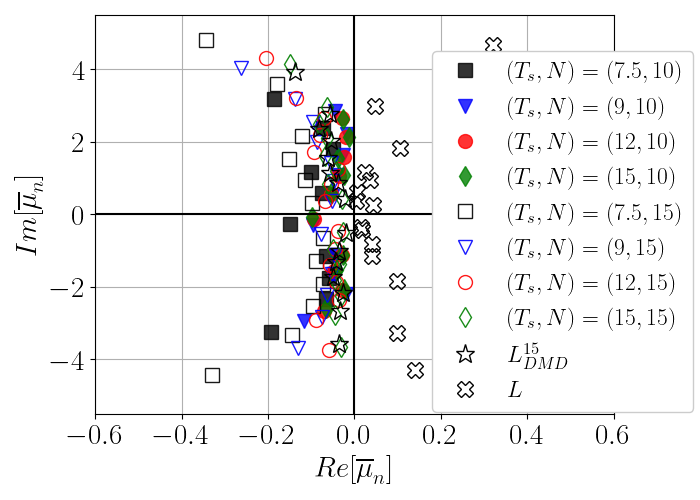}   & 
\includegraphics[height=5cm]{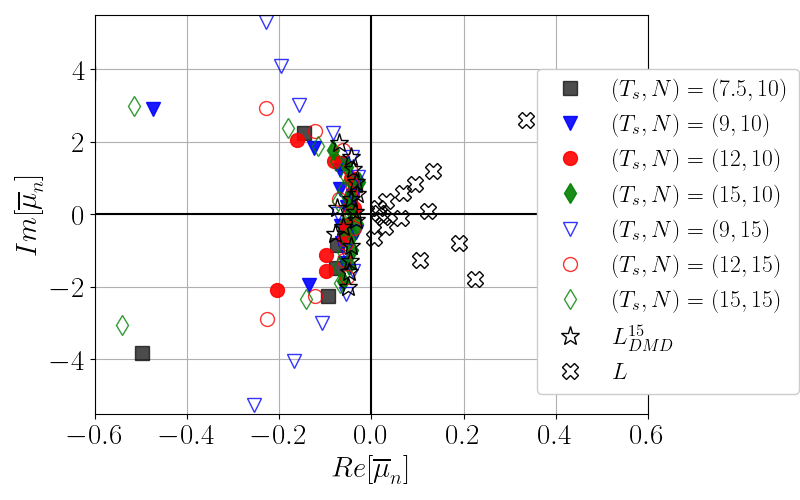}   \\
\end{tabular}
\caption{ Time-averaged eigenvalues $<\mu_n>$ of the  mDMD operators for different values of $N$ and $N_s$ ($T_s$) in the laminar case (left) and the turbulent case (right). The eigenvalues of the DMD operator $L_{DMD}^{15}$ and
mean-flow-based operator $L$ are also reported for $N=15$.}
\label{eigenvaluedmd}
\end{figure}

To better characterize the operators and evaluate the robustness of the identification procedure, figure 
\ref{eigenvaluedmd} shows the corresponding time-averaged eigenvalues $<\mu_n>$ of the linear operator $L$ with those of 
different mDMD operators for two  truncation sizes $N=\{10,15\}$ and various window lengths $T_S$ for the laminar (left colmun) and turbulent (right column) case.
For each case, most of the time-averaged eigenvalues of the mDMD operators occupy the same region of space, which shows the robustness of 
the procedure. This means that there is sufficient scale separation between the dynamics of interest and the rolling window length $T_s$.
While the imaginary part of the time-average of the eigenvalues of the DMD and mDMD operators  remains largely similar to that of the mean flow-based operator $L$, 
their real part is negative (and about -0.1), while it is positive for all eigenvalues of $L$. 
 It should be noted that a non-decaying behavior of the modes is not incompatible with strictly negative eigenvalues, since the eigenvectors  of the non-autonomous DMD operator $L_{DMD, N_s}^N$ are typically non-orthogonal and also 
 vary in time.  
The decrease observed in the real part of the eigenvalues is consistent with the idea that
the global effect of  modes outside the truncation is to extract energy from the dominant energetic modes in the truncature.



%
%


To further characterize the effect of the unresolved modes, we consider the difference $L_{DMD,N_s}^N-L$, which represents the corrective  term associated with the overall effect of the other terms in the POD-Galerkin equation (T,Q and $L^D$), and modeled by the DMD approach.
If we neglect quadratic interactions between the modes of the truncation, 
 the corrective term 
 can be directly interpreted as a turbulent eddy viscosity 
$L_{DMD,N_s}^N-L= (1 + \nu_T) L^D $, since
$L^D$ is nearly isotropic, as discussed in the previous section \ref{sec:galerkin}.
Given a mDMD operator $L_{DMD,N_s}^N$ derived either for laminar ($S=L$)
or turbulent ($S=T$) inflow conditions,
the n-th row of the correction term $L_{DMD,N_s}^N-L$ affects the dynamics of the mode $n$. This modification can be characterized by the norm of its average  $\beta(n,N,N_s,S)$ 
and its standard deviation $\gamma(n,N,N_s,S)$.
We therefore have	
\begin{equation}
\beta(n,N, N_s, S) = \sqrt{\sum_{m=1}^N |<L_{DMD,N_s}^N[n,m]> - L[n,m]|^2 }
\end{equation}
where $<.>$ represents a time average, and
\begin{equation}
\gamma(n,N, N_s, S) = \sqrt{\sum_{m=1}^N Var[L_{DMD,N_s}^N[n,m]] },
\end{equation}
where $Var$ represents  the variance of each term of the matrix. It is computed after application of a moving average of $T_s$ to $L_{DMD,N_s}^N$.

\begin{figure}
\begin{tabular}{cc}
\includegraphics[height=6cm]{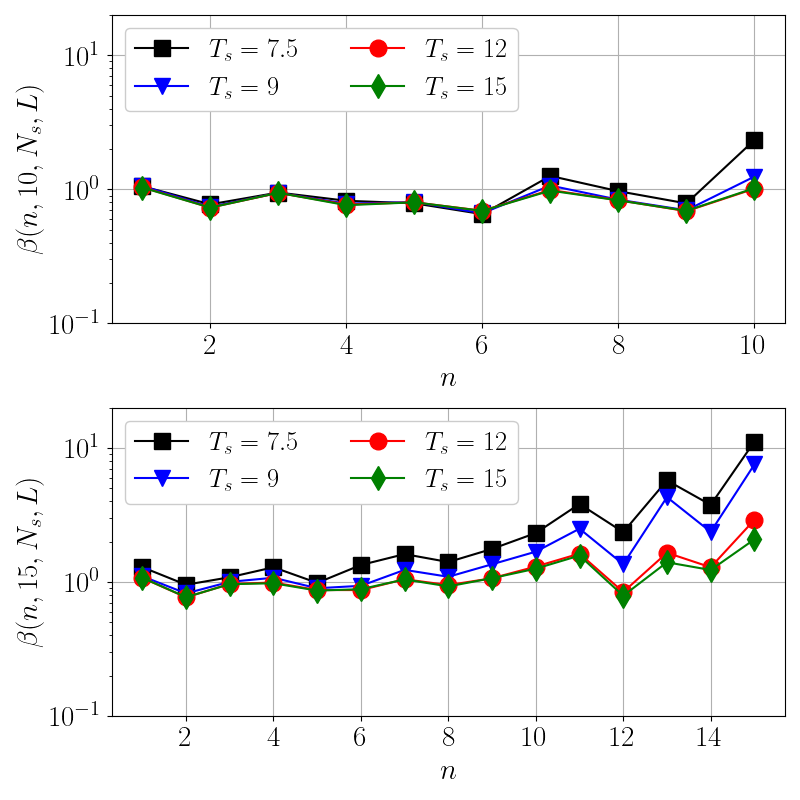}   & 
\includegraphics[height=6cm]{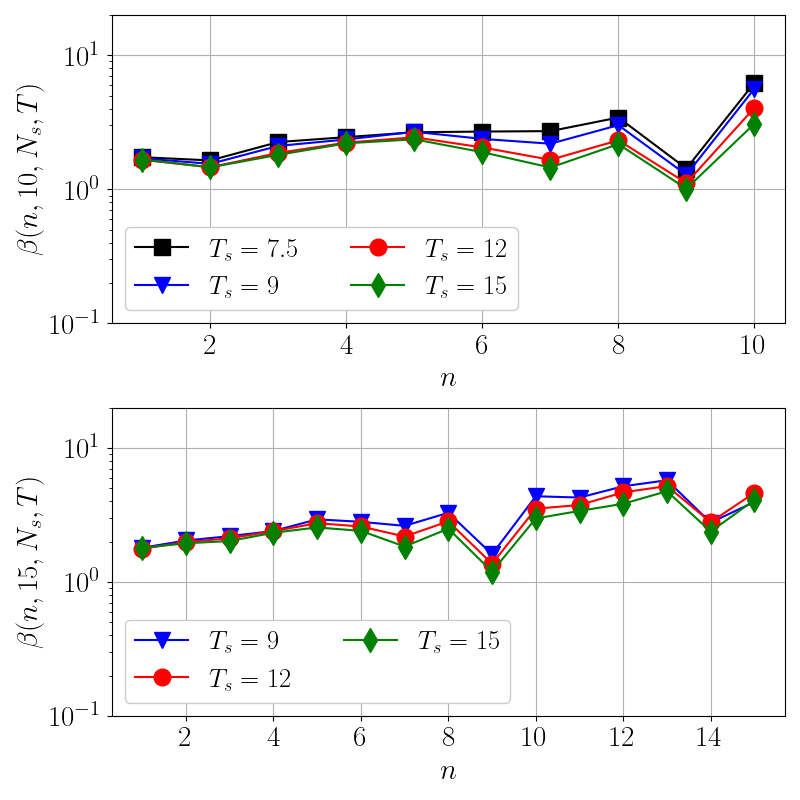}   \\
\end{tabular}
\caption{  Norm of the correction associated with the mDMD operator $ ||<L_{DMD, N_s}^N>-L|| $  for different values of
$N_s$ (equivalently $T_s$)  in the laminar case (left)
and the turbulent case (right). The top row corresponds to $N=10$ and the bottom row to $N=15$.} 
\label{beta}
\end{figure}

\begin{figure}
\begin{tabular}{cc}
\includegraphics[height=7cm]{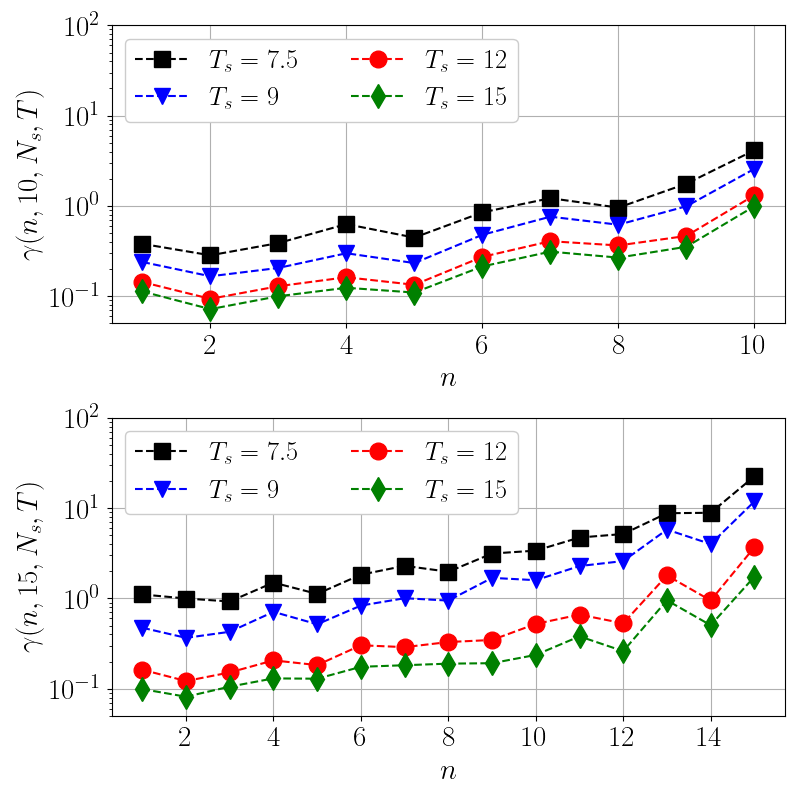}   & 
\includegraphics[height=7cm]{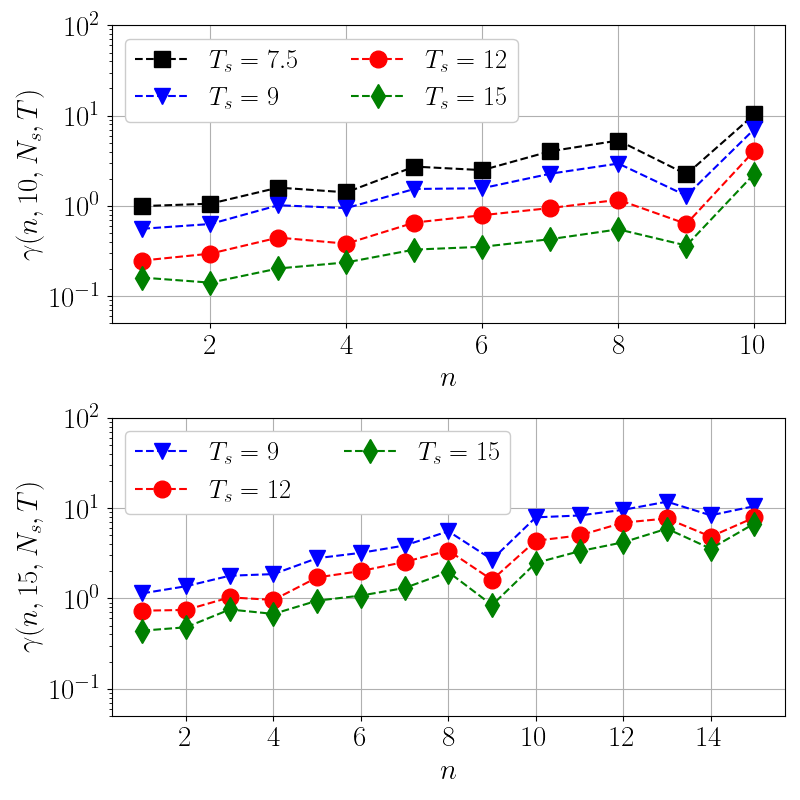}   \\
\end{tabular}
\caption{  Norm of the standard deviation of the mDMD operators 
for different values of $N_s$ (equivalently $T_s$) 
in the laminar case (left) and the turbulent case (right). The top row corresponds to $N=10$ and the bottom row to $N=15$.} 
\label{gamma}
\end{figure}

Values of $\beta$ and $\gamma$ are represented for all truncations in figure \ref{beta} and \ref{gamma}.
The values of $\beta$ represent the time-averaged effect of the unresolved modes, while
those of $\gamma$ represent that of its fluctuations (equal to those of $L_{DMD,N_s}^N$).
$\beta$ does not appear to depend on $T_s$ or $N$, which again shows the robustness of the procedure, 
however it appears to increase moderately with the order of the mode $n$, particularly for higher-order modes. 
The values appear higher for the turbulent case than in the laminar case by a factor of 2, except for the last mode  $n=15$.  

\begin{figure}
\centering
\begin{tabular}{c}
\includegraphics[height=6cm]{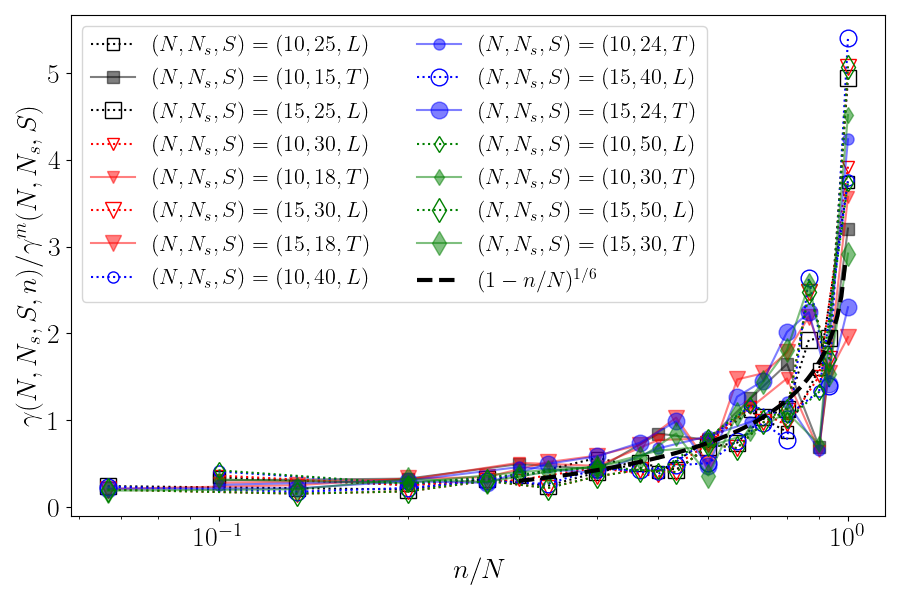}   \\
\end{tabular}
\caption{ Normalized standard deviation $\gamma/\gamma_m$  of the mDMD operators. See text for definitions. }
\label{viscosity}
\end{figure}

In contrast, $\gamma$ increases as $T_s$ decreases, which is consistent with time scales being filtered out.
The increase of $\gamma$ with $n$ is stronger, and is also stronger with $N$.
It also appears to be larger by a factor of about 2-3 in the turbulent case for a fixed value of $T_s$.
The similarity of the evolution of $\gamma$ led us to represent all values normalized by its value over the truncation
$\gamma_m(N, N_s, S) = 1/N (\sum_{n=1}^N \gamma(n,N,N_s,S)$ as a function of $n/N$ in figure \ref{viscosity}.
All plots appear to collapse on a single profile, with a plateau for 
$ n/N \lesssim 0.3$ and a sharp cusp beyond.
However closer examination suggests that the  origin of the cusp is slightly displaced towards lower modes in the turbulent case,
which is consistent with energy transfer involving more scales in a wider cascade.  
The shape of the profile is reminiscent of the eddy viscosity associated with that of the 
Direct Interaction Approximation (DIA) theory \citep{kraichnan76},  (see also \citet{cholletlesieur81}), even though the theory was derived for the inertial range under the assumptions of homogeneous isotropic turbulence, which are relatively far from the present context.
Kraichnan predicts that near the cusp, the difference between the eddy viscosity at the cut-off $k_c$ 
and the eddy viscosity at a (shell) wavenumber $\ik$ should increase like $(k_c-\ik)^{1/3}$. 
Since the order $n$ of the POD mode represents a two-dimensional space, a naive dimensional argument 
$(N - n)  \sim (k_c - \ik)^2$ suggests a cusp in $(1-n/N)^{1/6}$, which seems to be in relatively good agreement with the data. 
   
\begin{figure}
\begin{tabular}{cc}
$S=L$ & $S=T$ \\
\includegraphics[height=3cm]{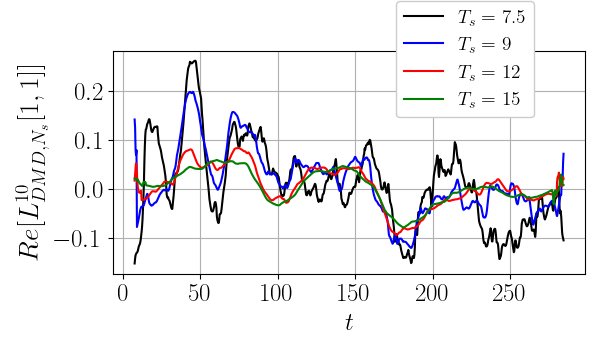}   & 
\includegraphics[height=3cm]{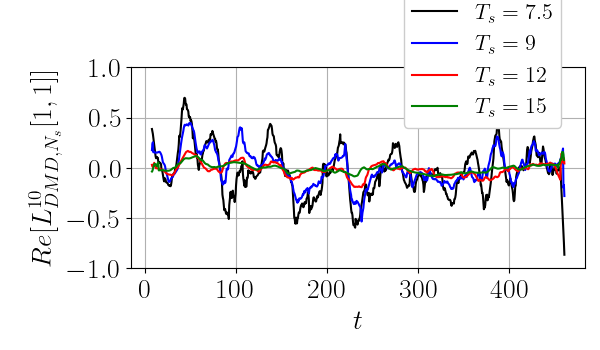}    \\ 
\includegraphics[height=3cm]{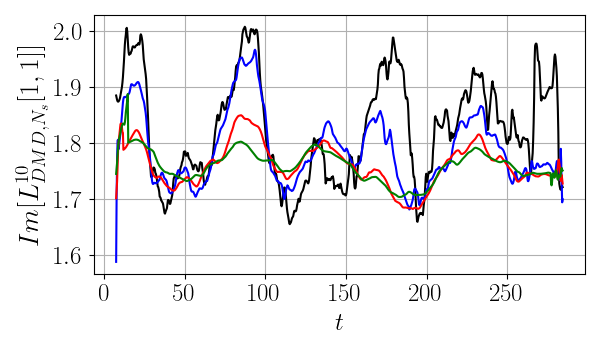}   & 
\includegraphics[height=3cm]{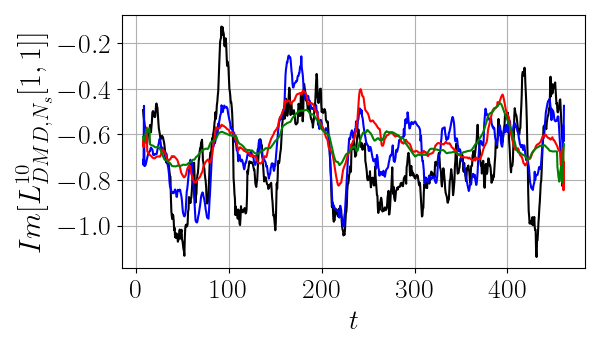}    \\ 
\end{tabular}
\caption{ Temporal evolution of the first diagonal term of the mDMD operator $L_{DMD,N_s}^N[1,1]$  in the laminar case (left column) and turbulent  case (right column) states for $N=10$ and 
different values of $T_s = N_s \Delta t$. The top row corresponds to the real part 
$Re[L_{DMD,N_s}^{10}]$ and the bottom row to the imaginary part $Im[L_{DMD,N_s}^{10}]$.}  
\label{Ldmd}
\end{figure}

The top and bottom row of Figure \ref{Ldmd} respectively represent the real and imaginary parts of the first diagonal entry
$L_{DMD,N_s}^N[1,1]$ for $N=10$ and  different values of $N_s$. The laminar case is represented on the left part and the turbulent case on the right part of the figure. 
As expected, when $N_s$($T_s$) increases, the amplitude of the fluctuations decreases. Nevertheless evidence of correlation 
persists for longer windows, which again illustrates the robustness of the procedure. 
In particular, the fluctuations appear to be dominated by a low-frequency component on the order of 100 units.

\begin{figure}
\begin{tabular}{c}
\includegraphics[height=5cm]{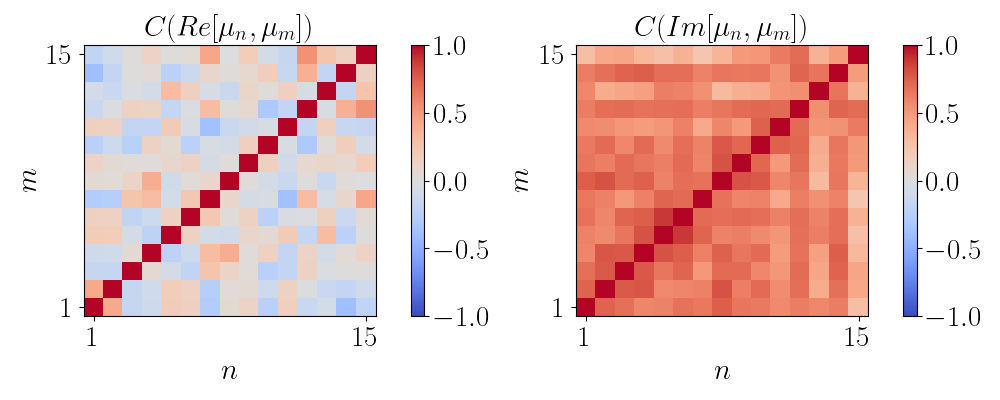}   \\
\includegraphics[height=5cm]{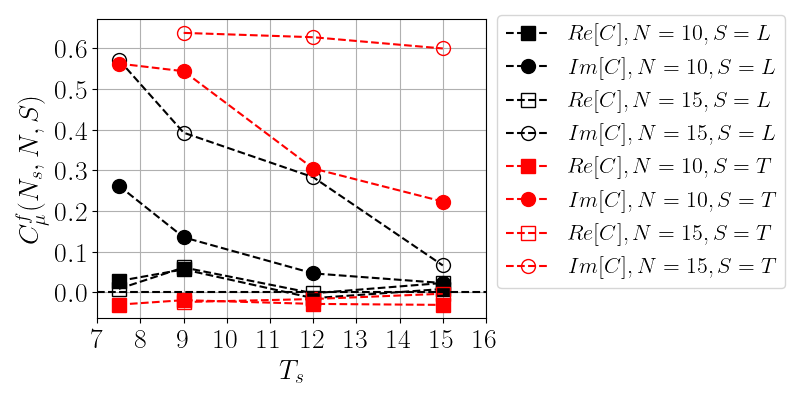}   \\
\end{tabular}
\caption{ Top row: Correlation coefficient between the real part (left) and the imaginary part (right) 
of the eigenvalues of $L_{DMD, 25}^{15}$ in the laminar case; Bottom row: Average correlation coefficient 
$C_{\mu}^f(N_s,N,S)$ (see text for definition). }
\label{cormu}
\end{figure}

To characterize these fluctuations in a more comprehensive manner, 
the top row  of figure \ref{cormu} shows the correlation coefficient betwen the real (left)  and imaginary (center) parts of the 
time-varying eigenvalues of $L_{DMD,N_s}^N$ for $N=15$ and $N_s=25$ ($T_s=7.5$), which are denoted $C(Re[\mu_n], Re[\mu_m])$ and $C(Im[\mu_n], Im[\mu_m])$.
A relatively good correlation is observed between the imaginary parts, which is consistent with the fact they are at least partly governed by a common mechanism related to mean convection effects.
The bottom row of  figure \ref{cormu}  shows the time average  of this correlation coefficient, $C_{\mu}^f(N_s,N,S)$, defined for the real and imaginary parts of  
all distinct pairs of eigenvalues $\mu_n$ and $\mu_m$ as  
\[ C_{\mu}^f(N_s,N,S)= (N(N-1)/2)^{-1} \sum_{n,m \neq n} C(f[\mu_n], f[\mu_m]) \mbox{ where } f \in \{Re,Im\}, S \in \{L,T\}. \]
Evidence of significant correlation is confirmed for the imaginary part of the eigenvalues in both laminar and turbulent cases.
The correlation is  strongest  for the shortest time windows $T_s$, which suggests that these variations do correspond to a physical signature
of the unresolved modes. 
Larger values are also observed for higher values of $N$ for a given value of $T_s$.
The decay with  $T_s$ is slower  in the turbulent case, 
which again points to the persistence of turbulent scales.
These observations offer some support to the idea that the evolution of the  eigenvalues $\mu_i$  could  be modelled, at least in first approximation, by a single factor.

\begin{figure}
\centering
\includegraphics[height=7cm]{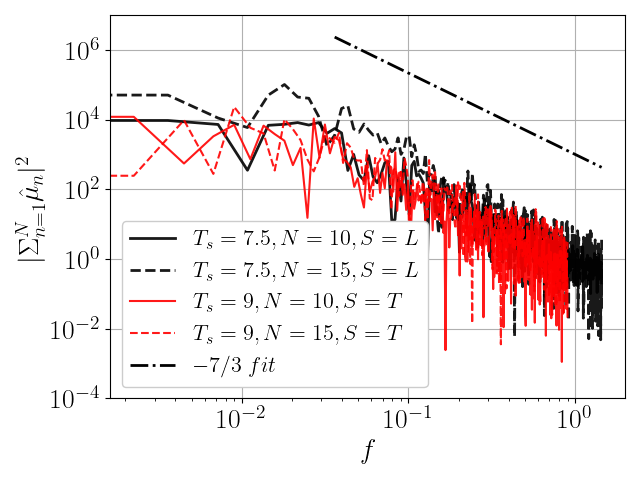}   
\caption{ Spectrum of  the modulus of the trace of
the mDMD operators $L_{DMD, N_s}^N$.}
\label{tracespectrum}
\end{figure}

A natural candidate for this  factor would be the first invariant of the  mDMD operators, namely the modulus of its trace $|\mathrm{Tr}(L_{DMD,N_s}^N)|$, which is equal to the sum of the eigenvalues $\mu_n, n=1, \ldots, N$.  Its spectrum is represented in figure \ref{tracespectrum} for both laminar and turbulent cases and the two truncation levels.  A good similarity is observed between the spectra, with a cut-off frequency around $f=4$ $10^{-2}$ in all cases, which is consistent with the low-frequency time scales identified in the  downstream recirculation.
It should be noted that the spectra display an asymptotic decay in $f^{-7/3}$, which is consistent under Taylor's frozen-eddy hypothesis 
with the scaling of the production spectrum in the inertial range \citep{kn:tenlum}. 
This suggests that for the considered truncations the rate at which energy is transferred to the higher-order modes scales with the rate at which energetic large-scale modes extract energy from the mean flow and still larger-scale modes.

\subsection{Time-dependent model}

We now examine whether the characteristics of the mDMD operators can be used to improve  the  Galerkin model, focusing on the dominant wavenumber $k=1$.
As shown in Figure \ref{spectrumk1full}, the time spectra of the POD amplitudes
at this wavenumber are characterized by frequency bands rather than discrete frequencies predicted by the linear autonomous model.
The presence of correlation between the eigenvalues shown in Figure  \ref{cormu}  suggests that the introduction of  a scalar time-dependance could help overcome the limitations of a constant linear model.
The modified model would be expressed as 
\begin{equation}
\frac{da_n}{dt}= \tilde{L} (1 + \epsilon(t)) a_m
\label{modelepsi}
\end{equation}
where $\tilde{L}$ is a constant matrix with zero-real-part eigenvalues 
and $\epsilon(t)$ is a scalar modulation. 

In \citet{kn:podvinfraigneau24},
$\tilde{L}$ was defined as $L^0$, and $\epsilon(t)$ was taken as proportional to the principal stretching value at the step corner $\Psi(0,t)$.
Introduction of the DMD procedure provides  new candidates for $\tilde{L}$ and $\epsilon(t)$.
For $\tilde{L}$, one can define a modified operator $L_{DMD}^0$ based on the global DMD operator by applying a spectral shift similar to that of the $L$-to-$L^0$ transformation, such that if 
\begin{equation} 
L_{DMD} = \cV D \cV^{-1}, \mbox{ where } D = Diag[\mu_1, \mu_2, \ldots \mu_N],
\end{equation} 
then
\begin{equation} 
L_{DMD}^0 = \cV D^0 \cV^{-1}, \mbox{ where } D^0 = i Diag[Im[\mu_1], Im[\mu_2], \ldots Im[\mu_N]].
\end{equation} 

The modulation $\epsilon$ was modelled by a  random perturbation with a  frequency content  that matched  the spectrum of the operator trace modulus $|\mathrm{Tr}(L_{DMD,N_s}^N)|$.
The intensity or standard deviation of $\epsilon$, $\epsilon^{\mathrm{rms}}$,  was estimated from
\begin{equation}
\epsilon^{\mathrm{rms}} = \frac{\sqrt{\sum_{i=1}^N  Var[ \mu_i ]}} {\| L_{DMD}^0 \| } 
\end{equation}
where $\|. \|$ is the Frobenius norm,  
and  $Var[ \mu_i ]$ is   the variance of the eigenvalues of the operator $L_{DMD,N_s}^N$ (computed after
application of a moving average of length $T_s$, as described above for the computation of $\gamma$).
This value,  denoted $\epsilonref$,  is  reported in table \ref{epsilon} for the truncation levels $N$ and both types of inflow conditions. We note that $\epsilonref$ is smaller by a factor of about 2 in the laminar case, while the norm of the corresponding operator $L_{DMD}^0$ is larger by a factor of less than 2.
This reflects the fact that the mean velocity is lower in the turbulent case, while turbulent fluctuations are stronger. 

\begin{figure}
\begin{tabular}{cc}
\includegraphics[height=8cm]{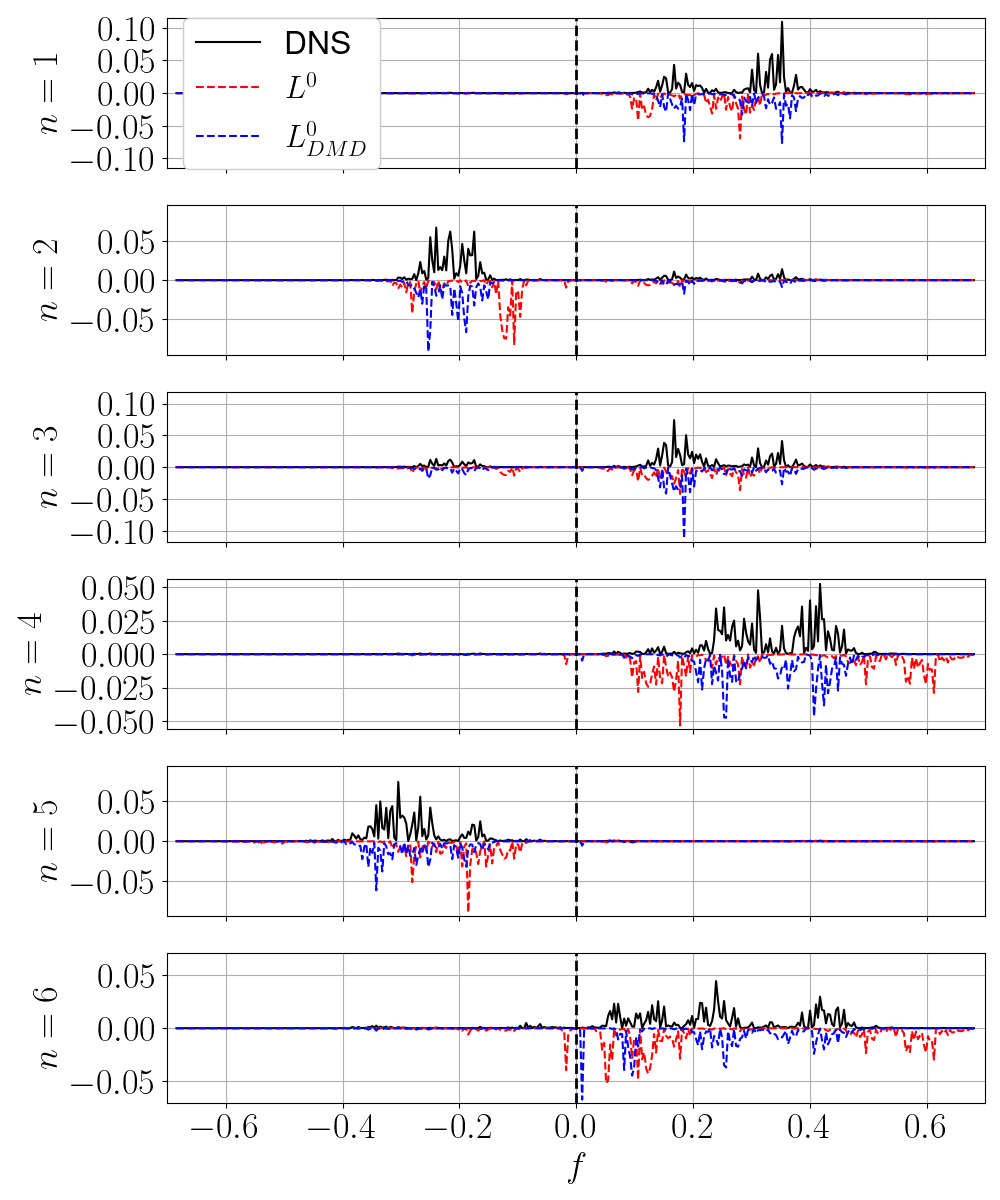}   & 
\includegraphics[height=8cm]{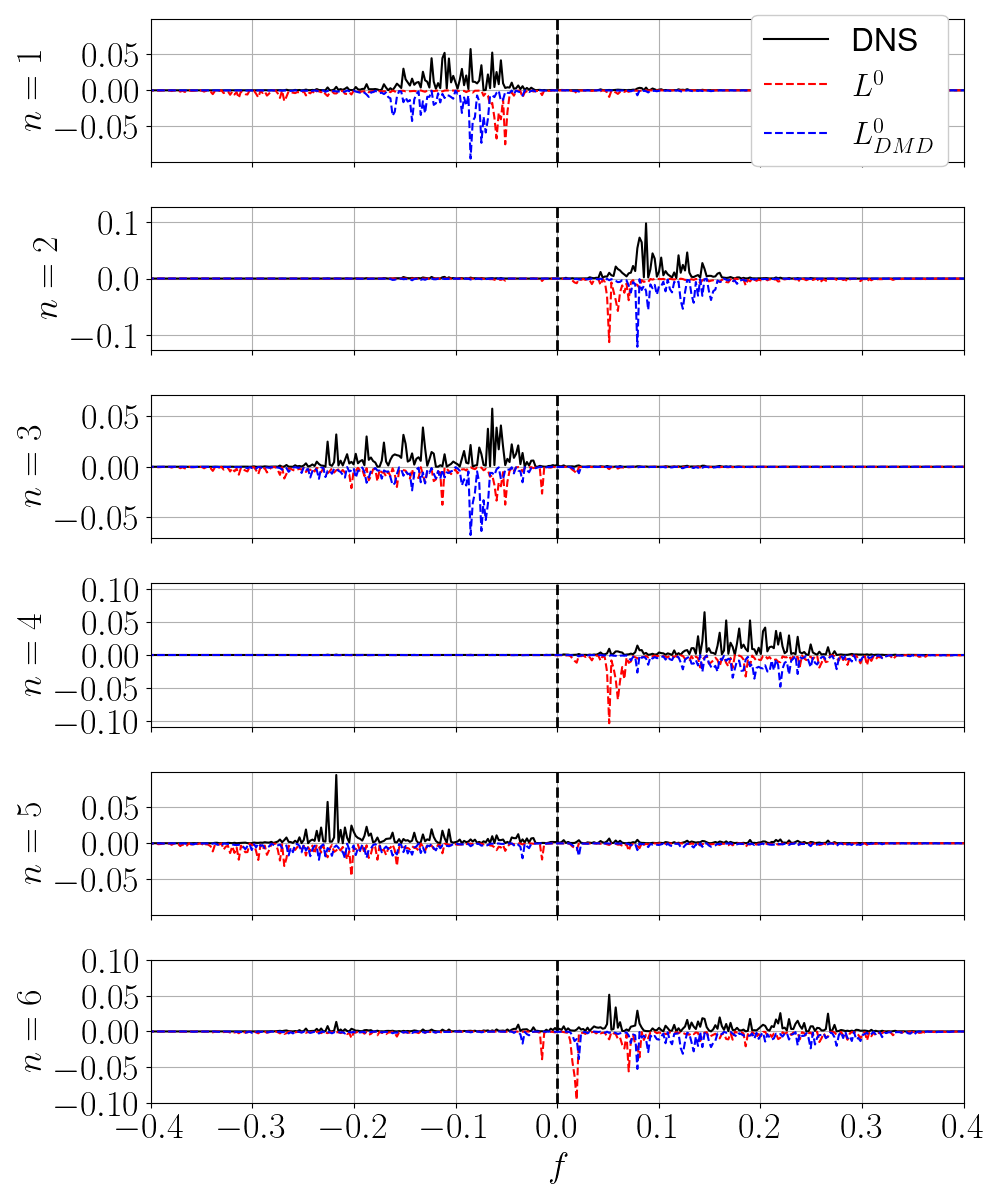}  \\ 
\end{tabular}
\caption{ Comparison of the temporal spectra of the DNS coefficients  $a_1^n$ (solid black line )  with those of the coefficients integrated  with the model
defined in equation (\ref{modelepsi}) using $L^0$ (red dashed line) and 
$L_{DMD}^0$ (blue dashed line) and $\epsilon^{rms}=10 \epsilonref$ (defined in table \ref{epsilon}).  The left column corresponds to the laminar case
and the right column to the turbulent case. The model spectra  are represented with an opposite sign for easier visual comparison. }
\label{diagoepsi}
\end{figure}

 Results for the time-dependent model will be presented for the truncation level $N=10$, although it was checked that similar observations could be made  for $N=15$. 
The POD-Galerkin ($L^0$-based) model  and the mDMD ($L_{DMD}^0$-based) models were constructed 
with statistics for $\epsilon$ extracted from 
the mDMD operator $L_{DMD,N°s}^N$ respectively for $N_s=25$
in the laminar case and  and $N_s=18$ in the turbulent case. 
For each case, both models were integrated  from 20 different initial conditions 
$a_1^{n,p}$, $n 1 \le n \le N$, $1 \le p \le 20$  such that  
$|a_1^{n,p}|=|a_{1}^{n}(t=0)|e^{i \alpha_{n,p}}$, where $\alpha_{n,p}$ was an arbitrary phase.
Each initial condition was advanced in time for the same time length as that of the simulations, although it should be noted that the models only require the statistics of the mDMD operators 
and therefore can be run for arbitrary lengths of time. 
The mean energy and time spectra of the amplitudes  were then computed by averaging over time as well as the different runs. 
The mean energy was found to be within at most 20\% of the normalized value in all cases.
Figure \ref{diagoepsi} compares the true spectra of the amplitudes $a_1^n$ with those 
obtained by integrating the mean-flow-based $L^0$  and the new mDMD-based model. The left column corresponds to the laminar case and the right column to the turbulent case. A good agreement is observed with the DNS, with a clear improvement when the DMD operator is used. This indicates that nonlinearities do have a time-averaged effect on the flow and can alter the main frequencies, so that the effect of the higher-order modes is not limited to pure dissipation, but can also include some distortion.
 
\begin{figure}
\begin{tabular}{cc}
\includegraphics[height=8cm]{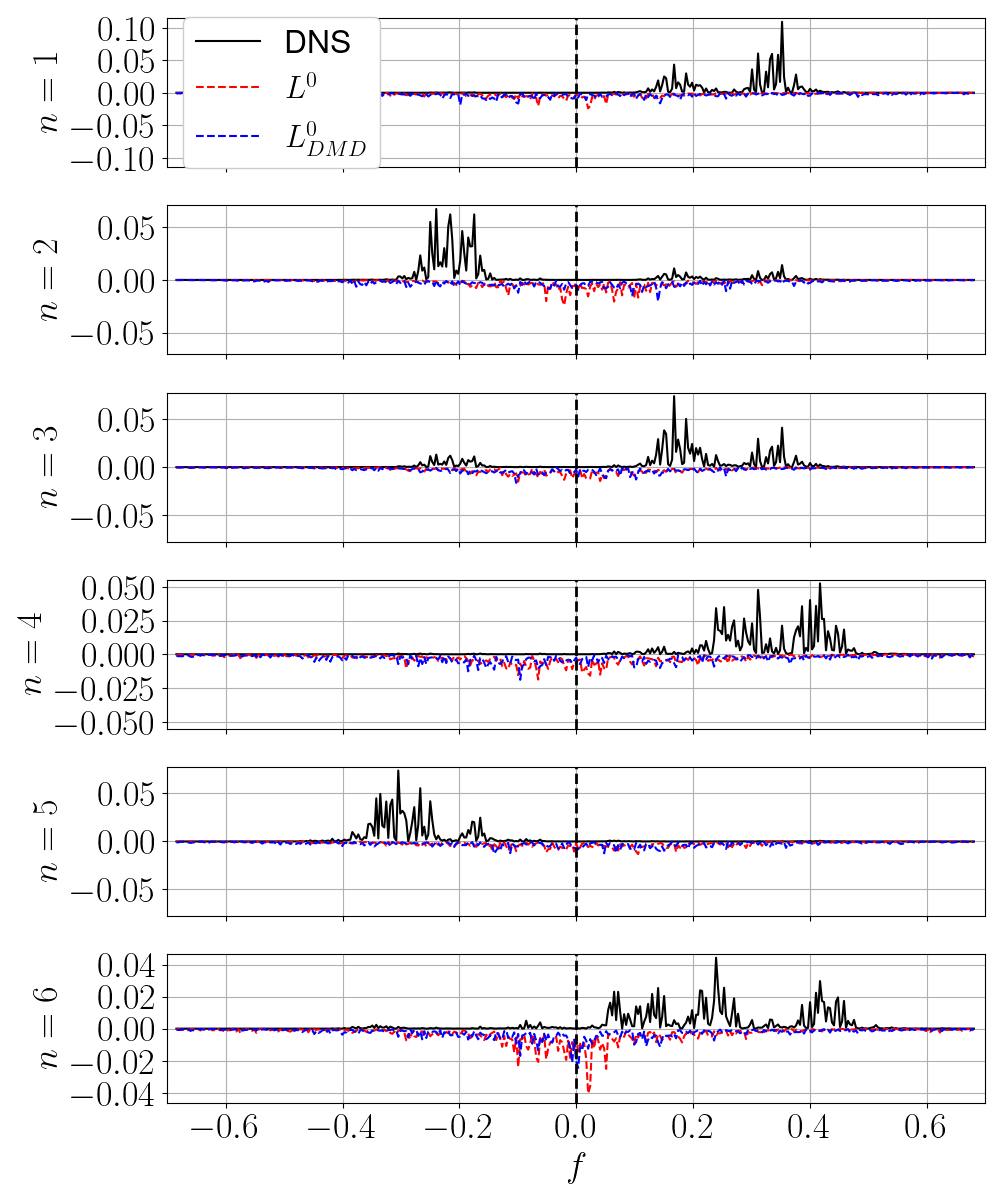}   & 
\includegraphics[height=8cm]{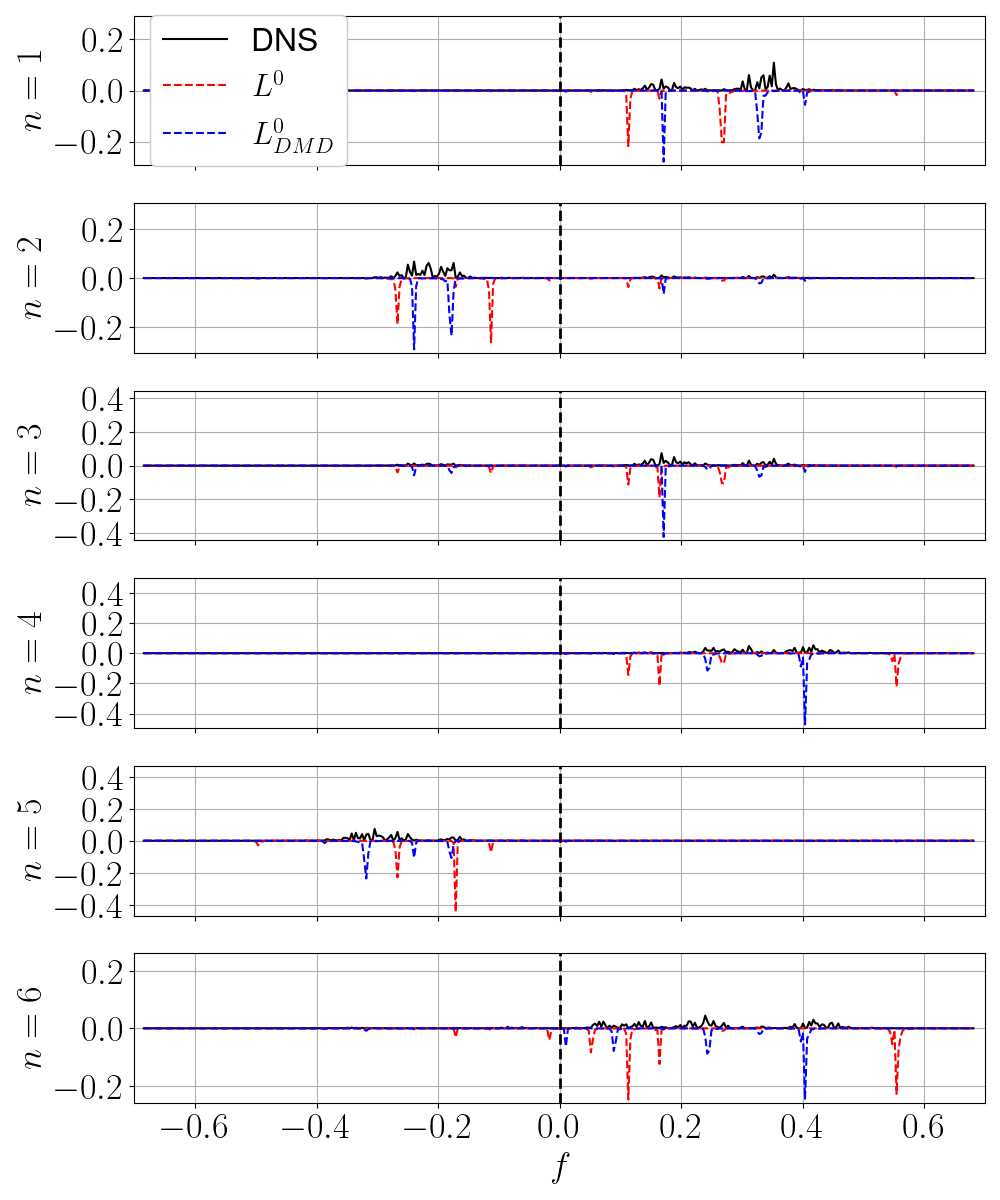}    \\ 
\end{tabular}
\caption{  Comparison  of the temporal spectra of the DNS coefficients  $a_1^n$ (solid black line ) in the laminar case  with those of the coefficients integrated  with the model
defined in equation (\ref{modelepsi}) using $L^0$ (red dashed line) and 
$L_{DMD}^0$ (blue dashed line) with $\epsilon^{rms}=10 \epsilonref$ (left column) and  $\epsilon^{rms}=0.1 \epsilonref$ (right column).
 The model spectra  are represented with an opposite sign for easier visual comparison.} 
\label{bigsmall}
\end{figure}

To evaluate the sensitivity of the model to the choice  of $\epsilonref$, 
tests were carried out for two modified values  $\epsilon^{rms}=f \epsilonref$ where $f=10$ and $f=1/10$. 
Corresponding spectra are represented
in figure \ref{bigsmall}. 
Only the laminar case is shown as the turbulent case led to similar observations.
A lower value than $\epsilonref$ results in a narrow spectral band, while a higher value results in a wider, nearly uniform spectral band.
This shows that the mDMD procedure provides a reliable estimate of nonlinear effects through correct scaling $\epsilon$. 

\begin{table}
\centering
\begin{tabular}{cccc}
In-flow(S)  & $N$ &  $T_s$ &  $\epsilonref$ \\  
L &  10 & 7.5 & 0.11 \\  
L &  15 & 7.5 & 0.13 \\ 
T &  10 & 9 & 0.29 \\
T &  15 & 9  & 0.28 \\  
\end{tabular}
\caption{ Values of $\epsilonref$. } 
\label{epsilon}
\end{table}

\section{Conclusion}

The flow over a forward-facing step emerging from a laminar boundary layer
was studied using direct numerical simulation.
Comparison with the turbulent case shows that
in both cases, the presence of the step  
creates a upstream recirculation through which low-speed momentum fluid is intermittently  ejected over the step.
The characteristic  spanwise wavelengths of the ejection process are of order the step height. 
The ejections  modify the global flow rate over the step and influence the development of the shear layer at the upper edge of the recirculation,  with an impact on reattachment length.
The dominant wavelength of the fluctuations downstream of the step is found to be on the order 3 step heights.
The high correlation observed between  the ejections and the  downstream recirculation in both cases is even stronger in the laminar case where the ejections were less intense. In addition, 
 the absence of upstream fluctuations leads to a delayed breakdown of the shear layer and a  shorter intermittent reattachment region.  

For both the laminar and turbulent cases, the dynamics of the most energetic fluctuations  downstream of the step are found to be largely driven by linear interactions with the mean flow.
The introduction of a moving DMD (mDMD) procedure led to the identification of a time-dependent operator 
that describes the evolution of the corresponding POD amplitudes.  
The  operator extracted by mDMD is able to reproduce well the dynamics of the fluctuations  over windows of less than 10 convective units, thus providing a closed-form, non-autonomous model for selected truncations of modes. 
The procedure was found to be robust, and has led to the development of a new model based on the statistics of the mDMD operator that compares favorably with the standard POD-Galerkin approach.
In particular,
the time-independent global operator $L_{DMD}$ is found to identify frequencies more accurately than the mean-flow based operator, while the statistics of the mDMD operators ensure a correct recovery of the time spectra observed in the simulation.
Although it needs to be explored in more detail, the mDMD framework 
already opens up interesting possibilities for reconstruction and generation of turbulent dynamics, which may also be of  
relevance for control.
This will be the object of future investigation.

\vspace{0.2in}

{\bf Acknowledgements} 
This work was granted access to the HPC resources of IDRIS
 under the allocation 2024-A0192A16845 made by GENCI.
We acknowledge helpful discussions with Robert Martinuzzi, Emil Larose, Franck Kerhervé and
Chris Morton. 

{\bf Declaration of Interests:} 
The authors report no conflict of interest.

\bibliographystyle{jfm}

\end{document}